\documentclass[twocolumn]{aastex7}
\usepackage{amsmath,amssymb,graphicx}
\usepackage{xcolor}

\shorttitle{QCD Magnetars as FRB Engines}
\shortauthors{R. Ouyed}

\newcommand{\safeincludegraphics}[2][]{%
 \IfFileExists{#2}{\includegraphics[#1]{#2}}{%
 \fbox{\parbox{0.82\linewidth}{\centering\small
 Figure asset not supplied with this source: \\ \texttt{\detokenize{#2}}}}}%
}

\begin{document}

\title{QCD Magnetars as the Engines of Fast Radio Bursts: A Confrontation with CHIME and FAST Data}

\author{Rachid Ouyed}
\email{rouyed@ucalgary.ca}
\affiliation{Department of Physics and Astronomy, University of Calgary,
2500 University Drive NW, Calgary, AB T2N 1N4, Canada}

\begin{abstract}
The most active repeating fast radio bursts (FRBs) show no spin period, burst energies rarely exceed $10^{42}$~erg, and some sources lie far from star formation. We trace all three to a QCD magnetar: the hybrid star left when a massive neutron star's core converts to quark matter, up to tens of millions of years after birth. Classical magnetars get their field when the neutron star forms, in a supernova or a merger; here an isolated neutron star gains one long after its birth, when its core converts to a ferromagnetic quark phase. That core has a $\sim10^{17}$~G field and holds $\sim10^{49}$~erg, shed as magnetic bubbles. These surface in the polar cap with radii near 15~cm, and a group ringing together yields the FRB. Bubble size sets the frequency and bubble number the energy, so energies have a ceiling, a few times $10^{41}$~erg near 1~GHz, at all durations. In some stars internal dissipation aligns magnetic and spin axes, and an observer on that axis sees bursts at every rotational phase, with no spin period in arrival times or, mostly, position angles. With five parameters the model reproduces the energies and brightest fluences of CHIME/FRB Catalog~2, and its median width within 30\%. If the bubbles that surface together ring in step, like an antenna array, distances match, 5.6\% of sources repeat (2.3\% observed), and durations fit 11,553 FAST bursts of FRB~20240114A within a factor of three. A discharge cycle of the core surface can give FRB~20180916B's windows. Once the crust seals the polar cap, the star is an X-ray-bright magnetar like SGR~1935+2154 (FRB~200428). We predict bursts without bright X-rays, spin periods of 0.4--2~s in ordinary repeaters, and windows that open first at high frequency.
\end{abstract}


%%%%%%%%%%%%%%%%%%%%%%%%%%%%%%%%%%%%%
\section{Introduction}
\label{sec:main-intro}\label{sec:intro}

FRBs are millisecond radio transients whose brightness temperatures require coherent emission from compact sources \citep{Lorimer2007,Petroff2019,Cordes2019,Petroff2022,zhangb2023}.  Several thousand sources are now known, most of them from CHIME/FRB \citep{chime2021cat1,chime2026cat2}. Most have been recorded once. A few per cent repeat \citep{Spitler2016,CHIME2019repeater,CHIME2023,cook2026}, and their bursts are on average longer and narrower in frequency than those of the sources recorded once \citep{Pleunis2021}. Whether the two are different objects or one kind of object seen under different conditions is open; the rate of FRBs is high enough that most sources must repeat \citep{ravi2019}. A few repeaters are far more active than the rest and give hundreds of bursts per hour during their active spells \citep{zhangyk2023,zhang2025crisis}, and two are active in windows that recur with periods of 16 and about 160 days \citep{CHIME2020Periodic,rajwade2020,cruces2021}.

The detection of an FRB-like burst together with a hard X-ray burst from SGR~1935+2154 showed that a Galactic magnetar can produce at least one event of this kind \citep{Bochenek2020,CHIME2020SGR1935}, and magnetars are the leading candidates for the engine, although the site and the mechanism of the radio emission are not settled \citep{zhangb2020,lyubarsky2021,Petroff2022,zhangb2023}. In one family the radio waves are made in the magnetosphere, by bunches of charges \citep{Kumar2017,Lu2020}, or at its edge, by magnetic reconnection just beyond the light cylinder \citep{lyubarsky2020}; in the other they are made far from the star, where a flare drives a shock into the matter around it \citep{Metzger2019,Plotnikov2019}. The periodic windows have been attributed to the orbit of a binary or to the precession of the star \citep{zanazzi-lai2020,lizanazzi2021,katz2021}, and the few sources found among old stars to magnetars formed late, in mergers of compact objects or in accretion-induced collapse \citep{margalit2019,kremer2021}. Many other sources have been proposed \citep[see the reviews of][]{zhangb2020,zhangb2023}. Each of these proposals addresses part of what is observed.

Three sets of observations guide the model developed here. The most active repeaters emit so many bursts that the radio output of FRB~20240114A, for the efficiencies usually assumed, approaches the energy stored in the external field of a magnetar \citep{zhang2025crisis}. Some sources lie far from where stars are forming, in the extreme cases among old stars: FRB~20200120E in a globular cluster of M81 and FRB~20240209A on the outskirts of a quiescent elliptical galaxy \citep{Kirsten2022,Eftekhari2025}, where no young magnetar is expected. And searches of thousands of bursts from the active repeaters have found no spin period, while bright X-ray counterparts are rare and some repeaters are active in windows that recur every few weeks to months \citep{niu2022period,du2024search,CHIME2020Periodic,rajwade2020,braga2024,cook2024xray}. Together they describe an engine that can be much older than its magnetic field, that holds far more magnetic energy inside the star than outside it, and that delivers this energy to the region from which radio waves can leave.

A QCD magnetar \citep{ouyed2026} is such an engine. It is the hybrid star (HS) left when the core of a neutron star (NS) of about $2\,M_\odot$ converts to quark matter, which happens thousands to tens of millions of years after the supernova (SN) for the parents that ordinary pulsars would make. We take the quark core, about 2~km in radius, to be a ferromagnet with a field of order $10^{17}$~G. Ferromagnetism has been proposed for dense quark matter by three routes \citep[][see also \citealt{ouyed2026}]{tatsumi2000,iwazaki2003,yoshiike2015,ferrer2021}, and it is the starting hypothesis of the model (Appendix~\ref{sec:structure}). The core holds about $10^{49}$~erg of magnetic energy, and its field, extended outward as a dipole, is $4.6\times10^{14}$~G at the surface of the star. We take this star from \citet{ouyed2026} and ask how it would make an FRB.

The answer we propose is sketched in Fig.~\ref{fig:main-engine}. The surface of the quark core is the interface between quark matter and hadronic matter, about a centimetre thick. Pieces of it break away as closed loops of magnetic flux, which we call bubbles. A bubble is buoyant: it rises through the fluid envelope in less than a second and expands as the field around it weakens, to a radius of about 15~cm. It then meets the crust, several hundred metres of solid that a bubble cannot cross. The way out is at the magnetic poles. Bubbles launched along the magnetic axis of the core arrive beneath the pole, and the heat they bring can keep a column of the crust there molten. We call this column the polar valve. The star works like a volcano: the crust is the rock, the molten column is the vent, and bubbles erupt only at the pole and only while the vent is open. Holding the valve open costs far more energy than the bursts carry, so it opens in episodes, and between them the bubbles collect beneath the frozen cap. A bubble that comes out through the open valve is in the polar cap, where the field lines are open and radio waves can leave, and a loop of its size rings at about 1~GHz. Bubbles leave the core in groups, and a group that surfaces together radiates one burst. The size of the bubbles gives the frequency of the burst, their number its energy, the number the cap can hold the largest energy a burst can have, and the rotation of the star decides who sees it. When the valve closes for good the bubbles stay under the crust, their energy leaves as heat and X-rays, and the FRB source becomes a magnetar of the kind seen in the Galaxy.

In \citet{ouyed2026} the thickness of the interface was an order-of-magnitude estimate. Confronting the model with FRB data fixes it: the interface must be about a centimetre thick, because a bubble shed by it then reaches the surface about 15~cm in radius and rings near 1~GHz (Section~\ref{sec:main-transport}). 
The release of the bubbles, their path to the pole, the valve and the radio emission are proposed here; they are described by scaling relations and have not been simulated. We follow hundreds of millions of such stars through a simulated CHIME/FRB survey with five adjustable parameters and compare the result with Catalog~2 \citep{chime2026cat2}, with the bursts of single sources recorded by FAST, and with the periodic repeater FRB~20180916B.

The paper is organized as follows:
Section~\ref{sec:main-engine} describes the QCD magnetar: how it forms, its field and energy, and its spin. Section~\ref{sec:main-transport} follows a bubble from the interface to the polar cap and introduces the polar valve. Section~\ref{sec:main-burst} gives the radio emission of a group of bubbles: its frequency, energy, beam and duration, and who sees it. Section~\ref{sec:main-data} compares the model with observations. Section~\ref{sec:main-discussion} discusses the X-rays and the Galactic magnetars, Section~\ref{sec:main-predictions} lists the tests, and Section~\ref{sec:main-conclusion} concludes. 
The appendices give the details: Appendix~\ref{app:engine} the structure, formation and spin of the QCD magnetar; Appendix~\ref{app:emitter} the bubbles and the emission of a burst; Appendix~\ref{app:population} the population synthesis and the comparisons with the surveys; Appendix~\ref{app:array} the array beam; and Appendix~\ref{app:discussion} the energy budget, the X-rays, the predictions and the open questions.

%%%%%%%%%%%%%%%%%%%%%%%%%%%%%%%%%%%%%
\section{The QCD-magnetar engine}
\label{sec:main-engine}

\subsection{A strong field made long after the supernova}

A NS born with a mass of about $2\,M_\odot$ or more has a central density above that at which quark matter is the stable phase \citep{ouyed2026}. Its core can nevertheless remain hadronic for a long time, in a metastable state whose lifetime depends steeply on the central pressure \citep{bombaci2004}. In \citet{ouyed2026} the small change of pressure that ends this state is supplied by the loss of angular momentum, after about one spin-down time of the NS, $t_{\rm NS, SpD}$. The conversion therefore follows the birth of the NS by about
\begin{equation}
t_{\rm conv}\simeq t_{\rm NS,SpD}
\sim10^{6}~{\rm yr}
\left(\frac{P_{\rm NS}}{0.3~{\rm s}}\right)^{2}
\left(\frac{10^{12}~{\rm G}}{B_{\rm NS}}\right)^{2},
\label{eq:main-tconv}
\end{equation}
where $P_{\rm NS}$ and $B_{\rm NS}$ are the birth period and field of the parent. For the periods and fields of ordinary pulsars \citep{faucher2006,igoshev2020} the delay is thousands to tens of millions of years; a fast, strongly magnetized parent converts within days, the case that \citet{ouyed2026} associates with the double-humped SNe \citep{ouyed2025aew}. 

This is not how a classical magnetar is made. There the field is made with the star, in the proto-neutron-star phase of the SN: by a dynamo in a rapidly rotating star \citep{duncan1992,thompson1993}, by shear through the magnetorotational instability \citep{mosta2015}, or by the compression of a fossil field \citep{ferrario2006}. Here the field is created with the quark core, whatever the spin or the field of the parent, so the clock of the FRB source starts at the conversion. The magnetic field of a QCD magnetar is young even when the star is old. By the time of a late conversion the SN ejecta has dispersed, no remnant or wind nebula surrounds the source, and a kick of 300~km~s$^{-1}$ has carried the star 0.3~kpc from its birth site for each million years of delay. Sources displaced by up to a few kiloparsecs from star-forming regions are therefore expected. FRB~20180916B is such a source. It lies 250~pc in projection from the nearest young stellar clump, a distance that takes 0.8 to 7~Myr to cover at the speeds of pulsars, far longer than the active age of a classical magnetar \citep{tendulkar2021}. If that clump is where the star was born, this is the delay that Eq.~(\ref{eq:main-tconv}) gives for an ordinary pulsar as parent, for example one with a birth period of 0.3~s and a field of $10^{12}$~G. Sources among old stars, FRB~20200120E in its globular cluster and FRB~20240209A outside its quiescent host, are a different matter. FRB~20200120E needs a delay of gigayears. Equation~(\ref{eq:main-tconv}) gives one only for a parent with a weak field, about $3\times10^{10}$~G for a birth period of 0.3~s, and few pulsars are born with such a field \citep{faucher2006}. Its detection also implies a source that stays active for $10^{4}$~yr or more \citep{lu2022},  longer than the active FRB life adopted here. A NS that gains its mass later, by accretion from a companion \citep[Channel~B of][]{ouyed2026}, is a possible parent, but we do not model that channel, and the origin of the sources among old stars remains open. The population synthesis of Section~\ref{sec:main-data} follows the stars from conversion onward, whatever the delay.

\subsection{Structure, field and energy}

We adopt a HS of mass $M_{\rm HS}=2\,M_\odot$ and radius $R_{\rm HS}=12$~km, inherited from the parent NS,  with a quark core of radius $R_{\rm c}=2$~km inside a fluid hadronic envelope. The core is a ferromagnet made of deconfined up and down quarks \citep{ouyed2026}. This is the starting hypothesis of the paper. Published work on dense quark matter allows such a core. Quark cores of two flavours are found in models of HSs \citep{buballa2004,klahn2007}, and ferromagnetism has been proposed for quark matter by three routes \citep{tatsumi2000,iwazaki2003,yoshiike2015}. Whether the centre of a massive star takes the ferromagnetic state or a colour-superconducting one is not settled; we follow \citet{ouyed2026} in taking it to be ferromagnetic (see Appendix~\ref{sec:structure} for details). Published estimates of the field range from $10^{15}$ to $10^{17}$~G \citep[][and the further works discussed by \citealt{ouyed2026}]{tatsumi2000,iwazaki2005}, and the QCD-magnetar framework favors $10^{17}$ G, which we adopt here \citep{ouyed2026}. At the conversion the envelope still carries the field of the parent, typically $10^{12.5}$~G at the surface of the star \citep{faucher2006}. Continued inward as a dipole, that field is about $7\times10^{14}$~G at the radius of the core, some 150 times weaker than the field of the core. A core field so much stronger than that of the envelope around it does not stay confined: it relaxes through buoyant flux ropes that rearrange the large-scale field into a dipole within about a second \citep{ouyed2026}. The surface field is then the dipole continuation of the core field,

\begin{equation}
B_{\rm HS}=B_{\rm c}\left(\frac{R_{\rm c}}{R_{\rm HS}}\right)^{3}
\simeq4.6\times10^{14}~{\rm G},
\label{eq:main-Bsurf}
\end{equation}
in the magnetar range. This rearrangement is over within about a second of the conversion, and the field of Eq.~(\ref{eq:main-Bsurf}) then holds at the surface of the star for the whole of the FRB phase. The bubbles of Section~\ref{sec:main-transport} are a separate and later process. They are shed by the interface at the surface of the core for as long as the ferromagnet maintains its field there, and, being closed loops of flux, they neither build the large-scale dipole nor take from it. The core holds a magnetic energy
\begin{equation}
E_{\rm c}\sim\frac{B_{\rm c}^{2}R_{\rm c}^{3}}{6}
\simeq1.3\times10^{49}~{\rm erg}.
\label{eq:main-Ecore}
\end{equation}
This is the energy of the field alone. The energy that orders the spins must exceed it for the ordered state to exist. We take the core to be one domain and that energy to resupply the field (Appendix~\ref{sec:structure}); Eq.~(\ref{eq:main-Ecore}) is then a lower limit to what the core can supply, by a margin that has not been calculated for quark matter, and the budgets given below are conservative. For comparison, the external dipole of the same star holds $B_{\rm HS}^{2}R_{\rm HS}^{3}/6\simeq6\times10^{46}$~erg, two hundred times less, and it is the external field that is usually set against the output of the most active repeaters \citep{zhang2025crisis}. A classical magnetar could hold as much as the quark core only if a field of $10^{16}$~G, as inferred inside 4U~0142+61 \citep{makishima2014}, filled the whole star, and that energy would lie beneath a solid crust, to be spent in heating the interior \citep{beloborodovli2016} and in X-ray bursts. In a QCD magnetar the energy is concentrated in a core a few kilometres in size, and what releases it is the hadron--quark interface at the surface of that core, about a centimetre thick. Table~\ref{tab:compare} sets the two stars side by side. The comparison with observations that follows reaches the core only through the field at the surface of the star, the size of the bubbles there, the energy of the store and the delay (Appendix~\ref{sec:interface}).

\begin{table}[t!]
\centering\footnotesize
\setlength{\tabcolsep}{2pt}
\caption{The classical magnetar and the QCD magnetar as FRB sources. See Section~\ref{sec:main-engine} and Appendix~\ref{app:engine}.}
\label{tab:compare}
\begin{tabular}{lll}
\hline\hline
 & Classical & QCD magnetar\\
\hline
Field from & dynamo or fossil & ferromagnetic core\\
Requires & fast spin or shear & $M\gtrsim2\,M_\odot$\\
Formed & in the SN & up to tens of Myr later\\
Energy store & $\sim10^{47}$~erg$^{a}$ & $\sim10^{49}$~erg (core)\\
Released as & heat, X-ray bursts & bubbles, at the pole\\
X-ray/radio energy & $\sim10^{5}$\,$^{b}$ & $\lesssim10^{-3}$\,$^{c}$\\
\hline
\end{tabular}
\tablecomments{$^{a}$ In the external field. An internal field of $10^{16}$~G filling the whole star \citep{makishima2014} would hold as much as the quark core, but beneath a solid crust with no open path at the poles. $^{b}$ $5\times10^{4}$--$2.5\times10^{5}$ in FRB~200428 \citep{Bochenek2020,Mereghetti2020,cook2024xray}. $^{c}$ Isotropic-equivalent energies, for the fixed beam of Section~\ref{sec:main-beam} (see Section~\ref{sec:main-xrays}).}
\end{table}

\begin{figure*}[t!]
\centering
\safeincludegraphics[width=0.98\textwidth]{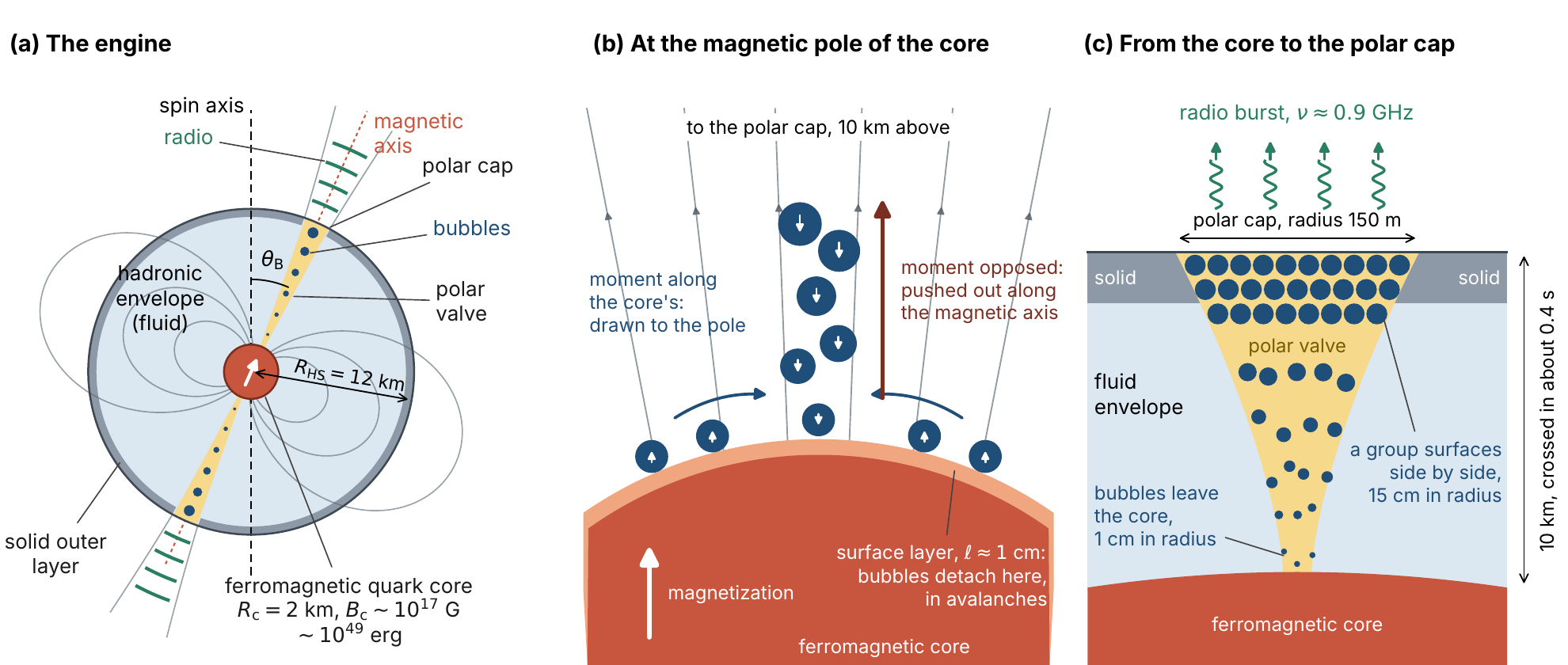}
\caption{The QCD magnetar as an FRB source (schematic, not to scale). (a) A ferromagnetic quark core inside a fluid hadronic envelope; the crust is solid except in a column beneath each magnetic pole, the polar valve, through which bubbles reach the polar cap. (b) The magnetic pole of the core. Bubbles are closed loops of flux that detach from the centimetre-thick interface at the surface of the core. One whose magnetic moment lies along that of the core is drawn over the surface to the pole; one whose moment is opposed is pushed out along the magnetic axis (Section~\ref{sec:main-valve}). (c) The bubbles expand as they rise, from 1~cm at the core to 15~cm at the surface, and a group that surfaces in the polar cap radiates a burst. See also Appendices~\ref{sec:valve} and \ref{sec:pole}.}
\label{fig:main-engine}
\end{figure*}

\subsection{Spin evolution and birth rate}

Three spin periods enter the model. The parent NS is born with a period $P_{\rm NS}$, about 0.3~s for radio pulsars \citep{faucher2006}. It spins down as a magnetic dipole, its period growing with its age $t$ as $P_{\rm NS}(1+t/t_{\rm NS,SpD})^{1/2}$, and it converts one spin-down time after its birth (Eq.~\ref{eq:main-tconv}). The QCD magnetar therefore starts with a period $P_{\rm HS}=P_{\rm NS}(1+t_{\rm conv}/t_{\rm NS,SpD})^{1/2} \simeq \sqrt2\,P_{\rm NS}$, 0.43~s in the median. It then spins down in its own, much stronger field. We write $P$, with no subscript, for its period when it is observed, a time $t$ after the conversion:
\begin{equation}
P=P_{\rm HS}\times \left(1 + \frac{t}{t_{\rm HS, SpD}}\right)^{1/2}\ ,
\label{eq:main-spindown}
\end{equation}
with 
$t_{\rm HS,SpD}
\simeq 12.5~{\rm yr}
\left(\frac{P_{\rm HS}}{0.43~{\rm s}}\right)^{2}
\left(\frac{B_{\rm HS}}{4.6\times10^{14}~{\rm G}}\right)^{-2}$ \citep[e.g.][]{shapiro1983}. 
Equivalently, $P^{2}=P_{\rm HS}^{2}+Ct$, with the spin-down constant $C=P_{\rm HS}^{2}/t_{\rm HS,SpD}=2P\dot P\simeq4.7\times10^{-10}~{\rm s^{2}~s^{-1}}$, which we use in Section~\ref{sec:main-observer} for the alignment of the magnetic axis.
The star emits FRBs for an active life $t_{\rm FRB}=300$~yr, a value set by the number of sources that CHIME/FRB records (Section~\ref{sec:main-population}), and by the end of it a star converted at 0.43~s has slowed to 2.1~s. The periods of FRB sources therefore run from about 0.4 to 2~s.

Two values of $P$ recur below. Because a star spends most of its active life at the longer periods, the median period of the population, observed at random ages, is 1.56~s. The stars that we identify with the most active repeaters (Section~\ref{sec:main-observer}) are somewhat older, with a median of 1.7~s. We take $P=1.7$~s as the fiducial period: wherever a number depends on the spin it is given for 1.7~s, with its scaling in $P$, unless another period is stated. Frequencies, durations and energies are given at the source throughout Sections~\ref{sec:main-engine}--\ref{sec:main-burst}; Section~\ref{sec:main-burst} states how they are received.

In the framework of \citet{ouyed2026} about one NS in ten is massive enough to convert, a formation rate of $\sim10^{4}$~Gpc$^{-3}$~yr$^{-1}$. With $t_{\rm FRB}=300$~yr this gives $3\times10^{6}$ active sources per Gpc$^{3}$. The CHIME/FRB sample requires a fifth of them (Section~\ref{sec:main-data}).

%%%%%%%%%%%%%%%%%%%%%%%%%%%%%%%%%%%%%
\section{Magnetic bubbles and their emergence}
\label{sec:main-transport}

\subsection{The surface of the core: the hadron--quark interface}
\label{sec:main-front}

The quark core forms by burning. Once the metastable state of the centre has ended (Section~\ref{sec:main-engine}), a conversion front moves outward through the hadronic matter and stops where the pressure has fallen to that of the transition; the stopped front is the surface of the core, where quark matter and hadronic matter meet, which we call the interface from here on. We write its thickness as $\ell_{\rm int}$. In \citet{ouyed2026} this thickness was an order-of-magnitude estimate. Confronting the model with FRB data fixes it. The bubbles shed by the interface have its thickness, they grow on the way to the surface (Eq.~\ref{eq:main-bubble-growth}), and their size there sets the frequency of the burst (Eq.~\ref{eq:main-frequency}). In the parameter survey of Section~\ref{sec:main-population} the bubble size that best matches the frequencies of Catalog~2 corresponds to $\ell_{\rm int}=1$~cm (Table~\ref{tab:main-parameters}), far thinner than the earlier estimate, and we adopt this value. What sets it is not derived here. The assumption made is that an interface which sheds bubbles and is resupplied with field from the core is kept about a centimetre thick; showing this is the first of the calculations listed in Section~\ref{sec:main-discussion}.

Across the interface the uniform field of the ferromagnetic core, $10^{17}$~G, gives way to the field outside it, so the interface carries the current that bounds the field of the core. We propose that pieces of the interface break away as closed loops of magnetic flux, each held together by its own current, with a radius of order $\ell_{\rm int}$ and a field of order $B_{\rm c}$. To order of magnitude, a piece detaches when its magnetic pressure exceeds the stress that holds it to the core,
\begin{equation}
\frac{B_{\rm b}^{2}}{8\pi}\gtrsim P_{\rm rest},
\label{eq:main-detach}
\end{equation}
where $B_{\rm b}\simeq B_{\rm c}$ is the field in the bubble and $P_{\rm rest}$ the restoring stress of the interface. Once detached, a bubble leaves the core readily. It is buoyant, and a bubble released near the magnetic pole of the core with its magnetic moment opposed to that of the core is also pushed outward by the field of the core, several hundred times more strongly than by buoyancy (Section~\ref{sec:main-valve}).

A bubble at the core holds $B_{\rm c}^{2}\ell_{\rm int}^{3}/6\simeq1.7\times10^{33}$~erg. The interface, from which the bubbles are drawn, holds $B_{\rm c}^{2}R_{\rm c}^{2}\ell_{\rm int}/2\simeq2\times10^{44}$~erg, the volume of about $10^{11}$ bubbles, and the core behind it $1.3\times10^{49}$~erg.

\subsection{Avalanches and groups}

The detachment of one bubble disturbs the interface around it and can trigger the detachment of its neighbours, which trigger others in turn. We call such an event an avalanche and the bubbles it releases a group; $N_{\rm G}$ is the number of bubbles in a group. When each detachment triggers on average one more, the avalanche is a critical branching process: the number of bubbles it releases is distributed as $N_{\rm G}^{-3/2}$, and an avalanche of $N_{\rm G}$ bubbles lasts of order $N_{\rm G}^{1/2}$ steps \citep{zapperi1995}. Avalanches with power-law sizes, with measured exponents of 1.3--1.7, are what a slowly driven ferromagnet shows when its magnetization reverses \citep{durin2006,durin2006stat}, and the core is a ferromagnet whose interface is being rearranged. We keep the power law and leave its exponent to be determined by the data,
\begin{equation}
p(N_{\rm G})\propto N_{\rm G}^{-\alpha},
\label{eq:main-avalanche}
\end{equation}
from a single bubble up to the largest group that the polar cap can hold (Section~\ref{sec:main-ceiling}). The CHIME/FRB population requires $\alpha=1.9$ (Section~\ref{sec:main-population}; Table~\ref{tab:main-parameters}). Most groups then hold one or two bubbles, and one in a thousand holds more than about two thousand. An FRB is one of the rare large groups.

\subsection{The rise through the envelope}

A bubble that has left the core is buoyant. Its magnetic flux is conserved as it rises, $B_{\rm b}R_{\rm b}^{2}=B_{\rm c}\ell_{\rm int}^{2}$, and its field relaxes toward that of its surroundings, the dipole field $B(r)=B_{\rm c}(R_{\rm c}/r)^{3}$. The bubble therefore expands as the field around it weakens, yielding
\begin{equation}
R_{\rm b,HS}=\ell_{\rm int}\left(\frac{R_{\rm HS}}{R_{\rm c}}\right)^{3/2}\simeq15~{\rm cm},
\label{eq:main-bubble-growth}
\end{equation}
and reaches the surface with a magnetic energy
\begin{equation}
E_{\rm b,HS}=\frac{B_{\rm HS}^{2}R_{\rm b,HS}^{3}}{6}\simeq1.1\times10^{32}~{\rm erg}.
\label{eq:main-Eb}
\end{equation}
In $R_{\rm b,HS}$ and $E_{\rm b,HS}$ the subscript HS marks the value of a bubble at the surface of the HS. The energy $E_{\rm b,HS}$ is about fifteen times less than the bubble carried at the core; the difference is the work the bubble does on the envelope as it expands, and it stays in the star as heat. For a buoyant rise limited by drag the speed is $v\simeq v_{\rm A}(\ell_{\rm int}/R_{\rm c})^{1/2}\simeq2.7\times10^{6}$~cm~s$^{-1}$, where $v_{\rm A}\simeq1.2\times10^{9}$~cm~s$^{-1}$ is the Alfv\'en speed at the core, so a bubble crosses the 10~km of envelope in about 0.4~s. This is the time for buoyancy alone; the push of the core on the bubbles that it expels along its magnetic axis (Section~\ref{sec:main-valve}) shortens it.

\subsection{The polar cap and the polar valve}
\label{sec:main-valve}

Radio waves leave the star along open field lines, and these are rooted in the polar cap. For a dipole the cap has a half-angle
\begin{equation}
\theta_{\rm pc}=\left(\frac{2\pi R_{\rm HS}}{cP}\right)^{1/2}
\simeq0.70^\circ\left(\frac{P}{1.7~{\rm s}}\right)^{-1/2},
\label{eq:main-pc}
\end{equation}
a radius $R_{\rm pc}=\theta_{\rm pc}R_{\rm HS}\simeq146$~m at 1.7~s, and covers a fraction $f_{\rm pc}\simeq\theta_{\rm pc}^{2}/4\simeq3.7\times10^{-5}$ of the stellar surface. Only bubbles that surface inside the cap can radiate to infinity. Two things must then happen: the bubbles must leave the core near its magnetic pole, so that they rise beneath the polar cap of the star, and they must get through the solid crust there.

\emph{Why the pole.} A bubble is a closed loop of flux and has a magnetic moment, and it is released next to a ferromagnet (Fig.~\ref{fig:main-engine}b). A bubble whose moment lies along that of the core is attracted to the region of strongest field and is drawn over the surface of the core toward its magnetic pole. A bubble whose moment is opposed is repelled by the core, and from the pole it is pushed out along the magnetic axis, toward the polar cap. Near the core an order-of-magnitude estimate puts this push at several hundred times the buoyancy (Eq.~\ref{eq:Fratio} of Appendix~\ref{sec:pole}). The bubbles that arrive beneath the polar cap, and come out through the polar valve described next, are therefore those released near the magnetic pole of the core with their moment opposed to it: the core drives them out along its axis, which is where the open field lines are. Those with their moment along that of the core are held to it and collect at the pole.

\emph{The polar valve.} The outer few hundred metres of the star are a solid crust, a lattice of nuclei as in a NS, whether the conversion leaves the old crust in place or removes it. Where the conversion has removed the crust, the exposed top of the envelope decompresses, nuclei form in it, and for the nuclear charges of a neutron-star inner crust \citep[e.g.][]{carreau2020} a new crust freezes from its base upward within hours to days. A bubble tens of centimetres across cannot cross several hundred metres of solid, so the model needs an open path beneath the magnetic pole.  Bubbles that arrive under the cap deposit their energy in a column as wide as the cap, about 150~m in radius, and can keep it molten while the rest of the crust is solid. We call this column the polar valve. This is the vent of the volcano pictured in the Introduction: the solid crust is the rock, the molten column the vent, and the bubbles erupt only while it is open. The bubbles then leave the star at its magnetic poles whether or not the old crust was ejected: the crustless star of \citet{ouyed2026} is not required, and the QCD magnetar need be open only at its poles, and only while it emits FRBs.

Keeping the column under one cap molten takes a power of order $10^{39}$~erg~s$^{-1}$ at $P=1.7$~s, because the base of the crust melts only at several $10^{9}$~K and matter held that hot loses its heat quickly (Appendix~\ref{sec:valve}).  For comparison, the population synthesis of Section~\ref{sec:main-data} needs 600 groups per second over the whole star, of 28 bubbles on average. That is $1.7\times10^{4}$ bubbles per second, each with $1.1\times10^{32}$~erg at the surface (Eq.~\ref{eq:main-Eb}), or $2\times10^{36}$~erg~s$^{-1}$ in all (Appendix~\ref{sec:mc-method}). The power that the open column takes is several hundred times this. The valve can therefore be open only while several hundred times that whole output is directed to the pole. Nearly all of the bubbles sent there must then give up their energy in the column as heat; those that surface and radiate, about 0.6 per second in the cap of the synthesis, carry a negligible part of it. Since each bubble takes from the core fifteen times the energy it has at the surface, a valve open without interruption would use the field energy of the core in a few decades. Unless the ordered matter renews the field much faster than that, the valve is open for a fraction of the time over an active life of centuries, and a star releases its bubbles in episodes. The most active repeaters behave in this way: their bursts come in spells, and in storms of hundreds of bursts per hour (Section~\ref{sec:main-active}). Appendix~\ref{sec:valve} gives the estimates.

\emph{The end of the FRB phase.} In this picture the FRB phase ends when the valve closes for good, not when the core stops shedding bubbles. The bubbles seen in radio do not exhaust the core: at the rate of the population synthesis its field energy would last $\sim10^{4}$~yr (Appendix~\ref{sec:budget}), far longer than the active life of 300~yr. The valve is the larger drain. While open it draws about $10^{40}$~erg~s$^{-1}$ from the core, so the field energy of Eq.~(\ref{eq:main-Ecore}), which is a lower limit to what the core can supply, pays for a few decades of open valve in all, about a tenth of the active life. Whenever the power sent to the pole falls below what the column needs, the column refreezes within hours to days (Appendix~\ref{sec:valve}), and the star is silent in radio until the supply recovers. The valve closes for good when the core can no longer send to the pole the power that reopening it takes. Whether this happens because the release weakens with age or because the valve has used most of the field energy is not established; $t_{\rm FRB}$ is not derived here but fixed by the number of CHIME/FRB sources. Bubbles shed after that arrive under a solid crust and give no radio emission.

Once the valve has closed for good the star is sealed. The energy that remains in the core, in its field and in the ordering of its spins, can then leave only as heat and X-ray bursts through the solid crust, and the star is an anomalous X-ray pulsar or a soft gamma repeater \citep{ouyed2026}: FRB sources and the Galactic magnetars would be the same objects at different ages (Section~\ref{sec:main-xrays}).

%%%%%%%%%%%%%%%%%%%%%%%%%%%%%%%%%%%%%
\section{Radio emission from bubble groups}
\label{sec:main-burst}

In Sections~\ref{sec:main-engine}--\ref{sec:main-burst} all frequencies, durations and energies are those at the source. From a source at redshift $z$ the observer receives the frequencies lower and the durations longer by $1+z$; a burst emitted at the frequency $\nu_{\rm b}$ of Eq.~(\ref{eq:main-frequency}) is received at $\nu_{\rm b}/(1+z)$. The gravitational redshift at the surface of the star, $1+z_{\rm g}=(1-2GM_{\rm HS}/R_{\rm HS}c^{2})^{-1/2}=1.40$, is the same for every star, since all have the same mass and radius. It is a single correction that amounts to a rescaling of two parameters, and we have not applied it. With it, the same received frequencies need bubbles 1.40 times smaller ($\ell_{\rm int}\simeq0.7$~cm), within the spread from star to star, and the same largest burst energy (Section~\ref{sec:main-ceiling}) needs a radio efficiency (Section~\ref{sec:main-energy}) of 0.2 in place of the 0.1 adopted; a group of given size lasts 1.40 times longer (Section~\ref{sec:main-duration}). The bending of light widens a beam emitted near the surface by up to the same factor in angle, and is not included either.

\subsection{The frequency}

A bubble is a closed loop of magnetic field, twisted about its axis and held by its own currents. Released at the surface, it oscillates as a whole. At the surface the density is far below $B_{\rm HS}^{2}/4\pi c^{2}\simeq2\times10^{7}$~g~cm$^{-3}$, so Alfv\'en waves travel at close to the speed of light, and the bubble rings at the frequency set by the time light takes to cross it,
\begin{equation}
\nu_{\rm b}=\frac{\chi c}{2\pi R_{\rm b,HS}}
\simeq0.9~{\rm GHz}
\left(\frac{\chi}{2.74}\right)
\left(\frac{R_{\rm b,HS}}{15~{\rm cm}}\right)^{-1}.
\label{eq:main-frequency}
\end{equation}
For the number $\chi$ we take the eigenvalue of the lowest transverse-magnetic mode of a spherical cavity, 2.74; the lowest transverse-electric mode has 4.49. A calculation of the modes of a twisted loop would replace $\chi$ by a number of the same order. A bubble that rings for about four cycles has a bandwidth of a quarter of its frequency, which is the median fractional bandwidth of the Catalog~2 bursts, $0.27\nu_{\rm b}$; we give every burst that bandwidth.

The frequency depends only on the size of the bubble, not on the field or on the number of bubbles in the burst. A bubble that started 1~cm in radius at a 2~km core radiates at 0.9~GHz. In Catalog~2 the peak frequencies do not fall with distance, as they would if every star had the same bubble size, so the size must differ from star to star; we give $\ln\ell_{\rm int}$ a normal distribution of width 0.48 about $\ell_{\rm int}=1$~cm, and Eq.~(\ref{eq:main-bubble-growth}) carries the same spread to the radius of the bubbles at the surface and to their frequency.

\subsection{The energy}
\label{sec:main-energy}

One bubble is far too weak to be seen, and being about a wavelength across it radiates in nearly all directions. An FRB is the emission of a group. The bubbles of a group come from one avalanche, have the same size and surface next to one another, and the energy available to them is the sum of their magnetic energies, of which a fraction $\eta_{\rm rad}$ is radiated in radio:
\begin{equation}
E_{\rm rad}=\eta_{\rm rad}N_{\rm G}E_{\rm b,HS}\propto\eta_{\rm rad}B_{\rm HS}^{2},
\label{eq:main-radio-energy}
\end{equation}
where we recall that $N_{\rm G}$ is the number of bubbles in the group, and the proportionality holds for a group of given size because $E_{\rm b,HS}\propto B_{\rm HS}^{2}$ (Eq.~\ref{eq:main-Eb}). The energies add; no factor $N_{\rm G}^{2}$ enters. Where bunches of charges radiate coherently, the power grows as the square of the number of charges. Here no charges need to be bunched: each bubble radiates the energy of its own oscillation, and bubbles that ring in step change the direction in which the radio goes (Section~\ref{sec:main-beam}), not its total. The radio efficiency $\eta_{\rm rad}$ is the one free number of the emission. The observed energy ceiling fixes the product $\eta_{\rm rad}B_{\rm HS}^{2}$ (Section~\ref{sec:main-ceiling-data}), which for the adopted field gives $\eta_{\rm rad}=0.1$. That is a thousand times the $10^{-4}$ often assumed for magnetospheric models. In a magnetospheric flare the energy goes mostly into particles and X-rays and the radio waves are a by-product. In a bubble the energy is stored in an oscillation that is already at the radio frequency, in a loop about a wavelength across.

\subsection{The beam}
\label{sec:main-beam}

\begin{figure}[t!]
\centering
\safeincludegraphics[width=0.9\columnwidth]{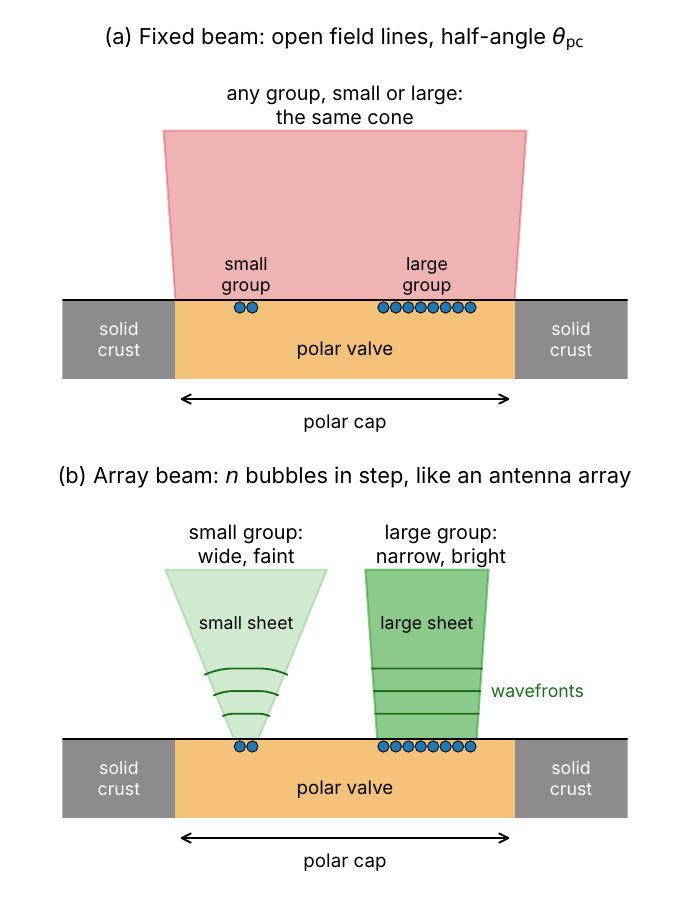}
\caption{The two models of the beam (schematic, not to scale). In both, the bubbles of a group reach the polar cap through the open polar valve and radiate the same energy. Two groups, a small one and a large one, are drawn in each panel to compare them; they do not surface together. (a) Fixed beam: the radio of any group, small or large, fills the same cone, that of the open field lines above the cap, of half-angle $\theta_{\rm pc}$ ($0.70^\circ$ at $P=1.7$~s). 
(b) Array beam: the bubbles of a group surface in sheets of $n=N_{\rm G}^{1/2}$ bubbles that ring in step (each sheet is drawn edge-on, with its wavefronts), and a sheet radiates like the elements of an antenna array into a cone of half-angle $(4/9.6\,n)^{1/2}$, wide and faint for a small group, narrow and bright for a large one. See Section~\ref{sec:main-beam} and Appendix~\ref{app:array}.}
\label{fig:beams}
\end{figure}

How the radio of a group is distributed in angle decides the energy an observer infers, and it is the least certain part of the emission. We therefore consider two models of the beam (Fig.~\ref{fig:beams}). They differ only in the solid angle into which a group radiates. Everything before that is the same in both: the bubbles reach the polar cap through the open polar valve (Section~\ref{sec:main-valve}), and a group radiates the energy of Eq.~(\ref{eq:main-radio-energy}).

\emph{Fixed beam.} The simplest is that the radio of every group, whatever its size, fills the solid angle of the open field lines above the cap, $\Omega_{\rm f}=\pi\theta_{\rm pc}^{2}$. The beam is fixed in the sense that its width is set by the cap and not by the group. An observer inside the beam then infers an isotropic-equivalent energy
\begin{equation}
E_{\rm G,iso}=\frac{4\pi}{\Omega_{\rm f}}E_{\rm rad}
=\frac{\eta_{\rm rad}N_{\rm G}E_{\rm b,HS}}{f_{\rm pc}},
\label{eq:main-Eiso}
\end{equation}
larger than the energy radiated by $1/f_{\rm pc}\simeq2.7\times10^{4}$ at the fiducial period of 1.7~s (Section~\ref{sec:main-engine}). The isotropic-equivalent energy is what the catalogs list. Where we compare with observations we write it simply as $E$, that is $E\equiv E_{\rm G,iso}$, and its largest value as $E_{\max}$; $E_{\rm rad}$ remains the energy actually radiated. 

\emph{Array beam.} A beam as narrow as the cap needs many bubbles side by side, ringing in step, over a patch many wavelengths wide. Bubbles that surfaced one at a time would not provide this, but bubbles held in the molten column of the polar valve, beneath the cap (Fig.~\ref{fig:main-engine}a), come out side by side. 
We suppose that a group surfaces one step of its avalanche at a time (Section~\ref{sec:main-transport}). We call the bubbles that surface together in one step a sheet: they lie side by side on the cap, one bubble thick. A group of $N_{\rm G}$ bubbles has $N_{\rm G}^{1/2}$ steps, so it surfaces as $N_{\rm G}^{1/2}$ sheets of $n=N_{\rm G}^{1/2}$ bubbles each, and we suppose that the bubbles of one sheet ring in step.
Like the elements of an antenna array, $n$ bubbles in step send their radio into a beam whose solid angle shrinks as $1/n$ and whose brightness grows as $n$. An antenna of area $A$ has a gain $4\pi A/\lambda^{2}$ over an isotropic source. For $n$ bubbles packed side by side $A=n\,(2R_{\rm b,HS})^{2}$, and with the wavelength $\lambda=2\pi R_{\rm b,HS}/\chi$ of Eq.~(\ref{eq:main-frequency}) the gain is $4\chi^{2}n/\pi\simeq9.6\,n$. The beam then has a half-angle $(4/9.6\,n)^{1/2}$, which narrows as the group grows. To give the scale, it is $9^\circ$ for a group of 300 bubbles, about the smallest that CHIME records from $z=0.1$ (Appendix~\ref{sec:coherent}), $4^\circ$ for an intermediate group of $10^{4}$, and $1^\circ$ for the largest group that the cap can hold (Section~\ref{sec:main-ceiling}). The isotropic-equivalent energy of a group becomes
\begin{equation}
E_{\rm G,iso}=9.6\,\eta_{\rm rad}E_{\rm b,HS}N_{\rm G}^{3/2}.
\label{eq:main-Earray}
\end{equation}
For the bubbles of a sheet to ring in step they must start within a quarter of a period, 0.3~ns. What times the release of a sheet so sharply has yet to be identified, and it is the assumption on which this beam rests.

The fixed beam is the simpler model, since one solid angle serves for all groups, and the five parameters were determined with it. The array beam needs no imposed solid angle, and it brings several observables closer to the data, at a cost in others (Section~\ref{sec:main-twobeams}). We carry both through the comparison with the data.

\subsection{The largest burst}
\label{sec:main-ceiling}

The cap is finite, so the energy of a group is bounded. Bubbles still rising below the surface belong to later groups, and a group fills at most a slab of the cap one bubble deep, of area $\pi R_{\rm pc}^{2}$ and thickness $2R_{\rm b,HS}$. This holds
\begin{equation}
N_{\rm cap}\simeq1.4\times10^{6}
\left(\frac{P}{1.7~{\rm s}}\right)^{-1}
\left(\frac{R_{\rm b,HS}}{15~{\rm cm}}\right)^{-2}
\label{eq:main-Ncap}
\end{equation}
bubbles, and with the fixed beam the largest isotropic-equivalent energy of a burst is
\begin{equation}
E_{\max}=\eta_{\rm rad}B_{\rm HS}^{2}R_{\rm HS}^{2}R_{\rm b,HS}
\simeq4.5\times10^{41}~{\rm erg}.
\label{eq:main-Emax}
\end{equation}
The polar-cap angle has cancelled. A slower star has a smaller cap and so a smaller largest group, but it beams its radiation into a narrower angle, and the two effects compensate. The ceiling is therefore on the energy of a burst and not on its luminosity. It does not depend on the duration of the burst, on the spin period, or on whether the source repeats. It depends on the surface field, the efficiency and the size of the bubbles, and since the same size fixes the frequency,
\begin{equation}
E_{\max}\,\nu_{\rm b}\simeq4\times10^{50}~{\rm erg~Hz}:
\label{eq:main-Emaxnu}
\end{equation}
the ceiling falls as $1/\nu_{\rm b}$. 

The ceiling does not rest on the fixed beam alone. One of the same form, with a coefficient of about one half, follows when the beam is formed by the bubbles themselves, with no reference to the polar cap, provided that all the bubbles of a group ring in step (this is not the array beam, which is taken up next): on a curved star an array stops gaining once its patch is wider than $(\lambda_{\rm b} R_{\rm HS})^{1/2}\simeq64$~m, where $\lambda_{\rm b}=c/\nu_{\rm b}\simeq34$~cm is the wavelength (Appendix~\ref{sec:Emax}).

With the array beam of Eq.~(\ref{eq:main-Earray}), in which only the bubbles of one sheet ring in step and not the whole group, 
the largest energy is $E_{\max}^{\rm arr}=9.6\,\eta_{\rm rad}E_{\rm b,HS}N_{\rm cap}^{3/2}$, where the superscript marks the array beam. It does not depend on the frequency, and it falls with the spin period, from $1.5\times10^{42}$~erg at 0.43~s to $1.4\times10^{41}$~erg at 2.1~s. The two beam models thus make different predictions for how the largest burst energy scales, with frequency in one case and with spin in the other, and this is the cleanest way to tell them apart (Section~\ref{sec:main-predictions}; Appendix~\ref{sec:predictions}).

\subsection{The duration}
\label{sec:main-duration}

A burst lasts as long as its group takes to surface. The rise delays the bubbles of a group alike, so the group surfaces over the time it took to leave the core. An avalanche of $N_{\rm G}$ bubbles lasts of order $N_{\rm G}^{1/2}$ steps, and we take one step to be the time a disturbance needs to cross the quark core at the sound speed of relativistic matter, $c/\sqrt3$:
\begin{equation}
t_{\rm av}=t_{\rm step}N_{\rm G}^{1/2},
\qquad
t_{\rm step}=\frac{\sqrt3\,R_{\rm c}}{c}\simeq11.6~\mu{\rm s}.
\label{eq:main-tav}
\end{equation}
A group of $10^{4}$ bubbles surfaces in 1.2~ms, and the largest group of a star at the median period of the population, 1.56~s (Section~\ref{sec:main-engine}), in 15~ms. These are the millisecond durations of FRBs. They follow from the size of the core and the number of bubbles, with $t_{\rm step}$ the one assumed timescale. For an inclined star the line of sight may sweep across the emitting patch in less than $t_{\rm av}$, and the observer sees the burst for the shorter of the two times (Appendix~\ref{sec:duration}). Because the duration is set by the number of bubbles, it is tied to the energy: it grows with the isotropic-equivalent energy of the burst, $E$ (Section~\ref{sec:main-beam}), as $E^{1/2}$ with the fixed beam and as $E^{1/3}$ with the array beam.

The brightness temperature of such a burst is very high, $\sim10^{43}$~K, which rules out incoherent emission but sets no limit on a macroscopic current radiating as an antenna; the field of the wave at the cap is $7\times10^{4}$ times weaker than $B_{\rm HS}$. Whether a strong wave made near the star can cross the magnetosphere and the wind is debated \citep{beloborodov2021,beloborodov2023,golbraikh2023,sobacchi2024}. The routes of escape that have been proposed require propagation nearly along the field \citep{qu2022,lyutikov2023escape}, a condition that a beam confined to the open field lines of the polar cap, within 0.012~rad of the magnetic axis, satisfies (Appendix~\ref{sec:escape}). The radiation is linearly polarized, with a position angle set by the direction of the field at the emitting group.

\subsection{Who sees the burst}
\label{sec:main-observer}

The cap turns with the star. We take the fixed beam here, whose edge is the edge of the cap. Let $\theta_{\rm B}$ be the angle between the magnetic and spin axes and $\theta_{\rm los}$ that between the spin axis and the line of sight (los). For an inclined star the cap points at the observer once per turn, for
\begin{equation}
t_{\rm pc}\simeq\frac{\theta_{\rm pc}P}{\pi}\simeq6.6~{\rm ms}\left(\frac{P}{1.7~{\rm s}}\right)^{1/2},
\label{eq:main-tpc}
\end{equation}
a fraction $f_{\rm rot}=\theta_{\rm pc}/\pi\simeq3.9\times10^{-3}$ of the turn. The star releases groups at all times, but the observer sees only those that surface in the cap during the few milliseconds in which the cap points at the observer. The bursts of an inclined star therefore arrive in a window a few milliseconds wide, once per turn, and their arrival times carry the spin period.

The exception is a star whose magnetic axis and line of sight both lie close to its spin axis. If
\begin{equation}
\theta_{\rm B}+\theta_{\rm los}<\theta_{\rm pc},
\label{eq:main-aligned}
\end{equation}
the line of sight never leaves the cap. We call this a star seen on every turn. Its bursts arrive at all rotational phases and carry no sign of the spin, although the star rotates like any other, and the observer sees all the groups that surface in its cap instead of a fraction $f_{\rm rot}$ of them: it appears $1/f_{\rm rot}=\pi/\theta_{\rm pc}\simeq260\,(P/1.7~{\rm s})^{1/2}$ times more active than the same star seen at an inclination.

Such stars exist because the inclination evolves. The torque of the magnetosphere reduces it only modestly \citep{philippov2014}. Internal dissipation does more. The internal magnetic field, through its root-mean-square value over the star, deforms the star by an ellipticity $\epsilon_{\rm mag}$, the deformed star precesses freely with period $P_{\rm prec}=P/\epsilon_{\rm mag}$, and dissipation in its interior damps the precession. For a star flattened along its magnetic axis, as a mainly poloidal core field makes it, damping brings the magnetic axis onto the spin axis \citep{jonesandersson2002}. Writing the damping time as $t_{\rm damp}=\zeta_{\rm mag}P_{\rm prec}$ with $\zeta_{\rm mag}=3\times10^{4}$, within the range estimated for NSs \citep{alparsauls1988,Li2026}, the inclination falls by
\begin{equation}
N_e=\frac{\epsilon_{\rm mag}}{\zeta_{\rm mag}}\,\frac{2\,(P-P_{\rm HS})}{C}
\label{eq:main-friction}
\end{equation}
$e$-folds as the star spins down, where $C=4.7\times10^{-10}~{\rm s^{2}~s^{-1}}$ is the spin-down constant of Section~\ref{sec:main-engine}. For the typical star, deformed as its surface field alone would deform it ($\epsilon_{\rm mag}\sim4\times10^{-7}$), this is negligible. For the most strongly deformed stars, with $\epsilon_{\rm mag}\gtrsim3\times10^{-5}$, it is large: in the population 6.6\% of the stars end with $\theta_{\rm B}<0.05^\circ$. About three stars in a million then also have an observer inside the cap. The fraction of aligned stars depends on the distribution of the deformation, which was fixed beforehand and is not one of the five fitted parameters (Appendices~\ref{sec:spin} and \ref{sec:mc-method}).

\begin{figure}[t!]
\centering
\safeincludegraphics[width=0.9\columnwidth]{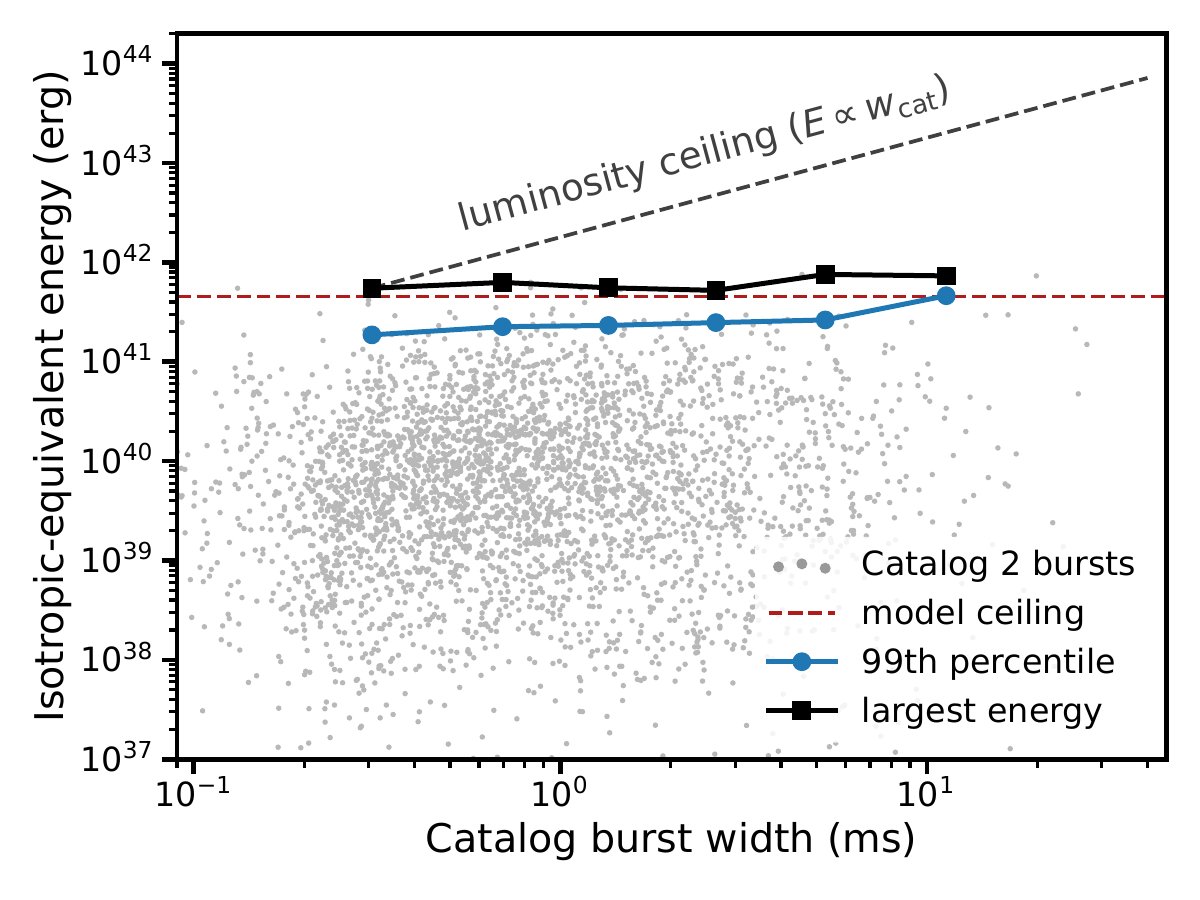}
\caption{Burst energy against catalog width for 3419 events of CHIME/FRB Catalog~2 (grey), with redshifts estimated from the dispersion-measure excess. Black squares: largest energy in each bin of width. Blue circles: 99th percentile. Red dashed line: the ceiling of Eq.~(\ref{eq:main-Emax}), $4.5\times10^{41}$~erg, for $\eta_{\rm rad}=0.1$, the adopted surface field and $R_{\rm b,HS}=14.7$~cm. Grey dashed line: what a ceiling on luminosity would give, a largest energy that grows as $w_{\rm cat}$, drawn through the first bin. The largest energy does not grow with the width. See Section~\ref{sec:main-ceiling-data} and Appendix~\ref{sec:ceiling}.}
\label{fig:ceiling}
\end{figure}

\begin{figure}[t!]
\centering
\safeincludegraphics[width=0.9\columnwidth]{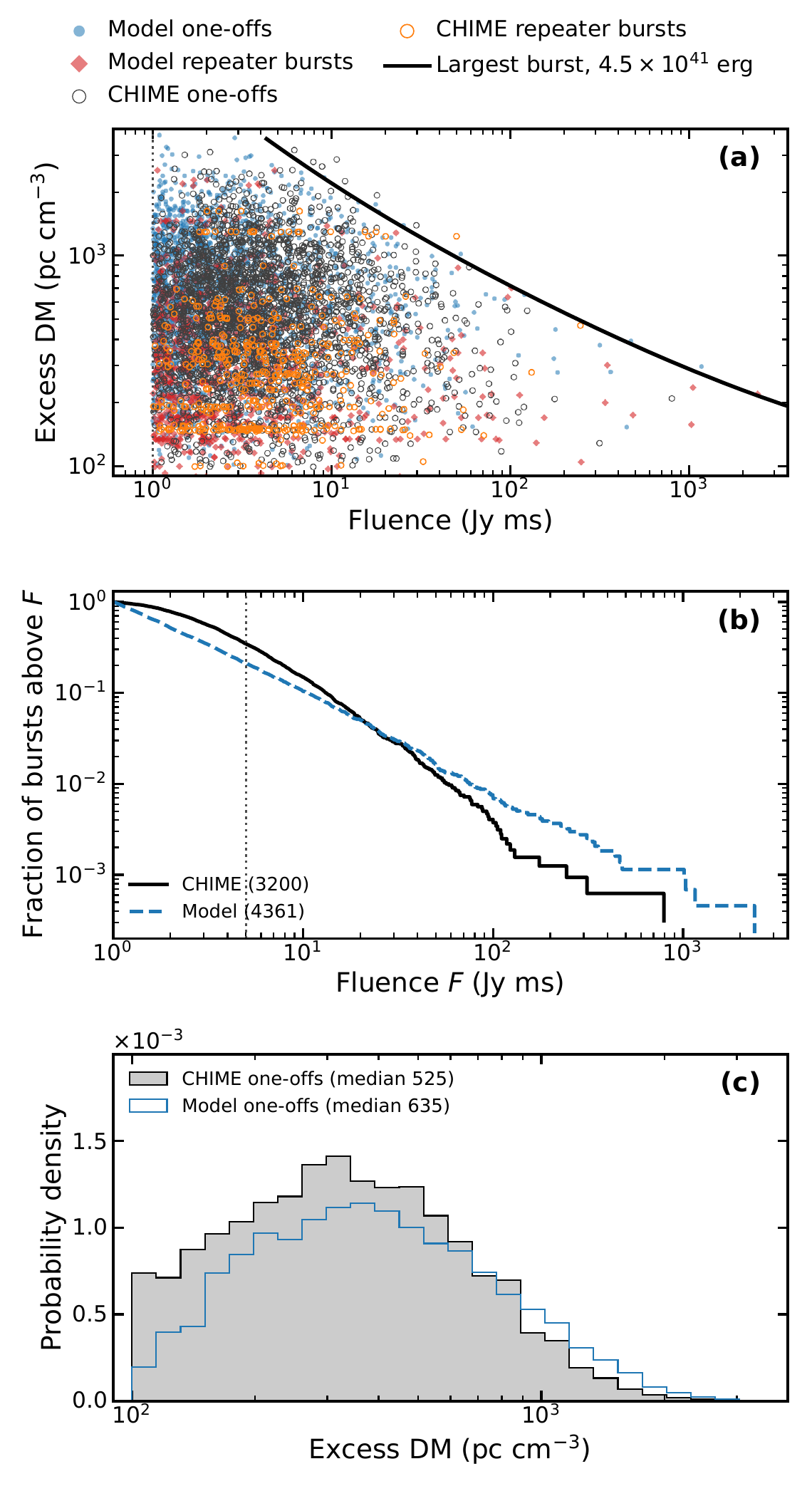}
\caption{The population synthesis with the fixed beam against CHIME/FRB Catalog~2 without FRB~20220912A, for bursts above 1~Jy~ms. (a) Excess dispersion measure against fluence. Of the 4361 model bursts, 3133 drawn at random are shown, about as many as the catalog has above 1~Jy~ms. The excess dispersion measure of a model source is ${\rm DM_{ex}}=1000z+80$~pc~cm$^{-3}$. The first term approximates the Macquart relation \citep{macquart2020}, with a scatter of 30\% for the spread at a given distance; the second is the contribution adopted for the host galaxy and the Galactic halo. The line is the fluence of the largest burst of the model, $4.5\times10^{41}$~erg, at each distance: 0.32\% of the model bursts lie beyond it, through that scatter alone, and 0.25\% of the catalog bursts. (b) Fraction of bursts above a given fluence, one value for each catalog event. Above 5~Jy~ms (dotted line) $D_{\rm KS}=0.09$; above 1~Jy~ms it is 0.27, the model having more bursts between 1 and 5~Jy~ms. With every catalog entry counted, sub-bursts included, as in Table~\ref{tab:main-comparison}, the two values are 0.07 and 0.29. (c) Excess dispersion measure of the one-off sources, with medians of 635 and 525~pc~cm$^{-3}$. See Section~\ref{sec:main-population} and Appendix~\ref{sec:pop-results}.}

\label{fig:dmfluence}
\end{figure}

Repeaters and sources recorded once (one-offs) are therefore not two kinds of star. Every star draws its inclination and its line of sight from the same distributions and releases groups in the same way. Which stars are recorded once, which repeat, and which repeat without showing a period is decided by distance, geometry and the time a telescope spends on them.

\begin{table}[t!]
\centering\footnotesize
\setlength{\tabcolsep}{3pt}
\caption{Quantities of the model. The five in the lower part are the values that best match CHIME/FRB Catalog~2 in a survey of parameter space; the others were fixed beforehand. See Sections~\ref{sec:main-engine}--\ref{sec:main-burst}; the full list is in Table~\ref{tab:free} (Appendix~\ref{sec:params}).}
\label{tab:main-parameters}
\begin{tabular}{lll}
\hline\hline
Quantity & Value & Set by\\
\hline
$M_{\rm HS}$, $R_{\rm HS}$ & $2\,M_\odot$, 12~km & \citet{ouyed2026}\\
$R_{\rm c}$, $B_{\rm c}$ & 2~km, $10^{17}$~G & \citet{ouyed2026}\\
$B_{\rm HS}$ & $4.6\times10^{14}$~G & Eq.~(\ref{eq:main-Bsurf})\\
$P_{\rm NS}$ & $300\pm150$~ms & radio pulsars$^{a}$\\
$t_{\rm step}$ & 11.6~$\mu$s & Eq.~(\ref{eq:main-tav})\\
\hline
$R_{\rm b,HS}$ & 14.7~cm$^{b}$ & frequency of the bursts\\
$\eta_{\rm rad}$ & 0.1 & largest burst energy\\
$\alpha$ & 1.9 & energies, distances, repeaters\\
$r_{\rm G}$ & 600~s$^{-1}$ & how often a star bursts\\
$t_{\rm FRB}$ & 300~yr & number of active stars\\
\hline
\end{tabular}
\tablecomments{$^{a}$ \citet{faucher2006}. $^{b}$ Median, for $\ell_{\rm int}=1$~cm at the core; log-normal spread of 0.48 from star to star. $r_{\rm G}$ is the rate of groups over the whole star and $t_{\rm FRB}$ the active life. The complete list is in Table~\ref{tab:free}.}
\end{table}

%%%%%%%%%%%%%%%%%%%%%%%%%%%%%%%%%%%%%
\section{Comparison with observations}
\label{sec:main-data}

\subsection{An energy ceiling, not a luminosity ceiling}
\label{sec:main-ceiling-data}

Equation~(\ref{eq:main-Emax}) says that the largest energy of a burst does not depend on its duration. If instead the luminosity of a burst were bounded, at some $L_{\max}$, the largest energy of a burst of width $w$ would be $L_{\max}w$ and would grow in proportion to the width. Figure~\ref{fig:ceiling} tests this with the 3419 events of CHIME/FRB Catalog~2 \citep{chime2026cat2} that have a measured fluence and width, repeaters and one-offs together; $w_{\rm cat}$ is the width listed in the catalog and the energies use distances estimated from the dispersion measure. The largest energy is $10^{41.7}$--$10^{41.9}$~erg in each of six bins of width between 0.1 and 40~ms. Across a factor of 400 in duration it varies as $w_{\rm cat}^{0.08\pm0.12}$, and the 99th percentile as $w_{\rm cat}^{0.21\pm0.10}$, where a ceiling on luminosity would give an exponent of one. The envelope of the FRB population is one of energy.

The value of the ceiling is the one place where $\eta_{\rm rad}$ enters: with $\eta_{\rm rad}=0.1$, Eq.~(\ref{eq:main-Emax}) lies just below the envelope. Eight of the 3419 events then lie above it, the largest by a factor of 1.7, and the simulated population of Section~\ref{sec:main-population}, passed through the same rough distance estimate, has as many bursts above the ceiling as the catalog does, to within a factor of two (Appendix~\ref{sec:ceiling}). The value is set by the data; the independence of duration is the test, and no parameter was adjusted to it. Repeaters and one-offs share it: the energy function of the CHIME population cuts off at $2.4^{+5.4}_{-1.6}\times10^{41}$~erg \citep{shin2023}, the bursts of FRB~20220912A have a characteristic maximum that agrees with that of one-off FRBs \citep{ouldboukattine2024}, and the brightest burst of FRB~20240114A in 4200~h reaches the ceiling or exceeds it by a factor of up to 1.8 \citep{ouldboukattine2026}. Since the ceiling varies as $B_{\rm HS}^{2}$, a shared value means surface fields within a factor of a few of one another; the most energetic burst known, FRB~20220610A \citep{ryder2023}, requires a field about twice that adopted. The fall of the ceiling with frequency expected for the fixed beam is not seen within the CHIME band, which holds few events at its upper end; the comparison of two instruments is the proper test (Section~\ref{sec:main-predictions}).

\subsection{The CHIME/FRB population}
\label{sec:main-population}

We spread $2.4\times10^{8}$ QCD magnetars uniformly in comoving volume out to $z=2$; with this number the synthesis records about as many sources as CHIME/FRB did. Each is a HS followed from its conversion onward, and is given an age since conversion between zero and $t_{\rm FRB}$, a spin, an inclination, a line of sight, a bubble size and a daily CHIME exposure (Appendix~\ref{sec:mc-method}). Each star releases groups at a rate $r_{\rm G}=600$~s$^{-1}$ over its whole surface throughout an active life $t_{\rm FRB}=300$~yr, and we observe the stars for five years as CHIME/FRB does, above 1~Jy~ms. We use the fixed beam here and take up the array beam in Section~\ref{sec:main-twobeams}. Five quantities were set by the best match to Catalog~2 in a survey of parameter space (Table~\ref{tab:main-parameters}), each tied mainly to one feature of the data.

The rate at which CHIME records bursts from a star is the rate of groups ($r_{\rm G}$) multiplied by the probabilities that a group surfaces in the cap ($f_{\rm pc}$), that the cap then faces the observer ($f_{\rm rot}$), that the group is bright enough ($f_{F_{\min}}$) and that the source is in the beam of the telescope ($f_{\rm transit}$):
\begin{equation}
r_{\rm det}=r_{\rm G}\,\frac{f_{\rm pc}\,f_{\rm rot}\,f_{F_{\min}}\,f_{\rm transit}}{1+z}.
\label{eq:main-rdet}
\end{equation}
An inclined star with $P=1.7$~s puts one group in its cap every 45~s and shows one to the observer every 3.3~h. At $z=0.1$ one group in 180 is bright enough, and CHIME watches the source for three minutes a day, so 0.15 bursts are expected in five years: the star is recorded with a probability of 14\%, and one recorded star in fourteen repeats. At $z=1$ the same star is almost never recorded. The same star seen on every turn would give 38 bursts at $z=0.1$. Most sources are thus recorded once because a detectable group is a rare event for any one star, and the repeaters of the model are mostly nearby inclined stars that CHIME watches for long each day, with a median daily exposure of 18~min against 4.3~min for the sources recorded once. The synthesis spreads the release evenly over the star, so that a fraction $f_{\rm pc}$ of the groups surfaces in the cap; if the core sends its bubbles to the pole, $r_{\rm G}$ is smaller but the rate in the cap, which is what the data constrain, is the same.

We compare with Catalog~2 without the hyperactive FRB~20220912A, which alone supplies 40\% of the waiting times of the catalog and is treated in Section~\ref{sec:main-active}: 3843 events from 3357 sources. The synthesis records 3485 sources and 4361 bursts. Table~\ref{tab:main-comparison} and Fig.~\ref{fig:dmfluence} summarize the comparison; differences between distributions are measured by the Kolmogorov--Smirnov distance $D_{\rm KS}$. The widths, the independence of the ceiling from duration and the comparisons with FAST below were not fitted.

\begin{table*}[t!]
\centering\footnotesize
\setlength{\tabcolsep}{6pt}
\caption{The model, with each of the two beam models, against observations. The five parameters are the same in both columns. The survey with the array beam was made for the share of repeaters, the distances and the energies; entries marked \nodata\ have not been computed with it (Section~\ref{sec:main-twobeams}). See Sections~\ref{sec:main-population}--\ref{sec:main-windows}.}
\label{tab:main-comparison}
\begin{tabular}{lccc}
\hline\hline
Quantity & Fixed beam & Array beam & Observed\\
\hline
\multicolumn{4}{l}{\emph{CHIME/FRB Catalog~2}}\\
Recorded sources$^{a}$ & 3485 & 1015 & 3357\\
Share of sources that repeat & 10.0\% & $5.6\pm0.7$\% & 2.3\%\\
Energy of one-offs, median $\log E$ (erg) & 39.94 & 39.81 & 39.93\\
\quad $D_{\rm KS}$ of the distribution & 0.03 & 0.08 & \nodata\\
Excess DM of one-offs, median (pc~cm$^{-3}$) & 635 & 549 & 525\\
Fluences above 5~Jy~ms, $D_{\rm KS}$ & 0.07 & \nodata & \nodata\\
Fluence, 90th and 99th percentiles of one-offs (Jy~ms) & 10, 50 & \nodata & 13, 59\\
Width, median (ms)$^{b}$ & 0.53 & \nodata & 0.72\\
Bursts per repeater, mean & 3.5 & \nodata & 7.4\\
Waiting time, median (d) & 160 & \nodata & 27\\
Largest burst energy ($10^{41}$~erg) & 4.5 & 1.4--15$^{c}$ & 5--8\\
\hline
\multicolumn{4}{l}{\emph{Single sources}}\\
Faintest burst (erg) & $3\times10^{35}$ & $10^{32}$ & $10^{32}$--$10^{33}$\,$^{d}$\\
Duration at $2\times10^{38}$~erg, source seen on every turn (ms)$^{e}$ & 0.6 & 2.4 & 3.4\\
Duration grows with energy as & $E^{1/2}$ & $E^{1/3}$ & $E^{0.19}$--$E^{0.25}$\,$^{f}$\\
\hline
\end{tabular}
\tablecomments{$^{a}$ From $2.4\times10^{8}$ stars with the fixed beam and $8\times10^{7}$ with the array beam. $^{b}$ Model durations multiplied by 0.3 to compare with the catalog width, the standard deviation of a fitted Gaussian. $^{c}$ From a spin period of 2.1~s to one of 0.43~s; 2.2 at the median period of the population, 1.56~s. $^{d}$ FRB~20200120E \citep{nimmo2023}. The model values are for one bubble; the array value uses the gain derived for many bubbles and is uncertain by an order of magnitude for one. $^{e}$ For bubbles that radiate in the FAST band from the redshift of FRB~20240114A; observed: median equivalent width of its bursts at $10^{38}$--$10^{38.5}$~erg (Fig.~\ref{fig:widthenergy}). $^{f}$ FRB~20240114A (Fig.~\ref{fig:widthenergy}) and three repeaters \citep{xiao2022}. Entries marked \nodata\ have not yet been computed with the array beam. Full comparisons are in Appendices~\ref{sec:pop-results} and \ref{app:array}.}
\end{table*}

\begin{figure}[tb!]
\centering
\safeincludegraphics[width=0.9\columnwidth]{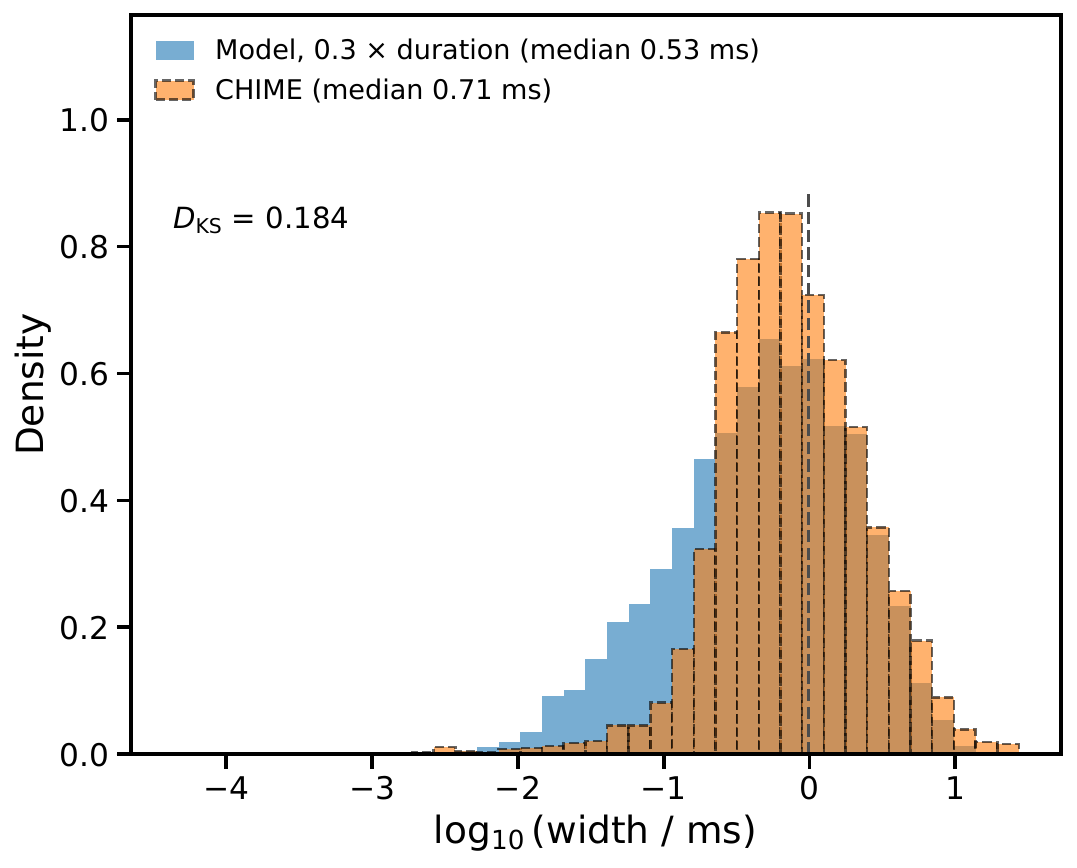}
\caption{Burst widths of the population synthesis, the durations of Section~\ref{sec:main-duration} multiplied by 0.3 to match the definition of the catalog width, for the 4361 recorded bursts, and
the widths of CHIME/FRB Catalog~2: medians 0.53 and 0.72~ms. The dashed
line marks 1~ms. See also Appendix~\ref{sec:pop-results}.}
\label{fig:width}
\end{figure}

The isotropic-equivalent energies of the one-off bursts match those of the catalog: the 10th, 50th and 90th percentiles of $\log E$ ($E$ in erg) are 38.79, 39.94 and 40.85 against 38.78, 39.93 and 40.82 ($D_{\rm KS}=0.03$), and the median energy of the repeater bursts is within 0.07~dex. The one-offs lie farther than the repeaters, as observed, with median excess dispersion measures of 635 and 338~pc~cm$^{-3}$ against 525 and 353 (Fig.~\ref{fig:dmfluence}c). Above 5~Jy~ms the fluences follow the catalog ($D_{\rm KS}=0.07$ with every catalog entry counted, 0.09 with one value per event), and so does the bright end of the one-offs (Fig.~\ref{fig:dmfluence}b). In the plane of fluence and dispersion measure the model bursts fill the region that the catalog bursts fill, and the largest energy of the model bounds both (Fig.~\ref{fig:dmfluence}a). The widths have medians of 0.53 and 0.72~ms (Fig.~\ref{fig:width}), and the bursts of stars seen on every turn are longer than those of inclined stars, 1.2~ms against 0.50~ms in the median, a difference in the same direction as that between repeaters and one-offs in the catalogs \citep{Pleunis2021}, although most repeaters of the model are inclined stars. Three model sources record 30 bursts or more, as three do in the catalog. The stars needed are available. CHIME sees 60\% of the sky, so the 3357 sources of the sample require $3.9\times10^{8}$ active stars over the whole sky out to $z=2$. The birth rate of Section~\ref{sec:main-engine} provides $3\times10^{6}$~Gpc$^{-3}$ in a volume of 628~Gpc$^{3}$, that is $1.9\times10^{9}$, five times as many. This count assumes the steady release of the synthesis. If the valve is open for only a fraction of the active life (Section~\ref{sec:main-valve}), the same number of sources needs either more stars, for which this margin is the limit, or a higher rate while the valve is open; this is to be settled when the episodes of the valve are put into the synthesis.

Repetition is where the population and the catalog differ. Ten per cent of the model sources repeat, against 2.3\% in the catalog \citep[$2.4\pm0.4$\% in][]{cook2026}. The model repeaters give fewer bursts each, 3.5 on average against 7.4, and the waits between their bursts are longer, with a median of 160~d against 27~d. The catalog also has waits shorter than $10^{-2}$~d, two bursts in one transit, for 10\% of its waits; 42 of these 49 short waits belong to four sources. The model has too many bursts between 1 and 5~Jy~ms, where the catalog thins out gradually and the synthesis is cut sharply, it spreads the peak frequencies more evenly over the CHIME band than observed, and it has too few bursts at 1.4~GHz relative to 0.6~GHz. Appendix~\ref{sec:pop-results} gives these comparisons in full, and Appendix~\ref{sec:switch} what sets the share of repeaters.

These differences have one origin. In the synthesis every star releases groups steadily, at one rate, whereas the catalog repeaters burst more often while they are active than a steady source allows. The share of repeaters also depends on the beam.

\subsection{The two beam models}
\label{sec:main-twobeams}

\begin{figure}[t!]
\centering
\safeincludegraphics[width=0.9\columnwidth]{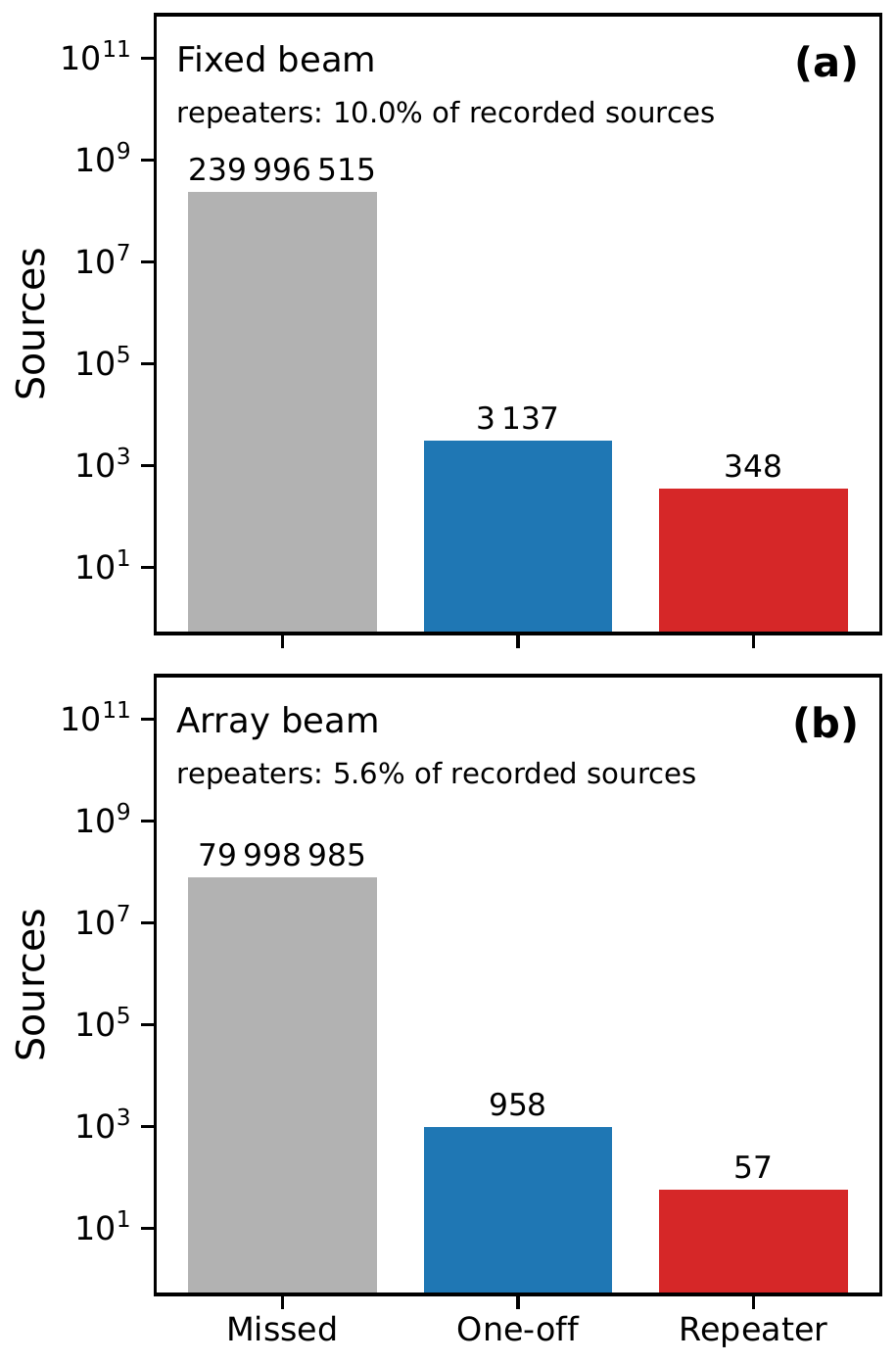}
\caption{Stars missed, recorded once (one-off) and recorded more than once (repeater) in the simulated five-year CHIME/FRB survey, with the same five parameters. (a) Fixed beam, $2.4\times10^{8}$ stars: 3485 are recorded, of which 348 repeat (10.0\%). (b) Array beam, $8\times10^{7}$ stars: 1015 are recorded, of which 57 repeat ($5.6\pm0.7$\%). The two runs follow different numbers of stars, so the heights of the bars are not to be compared between panels; the shares of repeaters are. Catalog~2 has 2.3\%. See Section~\ref{sec:main-twobeams} and Table~\ref{tab:beams}.}
\label{fig:classbeams}
\end{figure}

We repeated the population synthesis with the array beam of Eq.~(\ref{eq:main-Earray}) and the same five parameters. Fig.~\ref{fig:classbeams} shows the stars missed, recorded once and recorded more than once with each beam. With $8\times10^{7}$ stars the array-beam run records 1015 sources, of which 57 repeat: $5.6\pm0.7$\%, half the share obtained with the fixed beam (Table~\ref{tab:main-comparison}).  The reason is that small groups now have wide, weak beams. Nearby stars are recorded mostly through small groups, so they lose more detections than distant stars do, and it is the nearby stars that are recorded twice. The one-offs move to the distances of the catalog, with a median excess dispersion measure of 549~pc~cm$^{-3}$, and their energies stay close to those observed, though less close than with the fixed beam. The faintest bursts change most. With the fixed beam one bubble gives $3\times10^{35}$~erg and nothing can be fainter, whereas the bursts of FRB~20200120E in M81 have $10^{32}$--$10^{33}$~erg \citep{nimmo2023}; with the array beam groups of one to four bubbles have just these energies.

\begin{figure}[t!]
\centering
\safeincludegraphics[width=\columnwidth]{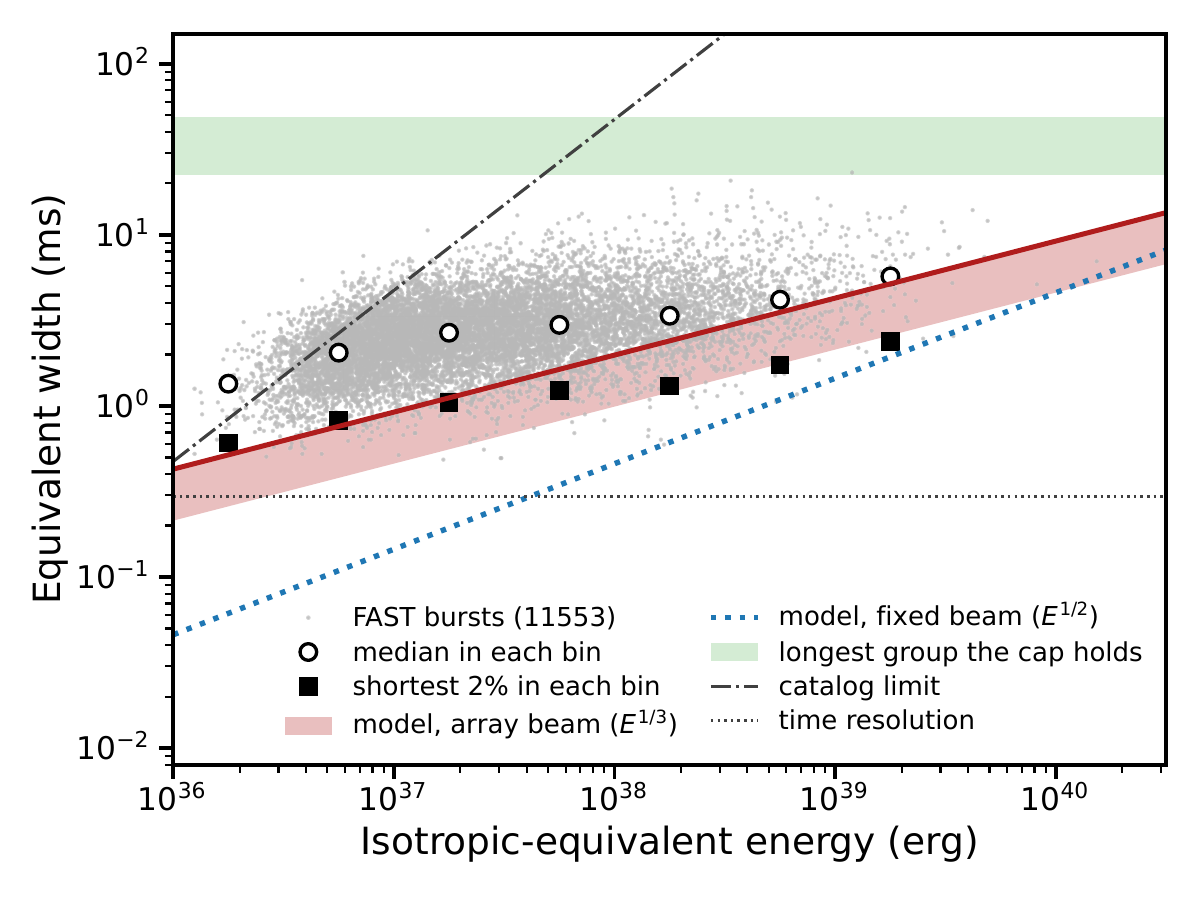}
\caption{The two beam models against the bursts of one source: equivalent width against isotropic-equivalent energy for the 11,553 bursts of FRB~20240114A recorded by FAST \citep[grey;][]{zhang2025crisis}. Circles: median in each half decade of energy. Squares: shortest 2\%. Red: the array beam, from the full duration of a group (line) down to half of it, the range of an equivalent width. Blue dotted line: the fixed beam. Green: duration of the largest group that the polar cap can hold, for spin periods from 2.1~s (lower edge) to 0.43~s. Bursts to the left of the dash-dotted line are too faint at their peak for the catalog, and the dotted line marks its time resolution. The bubble size is set by the frequency at which FAST records the source; no parameter is adjusted. See Section~\ref{sec:main-twobeams} and Appendix~\ref{app:array}.}
\label{fig:widthenergy}
\end{figure}

A single source tests the two beam models more directly. FAST has published the equivalent width and the energy of 11,553 bursts of FRB~20240114A \citep{zhang2025crisis}, a source with no detected spin period, which in the model is a star seen on every turn, whose bursts last as long as their groups. Figure~\ref{fig:widthenergy} sets them against the durations of Section~\ref{sec:main-duration}. FAST records this source near 1.2~GHz, 1.4~GHz in its frame, so by Eq.~(\ref{eq:main-frequency}) its bubbles are 9~cm in radius and each holds about a quarter of the energy of the median bubble. The array beam gives durations of the right size: over nearly four decades in energy the shortest bursts stay within a factor of 2.5 of its line, the typical burst is longer than the line by a factor that falls from 2.6 at $10^{36}$~erg to one near $10^{40}$~erg, and only 0.3\% of the bursts are shorter than half the line, the least an equivalent width can be. With the fixed beam the typical burst would be twelve times shorter than observed, and six times at $2\times10^{38}$~erg (Table~\ref{tab:main-comparison}). No burst lasts longer than the largest group that the cap can hold, which for the bubbles of this source is 22--49~ms for spin periods of 2.1--0.43~s; the longest lasts 23~ms, which all but the slowest stars allow.

The observed widths grow with the isotropic-equivalent energy as $E^{0.19}$, more slowly than the $E^{1/3}$ of the array beam, so that above $10^{39}$~erg four bursts in ten are shorter than its line; in three other repeaters the width grows as $E^{0.25}$ \citep{xiao2022}. Part of any such slope is built in, since the energy of a burst contains its width, and a burst made of several groups, or seen away from the axis of its beam, lies above the line. A comparison with single components of bursts would be sharper.

The array beam therefore brings the share of repeaters, the distances, the faintest bursts and the durations closer to the data with no change of parameters. It has three costs. Its largest energy at the median period of the population, $2.2\times10^{41}$~erg, is below the largest energies of Catalog~2. A burst of given isotropic-equivalent energy needs 6 to 29 times more bubbles, which shortens the least time for which the core can sustain the most active sources from centuries to decades. And beams several degrees wide extend beyond the open field lines. A study with the array beam, with parameters determined for it and with its treatment of the spin and of the position angle, is the next step (Appendix~\ref{sec:array-costs}).

\subsection{The most active repeaters}
\label{sec:main-active}

An inclined star shows its spin period in the arrival times of its bursts. None was found between 1~ms and 1000~s in the 1652 FAST bursts of FRB~20121102A \citep{li2021fast}, nor in four active repeaters searched over the same range \citep{du2024search}. A source with $10^{3}$ bursts hides its spin only if its line of sight stays inside the cap for more than about 86\% of the rotation (Appendix~\ref{sec:poleon}), which in the model is a star seen on every turn; this is the geometry that \citet{beniamini2025} proposed for these sources, and here internal dissipation produces it (Section~\ref{sec:main-observer}).

We simulated $10^{5}$ such stars with the fixed beam and observed them as FAST does. Those whose band overlaps that of FAST give a median of 16 bursts per hour at the distance of FRB~20220912A and 9 at that of FRB~20201124A, and nine in ten give fewer than 25 and 17. This is the rate at which FAST recorded FRB~20201124A over 54 days outside its storms, 6--46 per hour \citep{Xu2022}. It follows from the rate of groups that the CHIME population requires and involves no further adjustment. The storms themselves, 390 to 729 bursts per hour in FRB~20220912A, FRB~20201124A and FRB~20240114A \citep{zhangyk2023,zhangyk2022b,zhang2025crisis}, are one to two orders of magnitude above this rate, and the bursts of these sources cluster in time. The simulation, like the population synthesis, uses the fixed beam and releases the groups at a steady rate, so it cannot give storms. They call for a rate of groups that rises for days to weeks. The polar valve of Section~\ref{sec:main-valve}, which is the path of the bubbles at the pole whichever beam is assumed, would give such episodes if it opens and closes: the rate in the cap is high while the valve is open, and once the supply drops its column refreezes within hours to days, so an active spell can shut off that quickly. The episodes of the valve are not yet in the simulations. 

A star that hides its spin in the arrival times of its bursts could still show it in their position angles, which follow the magnetic axis as the star turns. In most cases it does not. For a star seen on every turn the rotation swings the position angle by less than $10^\circ$ in 79\% of cases, because dissipation has left the inclination far below the angle of the line of sight; in the other 21\% the position angle would carry the spin. The observed angles vary by less than about $10^\circ$ within a session for FRB~20121102A and FRB~20180916B \citep{michilli2018,nimmo2021,bethapudi2025}, and scatter by $24^\circ$--$37^\circ$ from burst to burst in three other repeaters \citep{liu2026}. We searched the position angles of 6131 FAST bursts of FRB~20240114A \citep{wang2026pol} for a period between 0.1 and 200~s and found none; a swing of $11.5^\circ$ would have been recovered. The scatter is therefore not produced by the rotation. In the model each group surfaces at its own place in the cap, where the field has its own direction, and this may give the scatter. The bursts are linearly polarized, as most FRBs are, because the wave leaves along the open field lines in one mode, with its electric vector set by the direction of the local field (Appendix~\ref{sec:polarization}); the circular polarization of some bursts needs propagation effects or a second escaping mode (Appendix~\ref{sec:pol-obs}).

The energy budget is met. The 11,553 bursts of FRB~20240114A carry $1.5\times10^{44}$~erg of isotropic-equivalent energy when scaled to the 214~days of the campaign, which for the efficiency and beaming usually assumed exceeds most of the external magnetic energy of a magnetar \citep{zhang2025crisis}. With $\eta_{\rm rad}=0.1$ (high because a bubble holds its energy as an oscillation that is already at the radio frequency; Section~\ref{sec:main-energy}), the fixed beam and the release over the whole star adopted in the synthesis (a release sent to the pole needs less), the core supplies $1.2\times10^{39}$~erg~s$^{-1}$ over those days, and its field energy alone would last about 350~yr at that rate (Appendix~\ref{sec:budget}). This counts the bubbles seen in radio; holding the valve open draws more (Section~\ref{sec:main-valve}) and limits the length of each active spell.

\subsection{Activity windows}
\label{sec:main-windows}

FRB~20180916B is active in windows that recur every 16.35~d, and FRB~20121102A about every 159~d \citep{CHIME2020Periodic,braga2024}. The geometry of the model does not make such windows: the magnetic axis is the symmetry axis of the deformation, so precession does not move the cap, and a cap that did move would show the rotation in the position angle more than the data allow (Appendix~\ref{sec:pol-obs}). The engine, however, has a timescale of the right order, and what follows concerns the engine, so it holds for either beam; the numbers are computed with the fixed beam. The interface holds the volume of $3(R_{\rm c}/\ell_{\rm int})^{2}\simeq1.2\times10^{11}$ bubbles, and a star of the synthesis releases $1.7\times10^{4}$ of them per second (600 groups of $\langle N_{\rm G}\rangle\simeq28$ bubbles on average), so the bubbles carry away the content of the interface once every
\begin{equation}
t_{\rm turn}=\frac{3\,(R_{\rm c}/\ell_{\rm int})^{2}}{\langle N_{\rm G}\rangle r_{\rm G}}\simeq80~{\rm d}.
\label{eq:main-tturn}
\end{equation}
This is for the release over the whole surface of the core adopted in the synthesis. The field lines of the polar cap reach the core within $R_{\rm pc}(R_{\rm c}/R_{\rm HS})^{3/2}\simeq10$~m of its magnetic axis at the fiducial period (Eq.~\ref{eq:patch} of Appendix~\ref{sec:pole}), on a patch that is a fraction $f_{\rm pc}R_{\rm c}/R_{\rm HS}$ of the surface of the core. If only that patch sheds bubbles, and the rate in the cap is the same, the turnover time is shorter by $R_{\rm HS}/R_{\rm c}=6$, about 13~d. None of these numbers was chosen with the windows in mind, and the two observed periods lie within a factor of five of $t_{\rm turn}$.

\begin{figure}[t!]
\centering
\safeincludegraphics[width=\columnwidth]{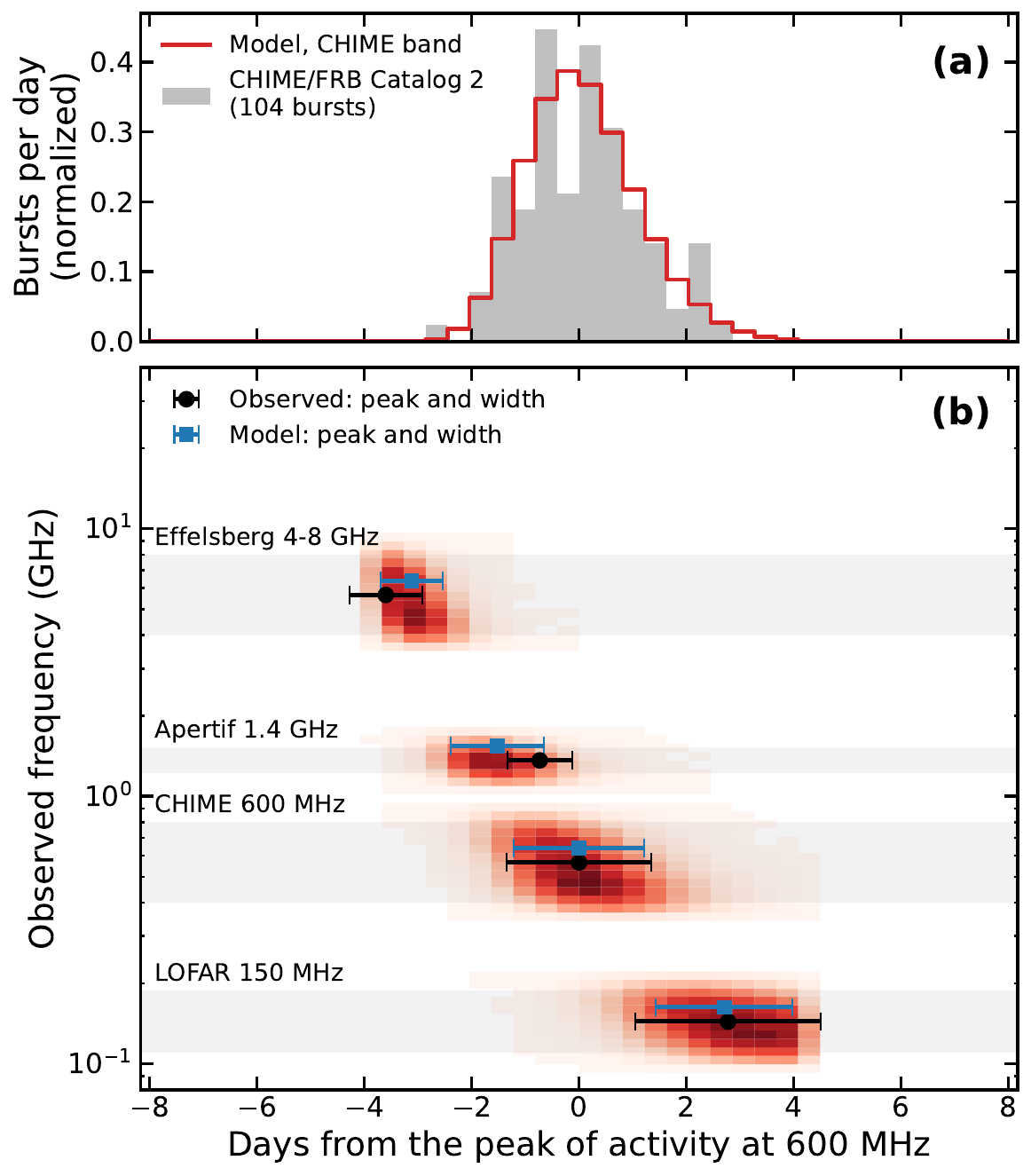}
\caption{The window of FRB~20180916B as a discharge cycle of the interface. (a) Bursts per day against the time from the peak of activity at 600~MHz: the model in the CHIME band and the 104 events of CHIME/FRB Catalog~2, folded at the model cycle of 16.33~d and centred on their mean phase. (b) Recorded model bursts against time and observed frequency (red shading; grey bands: the four receivers). Blue squares: centre and width of the model window in each band. Black circles: observed centre and width (Table~\ref{tab:window180916}). Three numbers are adjusted to the times, one to the burst rates, and two were fixed in advance. See Section~\ref{sec:main-windows} and Appendix~\ref{sec:case-studies}.}
\label{fig:windowbands}
\end{figure}

We propose that the interface discharges until the release stops, is recharged by the core, and starts again; a window is the part of the cycle during which bubbles are released. If the bubbles released early in a window are small and those released later are larger, each window opens at high frequency and closes at low frequency, which is what is observed in FRB~20180916B \citep{PastorMarazuela2021,pleunis2021lofar}. Figure~\ref{fig:windowbands} applies this to a star seen on every turn at the distance of that source, with a growth law for the bubbles described by three numbers adjusted to the times of the windows and one to the burst rates. From 150~MHz to 6~GHz, a factor of 40 in frequency, the delays and the widths of the windows in four bands come out within a factor of about two of those observed, and the burst rates within a factor of six. In the CHIME band, where the comparison with Catalog~2 is direct, the model gives 1.03 recorded bursts per cycle against 0.99, and a median wait between bursts of 15.0~d against 14.9~d. Appendix~\ref{sec:case-studies} gives the details.

%%%%%%%%%%%%%%%%%%%%%%%%%%%%%%%%%%%%%
\section{Discussion}
\label{sec:main-discussion}

\subsection{Requirements on the source}

The results above need a source with four properties at once: a magnetic field created long after the SN, which gives clean surroundings and sources away from star formation; a store of magnetic energy inside the star about two hundred times that of its own external field, a ratio $(R_{\rm HS}/R_{\rm c})^{3}=216$ that is the same for every star (Section~\ref{sec:main-engine}), on which the most active repeaters can draw; a path from the core to the polar cap, so that what is made inside the star surfaces where the field lines are open; and an interface at the surface of the core that sheds bubbles a centimetre across.

A delay alone does not suffice. The delayed channels invoked for sources in old stellar populations, compact-object mergers and accretion-induced collapse \citep{margalit2019,kremer2021}, make magnetars whose field, whatever its strength inside, has no such interface from which to be shed and no such path out. A strong internal field is not a ferromagnet: it is carried by currents spread over kilometres, it has no boundary a centimetre thick from which loops of the right size can break away, and once it decays nothing renews it. A ferromagnetic core of hadronic matter, in which the spins of the nucleons order \citep{kutschera1999}, does not suffice either: it forms soon after the birth of the star, and without a conversion to quark matter it has no quark core whose interface could shed bubbles and set their size. The ferromagnet required here is a quark core. In the framework of \citet{ouyed2026} the conversion of a massive NS supplies the four properties in one event.

\subsection{X-rays and the Galactic magnetars}
\label{sec:main-xrays}

Bursts from the polar cap should come without bright X-rays. With the fixed beam the radio is beamed into the cap and X-rays would not be, so even if all the energy of the emitting group that is not radiated in radio emerged as X-rays, it would be $(1-\eta_{\rm rad})/\eta_{\rm rad}=9$ times the energy radiated in radio, and so $9f_{\rm pc}\simeq3\times10^{-4}$ of the isotropic-equivalent radio energy at the fiducial period of 1.7~s; in the release over the whole star adopted in the synthesis, the groups that arrive elsewhere under the solid crust within 100~ms of a burst add less than $10^{-3}$ in nearly all cases (Appendix~\ref{sec:disc-xrays}). Present limits on extragalactic bursts, an X-ray to radio fluence ratio below about $10^{6}$ for FRB~20220912A \citep{cook2024xray}, do not yet reach this.

FRB~200428 from SGR~1935+2154 carried $5\times10^{4}$ to $2.5\times10^{5}$ times more energy in X-rays than in radio \citep{Bochenek2020,Mereghetti2020,cook2024xray}, eight orders of magnitude above the ratio for a burst from the cap. In the model this is the same star at a later age. Once the valve has closed, whichever beam is assumed, the bubbles arrive under a solid crust, which they heat and stress, and the energy leaves as X-ray bursts when the crust fails. Radio then requires a small open patch away from the main cap, which multipoles of the surface field allow \citep{gralla2017}, and a small patch holds only small groups. Such bursts are rare, weak in radio and bright in X-rays, and at the 2--10~s periods of the Galactic magnetars only about one orientation in a hundred brings a main cap into view. All this applies to the bursts of SGR~1935+2154. The 795 pulses that FAST recorded from it five months later, in a narrow window of rotational phase and some eight decades fainter than FRB~200428 \citep{zhu2023}, carry far less energy than one bubble; they resemble the emission of radio pulsars, as their discoverers concluded, and the model does not address them. An energetic extragalactic burst with an X-ray counterpart like that of FRB~200428 would contradict this reading.

\subsection{Further theoretical work}
\label{sec:main-open}

The ferromagnetic quark core is the hypothesis on which the model rests. While published work allows for such a phase (Appendix~\ref{sec:structure}), it remains to be confirmed. If the model is right, FRBs measure properties of that core: the thickness of the interface, about 1~cm, from the frequency of the bursts; its magnetic moment from the period and period derivative of a repeater, once both are measured; and the delay before the conversion from where the sources lie. These are numbers at which calculations of dense quark matter can aim, among them the densities at which the ferromagnetic state exists, its magnetization and the structure of the boundary of a two-flavour core.

Each scaling relation used here points to a calculation. The first is the front that bounds a two-flavour core: its thickness while it burns and after it has stopped, and whether the matter behind it is a ferromagnet or a colour superconductor. The magnetohydrodynamics of the interface will then show whether it sheds closed loops, of what size, and in groups of what sizes; the exponent of the size law, 1.9 here against 3/2 for a critical branching process, should follow from it, as should the restoring stress of Eq.~(\ref{eq:main-detach}). For the polar valve the quantities needed are what confines the launch to the ten metres or so around the axis of the core that connect to the polar cap, the heat budget of the column, and the fraction of the time it is open. The episodes of the valve belong in the population synthesis. For the emission, the modes of a twisted loop of flux and their coupling to the escaping wave give $\chi$, the efficiency and the bandwidth, and the timing of a sheet decides between the two beam models. The cycle of the interface and the growth of the bubbles during it bear, beyond the windows, on the downward drift of sub-bursts in frequency and on the wide range of frequencies at which single repeaters are seen (Appendix~\ref{sec:open}).

%%%%%%%%%%%%%%%%%%%%%%%%%%%%%%%%%%%%%
\section{Predictions}
\label{sec:main-predictions}

Table~\ref{tab:tests} lists tests that can be made with data already in hand. Most follow from the engine and the bubbles whatever the beam; where the two beam models differ the measurement decides between them.

\begin{table*}[t!]
\centering\footnotesize
\setlength{\tabcolsep}{5pt}
\caption{Tests of the model with existing data. See Section~\ref{sec:main-predictions} and Appendix~\ref{sec:predictions}.}
\label{tab:tests}
\begin{tabular}{llll}
\hline\hline
What to measure & Where & The model gives & Ruled out by\\
\hline
Largest energy against burst width & any large sample & no growth$^{a}$ & growth with the width\\
Energy cutoff, 1.3 against 0.6~GHz & FAST, ASKAP; CHIME & half (fixed); equal (array) & tells the beams apart\\
Duration against energy, one repeater & FAST burst tables & $E^{1/2}$ (fixed); $E^{1/3}$ (array) & tells the beams apart\\
Spin period of ordinary repeaters & CHIME baseband & 0.4--2~s, bursts in 1\% of a turn$^{b}$ & a period of many seconds\\
Period and period derivative & any source with both & $P\dot P\simeq2.3\times10^{-10}$~s$^{c}$ & $P/2\dot P$ of thousands of years\\
Position angle of active repeaters & FAST polarimetry & spin swing in one in five$^{f}$ & a swing in most of them\\
X-rays with a radio burst & joint campaigns & $\le10^{-3}$ of radio energy (fixed) & bright X-rays, active repeater\\
Windows of periodic repeaters & several bands & open first at high frequency & open first at low frequency\\
Spectral components present together & wideband receivers$^{d}$ & ratios 1.41, 1.64, 1.81 & other ratios$^{e}$\\
\hline
\end{tabular}
\tablecomments{``Fixed'' and ``array'' are the two beam models of Section~\ref{sec:main-beam}. $^{a}$ In Catalog~2 the exponent is $0.08\pm0.12$ (Fig.~\ref{fig:ceiling}). $^{b}$ With the fixed beam, for an inclined star; 0.4\% of a turn at $P=1.7$~s. The most active repeaters, seen down the spin axis, show no period. $^{c}$ For $B_{\rm HS}=4.6\times10^{14}$~G; it scales as $B_{\rm HS}^{2}$. $^{d}$ FAST UWB, Parkes UWL, uGMRT bands 3 and 4 together. $^{e}$ If the bubbles ring for only a few cycles the components blur together, so their absence is not decisive. $^{f}$ For sources that show no period in the arrival times of their bursts; in the others the rotation swings the position angle by less than $10^\circ$ (Section~\ref{sec:main-active}).}
\end{table*}

\emph{The largest burst energy.} With the fixed beam the largest isotropic-equivalent energy of a burst, $E_{\max}$ of Eq.~(\ref{eq:main-Emax}), and the radio frequency $\nu$ at which the burst is emitted obey $E_{\max}\nu\simeq4\times10^{50}$~erg~Hz (Eq.~\ref{eq:main-Emaxnu}), so the cutoff of the energy function at 1.3~GHz should be about half that at 0.6~GHz, and the most energetic bursts should lie at the lowest frequencies. With the array beam the cutoff is the same at both frequencies and falls with the spin period instead, from $1.5\times10^{42}$ to $1.4\times10^{41}$~erg between 0.43 and 2.1~s. A measurement of the cutoff in two bands well apart, with distances and bandwidths under control, decides between the two. With either beam model the largest energy does not grow with the duration of the burst, as Fig.~\ref{fig:ceiling} shows for Catalog~2.

\emph{Spin periods.} The repeaters that are not seen on every turn, which are most of them, confine their bursts to less than 1\% of the rotation, and their periods lie between that at conversion and that reached in 300~yr, about 0.4 to 2~s. A search needs 25--30 bursts from one source, and the narrow range of periods reduces the number of trials. One surface field sets both the spin-down and the ceiling, so that at any age $P\dot P\simeq2.3\times10^{-10}~{\rm s}\times (B_{\rm HS}/4.6\times10^{14}~{\rm G})^{2}$, and the spin-down time $P/2\dot P$ cannot exceed the active life by much: a few hundred years is allowed, thousands are not. A classical magnetar has neither the relation nor the limit. The period of 1.7~s reported on two days in FRB~20201124A, with $\dot P=6.1\times10^{-10}$ \citep{du2025period}, would give a field 2.1 times that adopted and a spin-down time of 44~yr (Appendix~\ref{sec:predictions}). The most active repeaters, which show no period in the arrival times of their bursts, should in about one case in five show their spin in the position angle, as a swing of more than $10^\circ$ or a full turn in each rotation, which a search of about a thousand bursts can find (Section~\ref{sec:main-active}; Appendix~\ref{sec:predictions}).

\emph{X-rays.} With the fixed beam a burst from the polar cap carries at most $10^{-3}$ of its radio energy in X-rays; with the array beam the ratio is $9/(9.6N_{\rm G}^{1/2})$, the energy not radiated in radio, nine times that radiated, divided by the gain of the array, as small only for the largest groups, but the X-ray energy of a burst never exceeds $\sim10^{38}$~erg. This is against $\sim10^{5}$ for FRB~200428. A deep X-ray watch of the nearest active repeaters during their radio bursts would tell the two apart.

\emph{Windows.} If the windows of the periodic repeaters are a cycle of the interface, every window should open at high frequency and close at low frequency, in every source and in every active spell. The cycle need not keep phase: the error in the predicted time of a window should grow as the square root of the number of cycles elapsed, about 2~d after 130 cycles of FRB~20180916B if its cycles scatter by 1\%. A window that keeps the phase of a clock over hundreds of cycles, or one that opens first at low frequency, would rule out this explanation of the windows, though not the model. 

\emph{A spectral fingerprint.} If a group excites more than one mode of its bubbles, components appear together at fixed frequency ratios, 1.41, 1.64 and 1.81 times the lowest for a spherical cavity, the same for every burst, source and redshift because the bubble size cancels. They are distinct only if a bubble rings for many cycles, and the ratios are those of the cavity modes adopted here.

\emph{Surroundings.} Because the conversion follows the SN by the spin-down time of the parent, most sources should show no SN remnant or wind nebula, a small local dispersion measure and little rotation measure, and some should lie away from star-forming regions, as FRB~20180916B does (Section~\ref{sec:main-engine}).

\emph{A neutrino burst without a SN.} We take the conversion of the core to release up to about 100~MeV per baryon, the value adopted by \citet{ouyed2026} from the $(1$--$4)\times10^{53}$~erg estimated for the conversion of a whole NS to strange quark matter \citep{weber2005}; for a core of up and down quarks the release has not been calculated and may be smaller. A core 2~km in radius with a mean density of $(1$--$2)\times10^{15}$~g~cm$^{-3}$ holds 0.02--0.03~$M_\odot$, so the conversion releases $(3$--$6)\times10^{51}$~erg, one to two per cent of the energy of a core collapse, and most of it is expected to leave as neutrinos \citep[e.g.][]{keranen2005}, within seconds to tens of seconds because they must diffuse out through the envelope. A conversion in the Galaxy, 10~kpc away, would give up to of order $10^{2}$ events in Super-Kamiokande, against several thousand for a SN, with no SN and, the conversion being late, no young remnant at the position. The neutrino signal of the conversion of a whole star, tens of times more energetic, was computed by \citet{pagliara2013}. With one NS in ten converting and 1.6 core collapses per century in the Galaxy \citep{rozwadowska2021}, such a burst is expected about once in 600~yr, and none has been recorded in the searches made so far \citep{mori2022}. These numbers take the largest release per baryon and all of it to leave promptly as neutrinos of SN-like energies. Heat left in the envelope, radiated later by softer neutrinos, lowers the count, so they are upper values.

%%%%%%%%%%%%%%%%%%%%%%%%%%%%%%%%%%%%%
\section{Conclusions}
\label{sec:main-conclusion}

We have followed a magnetic bubble from a ferromagnetic quark core to the surface of the star, where a group of such bubbles radiates an FRB. A NS of about $2\,M_\odot$ converts its core to quark matter up to tens of millions of years after its birth and becomes a QCD magnetar, with $\sim10^{49}$~erg of magnetic energy in a core 2~km in radius. The centimetre-thick interface at the surface of that core sheds closed loops of flux. These bubbles rise in less than a second, expand to 15~cm, and are sent by the ferromagnetic core along its magnetic axis to the polar cap, where a group of them radiates a burst.

In a classical magnetar the field is made when the star forms, and no new field is made afterwards. Here the field is a property of a new phase of matter, taken to be ferromagnetic, so it appears when the core converts, thousands to tens of millions of years after the birth of the star and with no companion needed. Delayed classical channels, a merger or accretion-induced collapse, also give a late magnetar, but its field, whatever its strength inside, has no interface from which to be shed and no path out (Section~\ref{sec:main-discussion}).

The size of the bubbles at the surface of the star gives the frequency, about 1~GHz. The number of bubbles that surface together gives the energy, and the group that fills the polar cap gives a largest burst energy that does not depend on the duration of the burst; in CHIME/FRB Catalog~2 the largest energy is constant to within a factor of two across a factor of 400 in width. The time a group takes to surface gives millisecond durations, and for the 11,553 FAST bursts of FRB~20240114A, with the bubbles radiating as an array, these agree with the observed widths to within a factor of two to three over nearly four decades in energy. The rotation of the star, with the alignment of some stars by internal dissipation, gives sources that burst at every rotational phase and show no spin period in their arrival times or, in most cases, in their position angles.

Two lengths of the quark core thus set the scales of the bursts (Table~\ref{tab:scales}): the thickness of the interface and the radius of the core, 2~km \citep{ouyed2026}. With the field of the core and the size of the star they give the frequency of the radio emission, the range of its durations and the range of its energies. Only the shortest burst, one step of an avalanche (11.6~$\mu$s), uses no quantity set by FRB data. The frequency and the longest burst use the size of the bubbles at the surface of the star, 14.7~cm, and the two energies the efficiency; both were set by the match to Catalog~2. 
A bubble grows by a known factor as it rises (Eq.~\ref{eq:main-bubble-growth}), so that size corresponds to an interface 1~cm thick. This thickness is fixed by the data and is not derived here; what sets it remains to be calculated (Section~\ref{sec:main-discussion}). The agreement of these scales with the observed ones is to order of magnitude, and the observed ranges extend beyond those of the model at both ends.

\begin{table*}[t!]
\centering
\caption{Scales of a burst set by the quark core. See Sections~\ref{sec:main-transport} and \ref{sec:main-burst}.}
\label{tab:scales}
\begin{tabular}{llcc}
\hline\hline
Scale & Set by & Model & Observed\\
\hline
Frequency$^{a}$ & interface thickness, 1~cm (bubble of 15~cm at the surface) & 0.64--0.89~GHz & 0.11--8~GHz$^{b}$\\
Shortest burst$^{a}$ & crossing of the 2~km core & 12--16~$\mu$s & 4--15~$\mu$s$^{c}$\\
Longest burst$^{a}$ & one group filling the cap & 13--39~ms & tens of ms; up to 3~s$^{d}$\\
Faintest burst & one bubble & $\sim10^{32}$~erg$^{e}$ & $10^{32}$--$10^{33}$~erg$^{f}$\\
Largest burst & one full cap & $4.5\times10^{41}$~erg$^{g}$ & (5--8)$\times10^{41}$~erg$^{h}$\\
\hline
\end{tabular}
\tablecomments{$^{a}$ As received from $z=0$ to 0.4, for the median bubble; the gravitational redshift (a factor 1.40) is not applied. The spread of bubble sizes from star to star widens the frequency range by a factor of 1.6 each way. $^{b}$ \citet{pleunis2021lofar,bethapudi2023}. $^{c}$ Whole bursts of FRB~20121102A at 4--8~GHz \citep{snelders2023}; the narrowest burst of FRB~20200120E lasts 14~$\mu$s \citep{nimmo2023}, and shots of about 60~ns occur within its bursts \citep{nimmo2022}. The durations agree but the energies do not: the bursts of FRB~20121102A carry about $10^{37}$~erg, to which the model gives 0.05--1~ms (Appendix~\ref{sec:duration}). $^{d}$ Catalog~2 widths reach 40~ms; FRB~20191221A lasts about 3~s \citep{chime2022periodic}. $^{e}$ Array beam; uncertain by a factor of ten. $^{f}$ FRB~20200120E \citep{nimmo2023}. $^{g}$ Fixed beam; with the array beam, $1.4\times10^{41}$--$1.5\times10^{42}$~erg. $^{h}$ CHIME/FRB Catalog~2 (Section~\ref{sec:main-ceiling-data}).}
\end{table*}

A population of such stars, with five parameters, reproduces the energies, the bright fluences and the widths of the CHIME/FRB sample, and with the array beam the distances, from a fifth of the stars available.. Between 5.6\% and 10\% of its sources repeat, depending on the beam, against 2.3\% observed, and its repeaters are steadier than the observed ones. Both point to the same next step: a release of bubbles that varies in time, as a polar valve that opens in episodes would give.

The model can be tested with existing instruments (Table~\ref{tab:tests}): by the scaling of the largest burst energy with frequency and with spin, by spin periods of 0.4--2~s in ordinary repeaters, by the absence of bright X-rays, and by activity windows that open first at high frequency. If these tests are passed, FRBs are the signature of a ferromagnetic quark core inside a HS, shedding its field at its magnetic poles, and each burst carries to the observer the size of a structure made at the surface of that core. Cold matter at such densities cannot be made in the laboratory and cannot yet be calculated from QCD. FRBs would then measure it: the thickness of the interface from the frequency of the bursts, the magnetic moment of the core from the spin-down of a repeater, and the delay before the conversion from where the sources lie.

\vspace{4mm}

%%%%%%%%%%%%%%%%%%%%%%%%%%
% APPENDIX
%%%%%%%%%%%%%%%%%%%%%%%%%

%\clearpage
\appendix

%%%%%%%%%%%%%%%%%%%%%
% APPENDIX A
%%%%%%%%%%%%%%%%%%%%%
\section{The QCD magnetar: structure, formation and spin}\label{app:engine}
\label{sec:qcd}

The QCD magnetar is described in full by \citet{ouyed2026}. This appendix gives what Sections~\ref{sec:main-engine} and \ref{sec:main-valve} of the main text leave out: the assumptions behind the surface field and the energy of the core, the two formation channels and the trigger of the conversion, what the conversion leaves around the star, the estimates behind the polar valve, the force that sends the bubbles to the pole, and the evolution of the spin and of the inclination. Table~\ref{tab:free} lists the parameters of the model.

\subsection{Structure and magnetic field}
\label{sec:structure}

The star, its core and the field of the core are those of Section~\ref{sec:main-engine}: $M_{\rm HS}=2\,M_\odot$, $R_{\rm HS}=12$~km, $R_{\rm c}=2$~km and $B_{\rm c}=10^{17}$~G. That the core is a ferromagnet of up and down quarks is the starting hypothesis of the paper (Section~\ref{sec:main-engine}). We first summarize the published work that bears on it, and then give the four assumptions that lie behind Eqs.~(\ref{eq:main-Bsurf}) and (\ref{eq:main-Ecore}).

\emph{The quark core.} A core of two flavours has support in models of the Nambu--Jona-Lasinio type \citep[][see the review of \citealt{buballa2005}]{nambu1961}. In them the strange quark stays heavy up to higher densities, so the first quark phase reached can be the two-flavour one, and the hybrid stars that are stable are those with two-flavour cores \citep{buballa2004}, up to about $2\,M_\odot$ when a repulsive vector interaction is included \citep{klahn2007}. For a sharp transition such a core ends where the pressure falls to that of the transition, so its size is set by the structure of the star. Three routes to ferromagnetism in quark matter have been proposed. In one the quarks align their spins, as the electrons of an itinerant ferromagnet do. It was worked out with the exchange of one gluon, for quark matter that includes strange quarks, and is found there at low densities \citep{tatsumi2000,niegawa2005}; with a tensor interaction it is found for two flavours at densities above those of the two-flavour colour superconductor \citep{tsue2013}, and a magnetization follows when the quarks have anomalous magnetic moments \citep{tsue2015}. In the second a colour-magnetic field forms spontaneously, in a state argued to lie between the hadronic and the colour-superconducting ones as the density rises, and the electrically charged quarks that move in it produce an ordinary magnetic field \citep{iwazaki2003,iwazaki2005}. In the third the quark condensate is not uniform but varies periodically in space, as a dual chiral density wave. This phase is found in the two-flavour Nambu--Jona-Lasinio model at moderate densities, near the restoration of chiral symmetry \citep{nakano2005}. In a magnetic field its lowest Landau level is asymmetric, and the matter keeps a magnetization as the applied field goes to zero \citep{yoshiike2015,ferrer2026}, with fields estimated at up to about $10^{16}$~G; in a magnetic field, where it is stable against thermal fluctuations, it has been put forward as a candidate for the interior of NSs \citep{ferrer2021}. This third route belongs to the same family of models as the two-flavour cores above, but the hybrid-star models cited there do not include it. In the hybrid-star models just cited the two-flavour phase is a colour superconductor. Such a phase does not expel an ordinary magnetic field \citep{alford2000}, but its pairs join quarks of opposite spin, which works against spin alignment, and the calculations differ on the densities at which the ferromagnetic state lies. Whether the core is magnetically ordered or a colour superconductor, or whether the two coexist, is not settled; we follow \citet{ouyed2026} in taking the core to be ferromagnetic.

\emph{One domain.} The published estimates of quark ferromagnetism are for uniform matter. Whether a core 2~km in radius orders as a single domain, and how a colour-magnetic field becomes an ordinary magnetic field over that size, have not been calculated. We take the core to be one domain, with a field $B_{\rm c}$ along one axis.

\emph{The surface field.} At the conversion the envelope still carries the field of the parent, typically $10^{12.5}$~G at the surface of the star \citep{faucher2006}. What the field of the core must be compared with is the field of the envelope where the two meet, at the base of the envelope. Continued inward as a dipole, the field of the parent is $10^{12.5}~{\rm G}\times(R_{\rm HS}/R_{\rm c})^{3}\simeq7\times10^{14}$~G there, some 150 times weaker than that of the core. Such a configuration is unstable: it relaxes through buoyant flux ropes that carry flux outward and rearrange the large-scale field into a dipole within about a second \citep{ouyed2026}. Equation~(\ref{eq:main-Bsurf}) is the field of that dipole at the surface of the star, for a polar field $B_{\rm c}$ at the surface of the core. This is exact for a uniformly magnetized core inside an envelope that carries no large-scale currents (Eq.~\ref{eq:Bcore_dipole}); what is assumed is that the relaxation leaves the envelope in that state. The topology of the field, the conditions at the interface and the transport of flux through the envelope have not been solved. The observations are tied to the surface values, and the core values are inferred from them through this relation (Appendix~\ref{sec:interface}). 

\emph{One field for all stars.} Every star has the same surface field, $B_{\rm HS}=4.6\times10^{14}$~G, because the model fixes $R_{\rm c}$, $B_{\rm c}$ and $R_{\rm HS}$. Because the largest burst energy varies as $B_{\rm HS}^{2}$, the energy ceiling shared by repeaters and one-off sources is consistent with this (Appendix~\ref{sec:ceiling}). This field is in place within about a second of the conversion, a time negligible beside $t_{\rm FRB}$, and it does not change while the star emits FRBs: the bubbles shed later by the interface are closed loops, which leave the large-scale dipole as it is.

\emph{The energy of the core.} $E_{\rm c}\simeq1.3\times10^{49}$~erg is the energy of the field alone, and it is the least that the core can supply. The energy that orders the spins exceeds it (Section~\ref{sec:main-engine}), and for as long as the order lasts the core can restore the field that the bubbles carry away. How fast it does so has not been calculated. Every budget in this paper uses $E_{\rm c}$ alone and is in that sense a minimum.

\subsection{Formation and delay}
\label{sec:formation}

A QCD magnetar can form in two ways. In Channel~A the NS is born with a mass at or above the critical value \citep[about $2\,M_\odot$;][]{ouyed2026}, so that its central density already exceeds the quark deconfinement density $\rho_{\rm dec}$, and its spin-down triggers the conversion. In Channel~B the mass is gained later by accretion from a companion. We treat Channel~A, for which the conversion follows the birth of the NS after
\begin{equation}
t_{\rm conv}=\zeta_{\rm HS}\, t_{\rm NS,SpD}, \qquad \zeta_{\rm HS}\ge 1,
\label{eq:tconv}
\end{equation}
where $t_{\rm NS,SpD}$ is the spin-down time of the parent given in Eq.~(\ref{eq:main-tconv}).

\emph{The trigger.} A parent with $P_{\rm NS}=0.3$~s rotates far below the rate at which it would break up. With $\Omega=2\pi/P_{\rm NS}$ its angular frequency and $\Omega_{\rm K}=(GM_{\rm NS}/R_{\rm NS}^{3})^{1/2}\simeq1.2\times10^{4}$~s$^{-1}$ the Keplerian (break-up) frequency of a star of $2\,M_\odot$ and 12~km, $(\Omega/\Omega_{\rm K})^{2}\approx3\times10^{-6}$. This is the size of the fractional rise in central density and pressure that spinning down to rest can produce, up to a coefficient that depends on the equation of state. Spin-down therefore cannot carry such a star across the deconfinement density from below, the route studied by \citet{staff2006} for stars born near break-up. The parents considered here are already above $\rho_{\rm dec}$ at birth. They sit in a metastable hadronic state, in which the surface energy of a small drop of quark matter delays its growth, and whose lifetime depends so steeply on the central pressure that it can exceed the age of the Universe \citep{bombaci2004}. In \citet{ouyed2026} the slow rise of the central pressure during spin-down ends this state after about one spin-down time, and we adopt $\zeta_{\rm HS}=1$ from that work. In that work quark drops are present in the core from birth, in pressure equilibrium with the hadronic matter around them. The nucleation time has not been calculated along sequences of slowly rotating stars, so $\zeta_{\rm HS}=1$ is a prescription: the delay is a waiting time for nucleation that the spin-down shortens. In this paper $\zeta_{\rm HS}$ enters in two places only: the period at conversion (Eq.~\ref{eq:HS-period}) and the delay, which bears on the surroundings and on the positions of the sources. The population synthesis starts at the conversion and does not compute the distribution of delays or of offsets from the host; Section~\ref{sec:main-engine} discusses what the delay implies, including the open case of the sources among old stars.

\emph{What the conversion leaves behind.} The conversion itself adds little to the surroundings. The emission model of this paper does not require the crust to be ejected (Appendix~\ref{sec:valve}), and if it stays in place the conversion leaves no debris. In \citet{ouyed2026} the crust is ejected, about $0.01\,M_\odot$ at $\sim0.1c$ \citep[the ejection mechanism is discussed by][]{keranen2005}; what fraction of conversions eject it is not fixed here, and no result of this paper depends on it. Such ejecta becomes transparent at GHz frequencies in about two months, and while it expands freely its dispersion measure is ${\rm DM}\simeq2.6\,(t/{\rm yr})^{-2}$~pc~cm$^{-3}$ \citep[][their Appendix D]{ouyed2026}, so that after the first few years it contributes almost nothing to the dispersion or rotation measure of a source in ordinary interstellar gas. A large rotation measure, $10^{6}$--$10^{8}$~rad~m$^{-2}$ in the first decade and declining afterwards, arises only where the ejecta runs into gas as dense as $10^{6}$~cm$^{-3}$.

\subsection{The crust and the polar valve}
\label{sec:valve}

Section~\ref{sec:main-valve} introduces the polar valve. The estimates behind it are given here; all are to order of magnitude.

\emph{The solid crust.} The bubbles are released 10~km below the surface and radiate at the surface, so they must cross the outermost part of the star, and that part is a solid crust. If the conversion leaves the old crust in place, that is the crust meant here. If the conversion removes it, the top of the envelope is no longer compressed; it expands in about its sound-crossing time, milliseconds, into a shell several hundred metres thick in which nuclei form and which freezes into a new crust; hydrostatic balance with the pressure of inner-crust matter gives about 600~m for a star of 12~km. A lattice of nuclei of charge $Z$ melts at \citep[e.g.][]{haensel2007}
\begin{equation}
T_{\rm m}\simeq1.3\times10^{7}~{\rm K}\;Z^{5/3}\left(Y_{e}\,\rho_{12}\right)^{1/3},
\label{eq:Tmelt}
\end{equation}
where $Y_{e}$ is the number of electrons per baryon and $\rho_{12}$ the density in units of $10^{12}$~g~cm$^{-3}$. For the charges of a neutron-star inner crust, $Z\approx20$--50 \citep[e.g.][]{carreau2020}, and $Y_{e}\rho_{12}$ of a few at the base of the crust, $T_{\rm m}$ is $3\times10^{9}$ to $10^{10}$~K. The interior of the star falls below this within hours to days, and the crust freezes from its base upward in that time. A bubble tens of centimetres across does not hold the energy to melt its way through several hundred metres of lattice.

\emph{The cost of an open column.} The model therefore needs an open path only beneath the magnetic pole, and bubbles that arrive under the cap can provide it by keeping a column as wide as the cap molten. The cost is set by the melting temperature. Matter held at several $10^{9}$~K loses its heat quickly, mostly from the hot base of the crust, and keeping the whole crust molten would take about $3\times10^{43}$~erg~s$^{-1}$ by our estimate, mainly in neutrinos, far more than the star supplies. A column under one cap covers a fraction $f_{\rm pc}$ of the surface and takes that fraction of the power, of order $10^{39}$~erg~s$^{-1}$ at a spin period of 1.7~s, in inverse proportion to the period; the heat lost sideways into the solid crust adds about a per cent. This is several hundred times what the bubbles of the population synthesis carry at the surface over the whole star, and Section~\ref{sec:main-valve} draws the consequences: a valve that is open for a fraction of the time, and a column that refreezes within hours to days when the supply drops.

\emph{Why the valve closes for good.} The power that an open column needs falls as the star slows, so the spin-down makes the valve easier to hold open with age, not harder. The final closing must therefore come from the supply: the core can no longer send to the pole the power that reopening the valve takes, because the release has weakened or because the valve has used most of the field energy (Section~\ref{sec:main-valve}). The star is then an anomalous X-ray pulsar (AXP) or a soft gamma repeater (SGR), radio-quiet and X-ray-loud where the FRB source was the reverse (Appendix~\ref{sec:disc-xrays}).

\emph{What the paper requires of the valve.} The valve has not been modelled beyond these estimates, and the results of this paper do not depend on how it works. They require only that bubbles of the size given in Appendix~\ref{sec:interface} appear in the polar cap at the rate determined in Appendix~\ref{sec:mc-model}; the population synthesis takes every star to release its groups steadily throughout its active life, $t_{\rm FRB}$. The valve may also bear on the emission itself: bubbles held beneath the cap surface side by side, which is what radiating together requires (Section~\ref{sec:main-beam}; Appendix~\ref{sec:array}).

\subsection{Why the bubbles go to the pole}
\label{sec:pole}

A path that is open only at the pole is of use only if the bubbles go there, and here the ferromagnetic core does what the interior of a classical magnetar cannot. Each bubble is a closed loop of flux with a magnetic moment $\mu_{\rm b}\sim B_{\rm c}\ell_{\rm int}^{3}/2$, that of a sphere of radius $\ell_{\rm int}$ filled with a field $B_{\rm c}$, released at the surface of a magnet $10^{16}$ times larger in volume. Outside a uniformly magnetized core the field is that of a dipole,
\begin{equation}
B(r,\theta)=\frac{B_{\rm c}}{2}\left(\frac{R_{\rm c}}{r}\right)^{3}\left(1+3\cos^{2}\theta\right)^{1/2},
\label{eq:Bcore_dipole}
\end{equation}
where $\theta$ is the angle from the magnetic axis: at the surface of the core it is $B_{\rm c}$ at the poles and half of that at the equator. The energy of the bubble in this field is $-\boldsymbol{\mu}_{\rm b}\cdot\boldsymbol{B}$, so the force on it depends on which way its moment points.

A bubble whose moment lies along that of the core has, at the surface of the core, an energy $-\mu_{\rm b}B_{\rm c}(3\cos^{2}\theta-1)/2$, which is lowest at the two magnetic poles. It slides over the surface of the core to the nearer pole and is held there, because the field weakens outward. Bubbles of this kind collect at the pole.

A bubble whose moment is opposed to that of the core is, near the pole, pushed toward weaker field, that is, outward. At the pole the push is along the magnetic axis,
\begin{equation}
F_{\rm mag}=\mu_{\rm b}\left|\frac{\partial B}{\partial r}\right|=\frac{3\mu_{\rm b}B_{\rm c}}{R_{\rm c}}\simeq\frac{3B_{\rm c}^{2}\ell_{\rm int}^{3}}{2R_{\rm c}}.
\label{eq:Fmag}
\end{equation}
The buoyancy of the same bubble is $F_{\rm buoy}\simeq\delta\rho\,g\,(4\pi\ell_{\rm int}^{3}/3)$, with a density deficit $\delta\rho\simeq3B_{\rm c}^{2}/8\pi c^{2}$ for matter whose sound speed is $c/\sqrt3$ and a gravity $g=GM_{\rm c}/R_{\rm c}^{2}$ at the surface of a core of mass $M_{\rm c}$. The ratio of the two, given in Eq.~(\ref{eq:Fratio}), does not depend on the field or on the size of the bubble:

\begin{equation}
\frac{F_{\rm mag}}{F_{\rm buoy}}\simeq\frac{3R_{\rm c}c^{2}}{GM_{\rm c}}\approx130\text{--}400
\label{eq:Fratio}
\end{equation}
for a 2~km core of 0.03 to $0.01\,M_\odot$. The estimate of the buoyancy leaves out the field around the bubble, which reduces it, so the ratio is a lower limit. Near the core the ferromagnet pushes an opposed bubble out a few hundred times harder than buoyancy lifts it (240 times for a core of mean density $10^{15}$~g~cm$^{-3}$), and it does so along the magnetic axis, which is where the open field lines are.

The field lines of the polar cap show how narrow the target is. A dipole field line obeys $\sin^{2}\theta/r={\rm const}$, so the lines that reach the surface of the star within $\theta_{\rm pc}$ of the axis leave the core within an angle $\theta_{\rm pc}(R_{\rm c}/R_{\rm HS})^{1/2}$ of it. On the surface of the core this is a distance, given in Eq.~(\ref{eq:patch}) for the fiducial values of Table~\ref{tab:free}, of

\begin{equation}
R_{\rm pc}\left(\frac{R_{\rm c}}{R_{\rm HS}}\right)^{3/2}\simeq10~{\rm m}
\label{eq:patch}
\end{equation}
from the magnetic axis at $P=1.7$~s. This patch is a fraction $f_{\rm pc}R_{\rm c}/R_{\rm HS}\simeq6\times10^{-6}$ of the surface of the core. A bubble pushed out from inside it surfaces in or near the polar cap; the size of the patch is good to a factor of two or so, because the push is not exactly along the field lines.

The force thus does two things: it collects bubbles at the magnetic pole of the core, and it expels those opposed to the field of the core along its axis, into the polar cap above. What remains to be worked out (Appendix~\ref{sec:open}) is how the release comes to be confined to the ten metres around the axis, and what flux of bubbles reaches the pole. A classical magnetar has no counterpart: its field is carried by currents spread through the star, with no thin interface to shed bubbles and no magnet a few kilometres across beneath the envelope to sort them.

\subsection{Spin, inclination and precession}
\label{sec:spin}\label{sec:precession}

Three spin periods appear in this paper: the birth period of the parent NS, $P_{\rm NS}$, typically 0.3~s; the period of the QCD magnetar at the moment of conversion, $P_{\rm HS}$, typically 0.4~s; and its period when it is observed, some time $t$ after the conversion, which we write $P$ with no subscript. It is typically 1.6~s, and it is the period that enters the polar-cap geometry and every observable.

\emph{Spin-down.} The parent spins down as a magnetic dipole \citep[e.g.][]{shapiro1983}, its period at age $t$ being $P_{\rm NS}(1+t/t_{\rm NS,SpD})^{1/2}$, so that at the conversion time of Eq.~(\ref{eq:tconv})
\begin{equation}
P_{\rm HS}=P_{\rm NS}(1+\zeta_{\rm HS})^{1/2}\simeq \sqrt2\,P_{\rm NS}\ ;
\label{eq:HS-period}
\end{equation}
for the birth periods of radio pulsars (Table~\ref{tab:free}) the median is 0.43~s. After the conversion the star spins down in its own, much stronger, surface field. 
Dipole braking gives
\begin{equation}
P=P_{\rm HS} \left(1 + \frac{t}{t_{\rm HS, SpD}} \right)^{1/2},
\label{eq:spindown}
\end{equation}
where $t_{\rm HS,SpD}$ is taken at the period of conversion, $P_{\rm HS}$. At any later period $P$ the spin-down time, $P/2\dot P$, is
\begin{equation}
t_{\rm HS,SpD}
\simeq200~{\rm yr}
\left(\frac{P}{1.7~{\rm s}}\right)^{2}
\left(\frac{B_{\rm HS}}{4.6\times10^{14}~{\rm G}}\right)^{-2}.
\label{eq:taus}
\end{equation}
At the median period at conversion this is only about 12~yr, whereas the active life is $t_{\rm FRB}\simeq300$~yr. A QCD magnetar therefore spends most of its active life at periods well above $P_{\rm HS}$: a star converted at 0.43~s reaches 2.1~s by the end of it, and the median period of the stars at a random age is 1.56~s.

\emph{The inclination at conversion.} The field of the quark core is new, so the angle $\theta_{\rm B}$ between the magnetic and spin axes need not be that of the parent. We take its direction at conversion to be random, which gives a median of $60^\circ$. Two effects then reduce it.

\emph{The torque of the magnetosphere.} In the three-dimensional simulations of \citet{philippov2014} a plasma-filled magnetosphere spins the star down at a rate proportional to $1+\sin^2\theta_{\rm B}$ and aligns it at a rate proportional to $\sin\theta_{\rm B}\cos\theta_{\rm B}$. Dividing one rate by the other, with the coefficients of the two set to unity, and integrating gives
\begin{equation}
\frac{P\,\sin\theta_{\rm B}}{\cos^{2}\theta_{\rm B}}={\rm const}.
\label{eq:tilt_evolution}
\end{equation}
The period grows by a factor of a few during the active life, so the inclination shrinks only modestly: the median falls from $60^\circ$ at conversion to about $38^\circ$ at a random age, and only about two stars in $10^{5}$ reach $\theta_{\rm B}<0.05^\circ$, a small fraction of the polar-cap angle, which is what a star needs for an observer near its spin axis to see its cap through the whole rotation (Appendix~\ref{sec:sweep}). The torque alone does not produce stars aligned closely enough to be seen through the whole rotation.

\emph{Internal friction.} It is friction inside the star that produces well-aligned stars. The magnetic field deforms the star by an ellipticity
\begin{equation}
\epsilon_{\rm mag}\simeq0.9\times10^{-6}\,
\beta
\left(\frac{\bar B}{10^{15}~{\rm G}}\right)^2
\left(\frac{R_{\rm HS}}{10\ {\rm km}}\right)^4 \left(\frac{M_{\rm HS}}{2M_{\odot}}\right)^{-2}\ ,
\label{eq:epsilon_mag}
\end{equation}
where $\bar B$ is the root-mean-square field over the star and $\beta$, of order unity or less, describes how the field is arranged inside the star and how effectively its stresses deform the star as a whole \citep{lander2017,zanazzi-lai2020}. A deformed star whose symmetry axis is inclined to its spin wobbles: it precesses freely, with period
\begin{equation}
P_{\rm prec}=\frac{P}{\epsilon_{\rm mag}}.
\label{eq:Pprec}
\end{equation}
Friction between the parts of the star takes energy out of the wobble while the angular momentum stays the same, and the star settles into the rotation of least energy. We take the core field to be mainly poloidal, so that the star is flattened along its magnetic axis; the state of least energy is then rotation about that axis, and the damping brings the magnetic axis onto the spin axis \citep{jonesandersson2002}. Following those authors we write the damping time as a number $\zeta_{\rm mag}$ of precession periods,
\begin{equation}
t_{\rm damp}=\zeta_{\rm mag}P_{\rm prec}=\frac{\zeta_{\rm mag}P}{\epsilon_{\rm mag}},
\label{eq:tdamp}
\end{equation}
so that for small inclinations ${\rm d}\ln\theta_{\rm B}/{\rm d}t=-1/t_{\rm damp}$. We extend this to any inclination by replacing $\theta_{\rm B}$ with $\tan\theta_{\rm B}$. Over the life of the star the inclination then falls by $N_e=\int{\rm d}t/t_{\rm damp}$ $e$-folds, and since Eq.~(\ref{eq:spindown}) gives ${\rm d}t=2P\,{\rm d}P/C$,
\begin{equation}
\tan\theta_{\rm B}\rightarrow\tan\theta_{\rm B}\,e^{-N_e},
\qquad
N_e=\frac{\epsilon_{\rm mag}}{\zeta_{\rm mag}}\,\frac{2\,(P-P_{\rm HS})}{C}.
\label{eq:friction}
\end{equation}
The number of $e$-folds grows in proportion to the increase of the period since the conversion. Estimates of $\zeta_{\rm mag}$ for NSs range from $4\times10^{2}$--$10^{4}$ for the coupling between crust and core \citep{alparsauls1988} to $10^{4}$--$10^{5}$ inferred for a magnetar \citep{Li2026}. We adopt $\zeta_{\rm mag}=3\times10^{4}$, for which a star with $\epsilon_{\rm mag}=10^{-4}$ observed at 1.7~s has $t_{\rm damp}\simeq16$~yr and has aligned by 18 $e$-folds, and one with $\epsilon_{\rm mag}=4\times10^{-7}$ has $t_{\rm damp}\simeq4000$~yr and has not aligned at all.

How many stars friction aligns therefore depends on how strongly they are deformed. A field confined to the core has $\bar B=B_{\rm c}(R_{\rm c}/R_{\rm HS})^{3/2}\simeq6.8\times10^{15}$~G, for which Eq.~(\ref{eq:epsilon_mag}) gives $\epsilon_{\rm mag}\simeq9\times10^{-5}\beta$; a star deformed as its surface field alone would deform it has $\beta=(B_{\rm HS}/\bar B)^{2}=(R_{\rm c}/R_{\rm HS})^{3}\simeq4.6\times10^{-3}$ and $\epsilon_{\rm mag}\simeq4\times10^{-7}$. Friction matters for $\epsilon_{\rm mag}\gtrsim3\times10^{-5}$, that is for stars in which the stresses of the core field deform the whole star nearly as much as they can. The aligned stars are thus the most strongly deformed ones. The distribution of $\beta$ adopted in the synthesis, and the share of aligned stars that follows from it, are given in Appendix~\ref{sec:mc-method}. A core field that was mainly toroidal would make the star prolate, and friction would then drive the magnetic axis away from the spin axis \citep{cutler2002}; we do not consider that case.

\emph{Precession does not move the cap.} Because the deformation is produced by the field, its symmetry axis is the magnetic axis. The magnetic axis then keeps a fixed angle to the angular momentum while the star precesses and circles the spin axis once per rotation, exactly as in a star that does not precess. Precession therefore does not move the polar cap relative to the observer; it acts only through the friction that damps it. A magnetic axis inclined to the symmetry axis would move during the precession and could open and close windows of activity, but it would also reveal the spin in the position angle, and we do not adopt it (Appendix~\ref{sec:pol-obs}).

\subsection{The parameters of the model}
\label{sec:params}

Table~\ref{tab:free} lists the parameters of the model, grouped by how each was set. Five were set by the best match to Catalog~2 in a survey of parameter space, and each is tied mainly to one feature of the data: the bubble size to the frequency of the bursts, the radio efficiency to the largest burst energy, and the slope of the group-size law to the number of groups bright enough to be seen from a given distance, and so to the distances of the recorded sources and the share that repeat. The rate of groups decides how often a star bursts, and the active life how many stars are active and how far they have spun down. Three further quantities are taken directly from observations. The rest were fixed beforehand, by the QCD-magnetar model or by standard pulsar physics, and were not varied. The magnetic field of the parent, $B_{\rm NS}$, is not among them: it sets only the delay between the SN and the conversion (Eq.~\ref{eq:main-tconv}), and the model follows the star from the conversion onward.

\begin{table*}[t!]
\centering\footnotesize
\setlength{\tabcolsep}{4pt}
\caption{The parameters of the model, grouped by how each was set. Only the first five were varied. See Appendix~\ref{sec:params}; Table~\ref{tab:main-parameters} gives the short list.}
\label{tab:free}
\begin{tabular}{lll}
\hline\hline
Quantity & Value & What it controls, or its source\\
\hline
\multicolumn{3}{c}{\emph{Set by the best match to CHIME/FRB Catalog~2 in a parameter survey}}\\
Bubble radius at the surface, $R_{\rm b,HS}$ & 14.7~cm; log-normal spread 0.48$^{a}$ & radio frequency, $\nu=0.89$~GHz\\
Radio efficiency, $\eta_{\rm rad}$ & 0.1 & largest burst energy$^{b}$\\
Slope of the group-size law, $\alpha$ & 1.9; $p(N_{\rm G})\propto N_{\rm G}^{-\alpha}$ (Appendix~\ref{sec:avalanche}) & energies, distances, share of repeaters$^{c}$\\
Rate of groups, $r_{\rm G}$ & 600~s$^{-1}$ & how often a star bursts\\
Active life, $t_{\rm FRB}$ & 300~yr; age uniform in $[0,t_{\rm FRB}]$ & number of active stars; their spin periods\\
\hline
\multicolumn{3}{c}{\emph{Taken from observations}}\\
Birth period of the parent, $P_{\rm NS}$ & Gaussian, $300\pm150$~ms & radio pulsars \citep{faucher2006}\\
Bandwidth of a burst & $0.27\,\nu$ & median of Catalog~2\\
Daily CHIME exposure & per source, reweighted$^{d}$ & Catalog~2\\
\hline
\multicolumn{3}{c}{\emph{Fixed beforehand; not varied}}\\
Mass and radius, $M_{\rm HS}$, $R_{\rm HS}$ & $2\,M_\odot$, 12~km & \citet{ouyed2026}\\
Core field and radius, $B_{\rm c}$, $R_{\rm c}$ & $10^{17}$~G, 2~km & give $B_{\rm HS}=4.6\times10^{14}$~G (Eq.~\ref{eq:main-Bsurf})\\
Period at conversion, $P_{\rm HS}$ & $\sqrt2\,P_{\rm NS}$ & $\zeta_{\rm HS}=1$ (Eq.~\ref{eq:HS-period})\\
Avalanche step, $t_{\rm step}$ & $\sqrt3\,R_{\rm c}/c=11.6~\mu$s & sound crossing of the core (Eq.~\ref{eq:main-tav})\\
Line of sight, $\theta_{\rm los}$; inclination, $\theta_{\rm B}$ & isotropic & $\theta_{\rm B}$ then follows Eqs.~(\ref{eq:tilt_evolution}), (\ref{eq:friction})\\
Friction, $\zeta_{\rm mag}$; deformation, $\beta$ & $3\times10^{4}$; median $4.6\times10^{-3}$, width 3.2 in $\ln\beta$ & fixed beforehand; not fitted$^{e}$\\
Density of sources & constant per comoving volume, $z=0.01$--2 & simplest choice\\
\hline
\end{tabular}
\tablecomments{$^{a}$ From star to star, in the logarithm of the size; the median corresponds to bubbles of radius $\ell_{\rm int}=1$~cm at the core (Appendix~\ref{sec:interface}). $^{b}$ Set so that the largest burst energy of the model (Appendix~\ref{sec:Emax}) lies at the largest energies of Catalog~2 (Appendix~\ref{sec:ceiling}). $^{c}$ A group holds between one bubble and the number the polar cap allows, $N_{\rm cap}$ (Appendix~\ref{sec:Emax}). The mean-field value of the slope is $3/2$ (Appendix~\ref{sec:interface}); 1.9 was determined as described in Appendix~\ref{sec:switch}. $^{d}$ The weights undo the bias of a detected sample toward long exposures. The magnetic field of the parent, $B_{\rm NS}$, is not a parameter: it sets only the delay before the conversion. $^{e}$ Appendices~\ref{sec:spin} and \ref{sec:mc-method}.}
\end{table*}

%%%%%%%%%%%%%%%%%%%%%
% APPENDIX B
%%%%%%%%%%%%%%%%%%%%%
\section{Magnetic bubbles and the emission of a burst}\label{app:emitter}
\label{sec:model}

This appendix follows the bubbles from the surface of the quark core to the surface of the star, and then the radio emission of a group from the polar cap to the observer, in the order of Sections~\ref{sec:main-transport} and \ref{sec:main-burst}. It gives the steps and the numbers that those sections leave out. We first collect the timescales of the model (Appendix~\ref{sec:timescales}), then treat what happens inside the star (Appendices~\ref{sec:front}--\ref{sec:cap}) and what happens between its surface and the observer (Appendices~\ref{sec:coherent}--\ref{sec:polarization}). Numerical values are for the parameters of Table~\ref{tab:free} and for a spin period $P=1.7$~s unless another is stated. The radius of a bubble at the surface is $R_{\rm b,HS}=14.7$~cm; the scaling formulas are normalized to the round value of 15~cm, as in the main text. The energies are written as in the main text: $E_{\rm b,HS}$ is the magnetic energy of one bubble at the surface, $E_{\rm rad}$ the radio energy that a group radiates, and $E_{\rm G,iso}$ the isotropic-equivalent energy that an observer infers, written $E$ where it is compared with observations and $E_{\max}$ for its largest value. This appendix adds $E_{\rm G}=N_{\rm G}E_{\rm b,HS}$ for the magnetic energy of a group, with $E_{\rm G,min}$ the least that a survey can detect and $E_{\rm G,max}$ the most that the polar cap can hold.

\subsection{Timescales}
\label{sec:timescales}

The timescales of the model are collected in Table~\ref{tab:timescales}. A bubble takes less than a second to rise. A group takes microseconds to milliseconds to come out, and that, or the sweep of the line of sight across it, is the duration of a burst. The cap of an inclined star crosses the line of sight in a few milliseconds, once per spin period. The star spins down in about two hundred years, far longer than a five-year survey, so the synthesis holds the period of each QCD magnetar fixed during the survey at the value it has reached at its age (Eq.~\ref{eq:spindown}). And the star is active for $t_{\rm FRB}$, the time during which the core feeds the polar valve.

\begin{table*}
\centering\small
\setlength{\tabcolsep}{4pt}
\caption{Timescales of a simulated star in the source frame: median over
the simulated stars and the range that contains 68\% of them. See Appendix~\ref{sec:timescales}.}
\label{tab:timescales}
\begin{tabular}{llcc}
\hline\hline
Timescale & Expression & Median & 68\% range\\
\hline
\multicolumn{4}{l}{\emph{The interface}}\\
\quad Between groups & $1/r_{\rm G}$ & 1.7~ms & same for all\\
\quad Avalanche step & $t_{\rm step}$ (Eq.~\ref{eq:main-tav}) & 11.6~$\mu$s & same for all\\
\multicolumn{4}{l}{\emph{The star}}\\
\quad Active life & $t_{\rm FRB}$ & 300~yr & same for all\\
\quad Spin period$^{a}$ & $P$ & 1.56~s & 0.97--1.98~s\\
\quad Spin-down time$^{a}$ & $t_{\rm HS,SpD}$ (Eq.~\ref{eq:taus}) & 166~yr & 64--268~yr\\
\quad Cap crossing$^{b}$ & $t_{\rm pc}=2\theta_{\rm pc}/\Omega$ & 6.3~ms & 5.0--7.1~ms\\
\quad Precession period & $P/\epsilon_{\rm mag}$ & 40~d & 1.6--970~d\\
\multicolumn{4}{l}{\emph{The observer}}\\
\quad Between groups in the cap & $1/(r_{\rm G}f_{\rm pc})$ & 41~s & 26--53~s\\
\hline
\end{tabular}
\tablecomments{$^{a}$ Of the QCD magnetar, at the age at which it is seen, after
its spin-down (Eq.~\ref{eq:spindown}); at conversion the median period is 0.43~s.
$^{b}$ Through the centre of the cap at the equator; the population uses
the exact time in the cap, Eq.~(\ref{eq:frot_exact}). All entries follow
from the distributions of Table~\ref{tab:free}.}
\end{table*}

\subsection{The interface and its three energies}\label{sec:front}

Section~\ref{sec:main-front} describes the interface at the surface of the quark core, of thickness $\ell_{\rm int}=1$~cm at $R_{\rm c}=2$~km, under 10~km of hadronic envelope, the assumption behind that thickness, and the condition for a piece of it to detach as a bubble (Eq.~\ref{eq:main-detach}). Three magnetic energies are involved, and they differ by many orders of magnitude:
\begin{align}
E_{\rm b,int}
&\sim \frac{B_{\rm c}^{2}\ell_{\rm int}^{3}}{6}
\simeq 1.7\times10^{33}\ {\rm erg},\\
E_{\rm int}
&\sim \frac{B_{\rm c}^{2}R_{\rm c}^{2}\ell_{\rm int}}{2}
\simeq 2\times10^{44}\ {\rm erg},\\
E_{\rm c}
&\sim \frac{B_{\rm c}^{2}R_{\rm c}^{3}}{6}
\simeq 1.3\times10^{49}\ {\rm erg},
\end{align}
for one bubble at the core, for the interface of thickness $\ell_{\rm int}$ that covers the core, and for the core itself. The core is the reservoir, the interface is what the bubbles are drawn from at any one time, and a bubble is the unit in which the energy leaves. None of these is the energy of a burst, which depends on how many bubbles surface together.

\subsection{Avalanches and groups}\label{sec:avalanche}

Bubbles leave the core in avalanches, and the bubbles of one avalanche form a group (Section~\ref{sec:main-transport}). Throughout the paper $N_{\rm G}$ is the number of bubbles in a group and $r_{\rm G}$ the number of groups released per second. With the size law of Eq.~(\ref{eq:main-avalanche}) and the exponent that Catalog~2 requires, a fraction $N_{\rm G}^{-0.9}$ of the groups hold more than $N_{\rm G}$ bubbles: half hold two or fewer, and one in a thousand holds more than about two thousand. With the mean-field value the population has too many repeaters and too many bright bursts (Appendix~\ref{sec:switch}). The law runs from a single bubble up to the largest group that the polar cap can hold (Appendix~\ref{sec:Emax}).

\subsection{The rise to the surface}
\label{sec:interface}

Section~\ref{sec:main-transport} gives the expansion of a rising bubble and its radius and energy at the surface (Eqs.~\ref{eq:main-bubble-growth} and \ref{eq:main-Eb}). The speed quoted there is that of a buoyant rise limited by drag, $v\simeq v_{\rm A}(\ell_{\rm int}/R_{\rm c})^{1/2}$, where $v_{\rm A}=B_{\rm c}/(4\pi\rho_{\rm env})^{1/2}\simeq1.2\times10^{9}$~cm~s$^{-1}$ is the Alfv\'en speed at the core for an envelope density $\rho_{\rm env}\simeq5.4\times10^{14}$~g~cm$^{-3}$, twice the saturation density. A bubble whose field opposes that of the ferromagnetic core is also pushed outward by the field of the core, more strongly than by buoyancy near the core (Appendix~\ref{sec:pole}), which shortens the first part of the rise. The rise is a delay between release and emission and does not enter the population results.

It is the surface values that the observations constrain. The frequencies, the energies and the population results of Appendix~\ref{sec:mc-model} depend on the size of the bubble at the surface, 14.7~cm, and on the surface field, $4.6\times10^{14}$~G. The values at the core, $R_{\rm c}$, $\ell_{\rm int}$ and $B_{\rm c}$, are what those surface values correspond to through Eqs.~(\ref{eq:main-Bsurf}) and (\ref{eq:main-bubble-growth}); they enter directly only in the energy of the reservoir, in the time step of an avalanche (Appendix~\ref{sec:duration}) and in the timescale of the windows (Appendix~\ref{sec:case-studies}).

\subsection{The polar cap}
\label{sec:cap}

The half-angle of the polar cap, its radius and the fraction of the surface that it covers are given in Section~\ref{sec:main-valve} (Eq.~\ref{eq:main-pc}); they vary with the spin period as $P^{-1/2}$, $P^{-1/2}$ and $P^{-1}$. The number of bubbles that fit side by side on the cap, one bubble deep, is
\begin{equation}
N_{\rm pack}
=\left(\frac{R_{\rm pc}}{R_{\rm b,HS}}\right)^2 \simeq9.5\times10^{5}
\left(\frac{P}{1.7~{\rm s}}\right)^{-1}
\left(\frac{R_{\rm b,HS}}{15~{\rm cm}}\right)^{-2}.
\label{eq:Ncapmax}
\end{equation}
A typical burst involves far fewer bubbles than this (Appendix~\ref{sec:coherent}).

In the population synthesis the rate at which groups surface in the cap is written $r_{\rm G}f_{\rm pc}$, where $r_{\rm G}$ is the rate over the whole star: the groups are taken to be released uniformly over the core, and the fraction $f_{\rm pc}$ of them arrives under the cap. With $r_{\rm G}=600$~s$^{-1}$ this is one group in the cap every 45~s at $P=1.7$~s. The groups that arrive elsewhere meet the solid crust (Appendix~\ref{sec:valve}) and give no radio emission. This choice is for bookkeeping; a release concentrated toward the pole would change $r_{\rm G}$ but not the rate in the cap, which is what the data constrain.

\subsection{What a survey can detect}
\label{sec:coherent}

Section~\ref{sec:main-burst} gives the frequency at which a bubble rings, the radio energy of a group and, for the fixed beam, the isotropic-equivalent energy that an observer infers (Eq.~\ref{eq:main-Eiso}). We write $E_{\rm G}=N_{\rm G}E_{\rm b,HS}$ for the magnetic energy of a group, so that $E_{\rm G,iso}=\eta_{\rm rad}E_{\rm G}/f_{\rm pc}$. The fixed beam is an assumption, and it enters every energy in this appendix; Appendix~\ref{app:array} examines a beam that the bubbles form themselves, and Appendix~\ref{sec:Emax} gives a second route to the largest energy that does not use the fixed beam.

For a source at redshift $z$ and luminosity distance $D_{\rm L}$ the fluence in a band $\Delta\nu$ is
\begin{equation}
F_{\rm G}
=\frac{(1+z)E_{\rm G,iso}}
{4\pi D_{\rm L}^{2}\Delta\nu},
\label{eq:fluence}
\end{equation}
and a group is detected if $F_{\rm G}$ exceeds the threshold $F_{\min}$ of the survey, that is, if
\begin{equation}
E_{\rm G}\geq E_{\rm G,min}
=\frac{4\pi D_{\rm L}^{2}\Delta\nu F_{\min}f_{\rm pc}}
{(1+z)\eta_{\rm rad}}.
\label{eq:Emin}
\end{equation}
For the 400-MHz band of CHIME and $F_{\min}=1$~Jy~ms, in a flat $\Lambda$CDM cosmology with $H_0=67.4$~km~s$^{-1}$~Mpc$^{-1}$ and $\Omega_{\rm m}=0.315$,
\begin{equation}
E_{\rm G,min}\simeq
\left(\frac{P}{1.7~{\rm s}}\right)^{-1}\times
\begin{cases}
4\times10^{36}~{\rm erg}, & z=1,\\
4\times10^{34}~{\rm erg}, & z=0.1,
\end{cases}
\label{eq:Emin_z1}
\end{equation}
which correspond to isotropic-equivalent energies of about $10^{40}$ and $10^{38}$~erg. In bubbles, a detectable group needs at least
\begin{equation}
N_{\rm G,min}=
\frac{E_{\rm G,min}}{E_{\rm b,HS}}
\sim
\begin{cases}
4\times10^{4}, & z=1,\\
3\times10^{2}, & z=0.1,
\end{cases}
\end{equation}
at 1.7~s. With the size law of Appendix~\ref{sec:avalanche}, about 0.5\% of the groups that surface in the cap can be recorded from $z=0.1$ and 0.008\% from $z=1$. Most groups are too small to be seen from anywhere but nearby, and this shapes the observed population.

The fixed beam cannot apply to the smallest groups. One bubble would give a burst of $\eta_{\rm rad}E_{\rm b,HS}/f_{\rm pc}\simeq3\times10^{35}$~erg, and no burst could be fainter. The bursts of FRB~20200120E in M81, with fluences of 0.04--0.6~Jy~ms \citep{nimmo2023}, have energies of about $10^{32}$--$10^{33}$~erg at 3.6~Mpc for a bandwidth of 110~MHz, several hundred to several thousand times less. Small groups must therefore radiate into a much wider angle than the cap, as an array of few elements does (Appendix~\ref{sec:array}).

\subsection{The largest burst}
\label{sec:Emax}

The largest burst energy of Section~\ref{sec:main-ceiling} (Eq.~\ref{eq:main-Emax}) is obtained as follows. A group fills at most a slab of the cap one bubble deep, of area $\pi R_{\rm pc}^{2}$ and thickness $2R_{\rm b,HS}$, which holds a magnetic energy
\begin{equation}
E_{\rm G,max}
\simeq \frac{B_{\rm HS}^{2}}{8\pi}
\left(\pi R_{\rm pc}^{2}\right)
\left(2R_{\rm b,HS}\right).
\end{equation}
The isotropic-equivalent energy is $\eta_{\rm rad}E_{\rm G,max}/f_{\rm pc}$, and since $R_{\rm pc}^{2}$ and $f_{\rm pc}$ both vary as $\theta_{\rm pc}^{2}$ the polar-cap angle cancels exactly, which leaves $E_{\max}=\eta_{\rm rad}B_{\rm HS}^{2}R_{\rm HS}^{2}R_{\rm b,HS}$. In units of the energy of one bubble the bound is
\begin{equation}
N_{\rm cap}=\frac{E_{\rm G,max}}{E_{\rm b,HS}}
=\frac32\left(\frac{R_{\rm pc}}{R_{\rm b,HS}}\right)^{2}
\simeq1.4\times10^{6}
\left(\frac{P}{1.7~{\rm s}}\right)^{-1}
\left(\frac{R_{\rm b,HS}}{15~{\rm cm}}\right)^{-2},
\label{eq:Ncap}
\end{equation}
which is $3/2$ times the packing number of Eq.~(\ref{eq:Ncapmax}) because the slab counts the space between the spheres. An avalanche that would exceed $N_{\rm cap}$ cannot develop within the cap, and we discard it: the cap is the finite-size cutoff of the size law. The cap thus fixes both the upper end of the distribution of group sizes and the largest energy of a burst.

A ceiling of the same form follows without the polar cap if a whole group rings in step. Bubbles that ring in step form an array, and the beam of an array narrows as the patch it covers widens. On a star of radius $R_{\rm HS}$ this holds only up to a patch of width $(\lambda R_{\rm HS})^{1/2}$, about 64~m at 0.9~GHz. Beyond that the curvature of the surface turns the outer bubbles away from the direction of the beam, and adding bubbles no longer brightens it. The brightest burst of such an array has
\begin{equation}
E_{\rm G,iso}\simeq\frac{\pi}{6}\,\eta_{\rm rad}B_{\rm HS}^{2}R_{\rm HS}^{2}R_{\rm b,HS},
\label{eq:Ecurv}
\end{equation}
which is Eq.~(\ref{eq:main-Emax}) with a coefficient of about one half, its exact value depending on how the edge of the patch is defined. The independence of the ceiling from the spin period and its decline as $1/\nu$ are therefore properties of a group whose bubbles all ring in step on a curved star, and do not rest on the fixed beam. They do not hold if only part of a group rings in step, as in the array beam of Appendix~\ref{sec:array}.

\subsection{Brightness temperature and the escape of the radio waves}
\label{sec:escape}

A burst of isotropic-equivalent luminosity $10^{42}$~erg~s$^{-1}$ lasting 1~ms, from a star with $P=1.7$~s, radiates a true energy of $3.7\times10^{34}$~erg. For $\eta_{\rm rad}=0.1$ this takes about $3\times10^{3}$ bubbles, 0.2\% of what the cap can hold. The brightness temperature is very high, $T_{\rm b}\simeq7\times10^{42}$~K for emission at 0.6~GHz over a bandwidth $0.27\nu$ from a cap 146~m in radius, whatever the beaming. Such a value rules out incoherent emission, but it sets no limit on a macroscopic current radiating as an antenna. What matters there is that the wave carry less energy than the field that drives it, and the wave field at the cap, about $7\times10^{9}$~G, is $7\times10^{4}$ times weaker than $B_{\rm HS}$.

Once emitted, the wave must cross the magnetosphere, and whether a burst made near the star can do so is debated. A wave in the magnetosphere travels in one of two modes: the extraordinary (X) mode, whose electric vector is perpendicular to the plane of the wave vector and the local magnetic field, and the ordinary (O) mode, whose electric vector lies in that plane. The field of the wave falls as $1/r$ and the dipole field as $r^{-3}$, so the two become equal at $r\sim3\times10^{8}$~cm, inside the light cylinder. Beyond that point a strong wave that crosses the field is damped \citep{beloborodov2021,beloborodov2023}, and low-frequency fast waves can decay into Alfv\'en waves, which do not escape \citep{golbraikh2023}. The ways out that have been proposed require propagation nearly along the field. \citet{qu2022} find that a burst of $10^{42}$~erg~s$^{-1}$ crosses the open-field region with little loss if the plasma there streams outward at a large Lorentz factor and the wave makes an angle of about 0.1~rad or less with the field. \citet{lyutikov2023escape} finds that quasi-parallel propagation is nearly free of dissipation, the O mode losing much less than the X mode. A beam confined to the open field lines of the polar cap, within 0.012~rad of the magnetic axis at 1.7~s, meets the condition on angle of both works; the outflow that \citet{qu2022} also require is not shown here. Beyond the magnetosphere the wave must still cross the wind of the star. \citet{sobacchi2024} argue that strong waves are damped in the wind unless they are produced beyond about $10^{12}$~cm or the wind is strongly altered during the event. The wind is an open issue for this model, as for any in which the burst is made near the star.

\subsection{Rotation and the visibility of the cap}
\label{sec:geometry}
\label{sec:sweep}

Section~\ref{sec:main-observer} gives the time for which the cap of an inclined star faces the observer when the line of sight crosses the centre of the cap of a perpendicular rotator. For any other geometry, with $\theta_{\rm B}$ and $\theta_{\rm los}$ the angles of the magnetic axis and of the line of sight from the spin axis, and $\Omega=2\pi/P$, the magnetic pole describes a circle about the spin axis, and a burst can be seen only while the pole lies within $\theta_{\rm pc}$ of the line of sight. For an inclined star this happens once per turn, provided that the closest approach,
\begin{equation}
\delta=|\theta_{\rm B}-\theta_{\rm los}|,
\end{equation}
is smaller than $\theta_{\rm pc}$. Near the crossing the pole moves across the line of sight at an angular speed $\Omega\sin\theta_{\rm B}$, so the line of sight stays inside the cap for
\begin{equation}
t_{\rm pc}
\simeq
\frac{2\sqrt{\theta_{\rm pc}^{2}-\delta^{2}}}
{\Omega\sin\theta_{\rm B}},
\label{eq:tpc_general}
\end{equation}
which for $\delta=0$ and $\sin\theta_{\rm B}=1$ is Eq.~(\ref{eq:main-tpc}). These are small-angle forms. In the population we use for each star the exact fraction of the turn during which the line of sight lies within $\theta_{\rm pc}$ of the magnetic pole, which follows from the spherical triangle formed by the spin axis, the magnetic axis and the line of sight:
\begin{equation}
f_{\rm rot}=\frac{1}{\pi}\arccos\left(
\frac{\cos\theta_{\rm pc}-\cos\theta_{\rm B}\cos\theta_{\rm los}}
{\sin\theta_{\rm B}\sin\theta_{\rm los}}\right).
\label{eq:frot_exact}
\end{equation}
A star with a small inclination moves its cap slowly across the sky and is seen for a larger part of each turn.

A group that surfaces at a time $t_\phi$ from the middle of the crossing remains in view for
\begin{equation}
w_{\rm geo}^{\rm obs}
=(1+z)\left(\frac{t_{\rm pc}}{2}-t_\phi\right),
\qquad
|t_\phi|\leq\frac{t_{\rm pc}}{2},
\label{eq:width}
\end{equation}
which is at most $(1+z)\,t_{\rm pc}$. This bounds the duration of a burst from an inclined star; the duration itself is set by the group (Appendix~\ref{sec:duration}). Two groups are rarely seen in the same crossing: the expected number of further groups is
\begin{equation}
\lambda_{\rm cross}
=r_{\rm G}f_{\rm pc}t_{\rm pc}\sim10^{-4},
\label{eq:lambda_cross}
\end{equation}
so one burst is one group, at any spin period of the model ($\lambda_{\rm cross}\propto P^{-1/2}$).

For a star seen on every turn (Eq.~\ref{eq:main-aligned}) $f_{\rm rot}=1$, and the observer sees more of its groups than those of an inclined star by a factor $1/f_{\rm rot}=\pi/\theta_{\rm pc}\simeq260\,(P/1.7~{\rm s})^{1/2}$. The condition involves both angles: a small inclination is not enough, and the observer must also lie within a degree or so of the spin axis. Internal friction brings 6.6\% of the stars below $0.05^\circ$ (Appendix~\ref{sec:mc-method}), and about three stars in a million then also have a line of sight inside the cap. These are the stars we compare with the hyperactive repeaters in Appendix~\ref{sec:poleon}.

\subsection{The duration of a burst}
\label{sec:duration}

A cavity of 15~cm left to itself would radiate its energy within a few oscillations, far less than a millisecond. A burst lasts milliseconds because the bubbles of a group come out in succession, and it lasts for the shorter of two times, both set by the group.

The first is the time the group takes to come out, the duration $t_{\rm av}=t_{\rm step}N_{\rm G}^{1/2}$ of its avalanche (Eq.~\ref{eq:main-tav}). The largest group of a star at the median period of the population, 1.56~s, holds $1.6\times10^{6}$ bubbles and comes out in 15~ms.

The second applies to an inclined star. The bubbles of a group surface side by side and cover a patch of radius $R_{\rm b,HS}N_{\rm G}^{1/2}$, a fraction $(N_{\rm G}/N_{\rm pack})^{1/2}$ of the radius of the cap. The line of sight sweeps across the cap in the time $Pf_{\rm rot}$, and across the patch in
\begin{equation}
t_{\rm patch}=P f_{\rm rot}\,\min\left[\left(\frac{N_{\rm G}}{N_{\rm pack}}\right)^{1/2},\,1\right].
\label{eq:tpatch}
\end{equation}

The observer sees the burst for the shorter of the two,
\begin{equation}
w_{\rm pulse}=(1+z)\,\min\left(t_{\rm av},\,t_{\rm patch}\right),
\label{eq:wburst}
\end{equation}
for an inclined star, and $w_{\rm pulse}=(1+z)\,t_{\rm av}$ for a star seen on every turn, whose line of sight never leaves the cap. For a star at that median period crossed through the centre of its cap, $t_{\rm patch}\simeq6~\mu{\rm s}\,N_{\rm G}^{1/2}$, about half $t_{\rm av}$, so the sweep across the patch sets the duration of most bursts from inclined stars, and the avalanche sets it for stars seen on every turn and for inclined stars whose cap crosses the line of sight slowly. Both times grow as $N_{\rm G}^{1/2}$: with the fixed beam, a burst with a hundred times the energy lasts ten times longer. The step $t_{\rm step}$ is the one assumed timescale in these durations, and with the speed of light in place of the sound speed it would be shorter by $\sqrt3$.

\emph{The shortest bursts.} One step of an avalanche lasts 12~$\mu$s, the duration of the shortest bursts known (Table~\ref{tab:scales}), but the energies of those bursts are not those of one step. The eight microsecond bursts of FRB~20121102A at 4--8~GHz \citep{snelders2023} carry $(0.5$--$7)\times10^{37}$~erg each, from their fluences and bandwidths at 972~Mpc. A group of that energy holds tens to thousands of bubbles and takes 0.05--0.2~ms to come out with the fixed beam and 0.4--1~ms with the array beam, for bubbles of 15~cm; the smaller bubbles that the frequency of these bursts calls for make the times longer, and the sweep of the line of sight shortens them only by about half. The model as built does not produce these bursts. They would require a group that is released in a single step. Structure within a burst that is faster than one step, such as the 60~ns shots of FRB~20200120E \citep{nimmo2022}, is likewise not described by the avalanche.

\subsection{Polarization and the position angle}
\label{sec:polarization}

The polarization follows from the mode in which the wave escapes (Appendix~\ref{sec:escape}) and from the geometry of the cap (Appendix~\ref{sec:sweep}). We take the radiation to escape along the open field lines in the X mode. In the O mode, which may escape more easily, every angle below is turned by $90^\circ$, with nothing else changed. The position angle (PA) is the direction of the electric vector on the sky, so it is set by the geometry of the field at the emitting group and not by the oscillation of the bubbles.

A recorded group typically holds a few per cent or less of the bubbles the cap can hold (Appendix~\ref{sec:population}), and so covers a patch of the cap over which the direction of the field changes little. Within a burst the PA is then nearly flat. For a group that fills much of the cap this no longer holds, and the PA of such bursts is left to later work.

From one burst to the next the PA follows the magnetic axis projected on the sky, as in the rotating vector model \citep{radhakrishnan1969}. In an inclined rotator the magnetic axis turns with the star, so the PA carries the spin period, though the swing is limited to the brief crossing of the cap during which bursts are seen. The spin leaves no trace in the PA, or in the arrival times, only if the magnetic axis lies much closer to the spin axis than the line of sight does. We confront this condition with the hyperactive repeaters in Appendix~\ref{sec:pol-obs}.

%%%%%%%%%%%%%%%%%%%%%
% APPENDIX C
%%%%%%%%%%%%%%%%%%%%%
\section{Population synthesis and comparisons with the surveys}
\label{app:population}
\label{sec:mc-model}\label{sec:population}

We now build a population of QCD magnetars, let each star emit as described in Appendix~\ref{app:emitter}, and observe it as CHIME/FRB does, with the fixed beam. The calculation is described first (Appendices~\ref{sec:mc-method}--\ref{sec:rdet}). We then compare the population with Catalog~2 (Appendices~\ref{sec:pop-results}--\ref{sec:switch}) and turn to the hyperactive repeaters, the periodic repeaters and the polarization (Appendices~\ref{sec:poleon}--\ref{sec:pol-obs}).

\subsection{The population}
\label{sec:mc-method}

There is one population of sources. Every star is drawn from the distributions of Table~\ref{tab:free} and receives a redshift, a spin period, a viewing geometry and a daily CHIME exposure.

The birth period of the parent is drawn from a Gaussian of mean 300~ms and dispersion 150~ms, truncated at 20~ms and 5~s \citep{faucher2006}, and the period at conversion follows from it (Eq.~\ref{eq:HS-period}), with a median of 0.43~s. The star then spins down (Eq.~\ref{eq:spindown}) until the age at which it is observed, which is drawn uniformly between zero and $t_{\rm FRB}=300$~yr; the spin-down omits the factor $1+\sin^2\theta_{\rm B}$ of the magnetospheric torque, which changes its rate by at most a factor of two. The line of sight is isotropic. The inclination is isotropic at conversion, $\cos\theta_{\rm B}$ uniform between 0 and 1, and is then reduced, first by the magnetospheric torque (Eq.~\ref{eq:tilt_evolution}) and then by internal friction (Eq.~\ref{eq:friction}), with the deformation factor $\beta$ drawn for each star (Appendix~\ref{sec:spin}). Applying the two one after the other, and not together, is an approximation. Because precession does not move the cap, whether a star can be seen depends only on its inclination, its line of sight and its spin, through the fraction $f_{\rm rot}$ of Eq.~(\ref{eq:frot_exact}).

The deformation differs from star to star. We draw $\beta$ for each star from a log-normal distribution of median $4.6\times10^{-3}$ and width 3.2 in $\ln\beta$, and limit $\epsilon_{\rm mag}$ to $10^{-4}$, close to its value for $\beta=1$ (Appendix~\ref{sec:spin}). The median is $(R_{\rm c}/R_{\rm HS})^{3}$: the typical star is deformed as its surface field alone would deform it, and the stars in the upper tail approach the full deformation that the core field can produce. The ellipticity then has a median of $4.1\times10^{-7}$ and the precession period one of 40~d. For the typical star friction is negligible, 0.05 $e$-folds in its active life. It matters for the stars with $\epsilon_{\rm mag}\gtrsim3\times10^{-5}$, 9\% of the total, and 6.6\% of all stars end with $\theta_{\rm B}<0.05^\circ$, the others being too young; the median inclination of the population falls to $27^\circ$. The number of aligned stars depends on the upper limit of $\epsilon_{\rm mag}$ and on the spread of $\beta$, neither of which was fitted to Catalog~2: with the limit at $2.5\times10^{-5}$ the aligned share falls from 6.6\% to 1.3\%, and with $\beta$ near unity in every star friction would bring 90\% of the stars inside their cap. Below the limit only the ratio $\zeta_{\rm mag}/\beta$ enters.

The stars are spread uniformly in comoving volume between $z=0.01$ and
2, as many per unit comoving volume at every epoch, which gives a median
redshift of 1.36. This is the assumption behind the density of active sources of
Section~\ref{sec:main-engine} and the simplest one. It does not follow the
cosmic star-formation rate, which was several times higher at $z\sim2$
than today \citep{madau2014}; a population that followed it would lie
farther. The limit at $z=2$ is a choice. Each star is assigned a daily CHIME exposure drawn from
the exposures of the Catalog~2 sources. Because these are detected
sources, their exposures are biased toward long ones, and we reweight
the distribution to undo this bias. We follow $2.4\times10^{8}$ stars for
five years, in eight realizations of $3\times10^{7}$ stars each whose
recorded sources are added; this is the number of stars at which the synthesis records about as many sources as CHIME/FRB did.

\subsubsection{Groups}

Each star releases groups at the rate $r_{\rm G}=600$~s$^{-1}$, of which the fraction $f_{\rm pc}$ surfaces in the polar cap (Appendix~\ref{sec:cap}). The number of bubbles in a group is drawn from the size law of Eq.~(\ref{eq:main-avalanche}), between one bubble and the cap limit $N_{\rm cap}$ of Eq.~(\ref{eq:Ncap}), which depends on the spin period of the star when it is observed. Nothing else enters the size of a group: the same law holds for every star and at all times.

The law strongly favours small groups. Half of them hold two bubbles or fewer, and only a fraction $N_{\rm G}^{-0.9}$ hold more than $N_{\rm G}$. At the median period of the population, 1.56~s, a burst detected from $z=0.1$ needs about $3.6\times10^{2}$ bubbles and one from $z=1$ about $4\times10^{4}$ (Eq.~\ref{eq:Emin}), so that 0.5\% and 0.007\% of the groups that surface in the cap can be recorded from these distances. At that period the cap holds at most $N_{\rm cap}\simeq1.6\times10^{6}$ bubbles, and the mean number of bubbles in a group, which we write $\langle N_{\rm G}\rangle$, is about 29, also when averaged over the spread of cap limits in the population. With $r_{\rm G}$ groups per second, a star therefore releases
\begin{equation}
\langle N_{\rm G}\rangle r_{\rm G}\simeq1.7\times10^{4}\ {\rm bubbles\ s^{-1}},
\end{equation}
drawn from the field of the quark core.
\subsubsection{Bubble sizes and the observing band}

The size of the bubbles differs from star to star. We draw $\ln\ell_{\rm int}$ from a normal distribution of width 0.48 about $\ell_{\rm int}=1$~cm, which through Eq.~(\ref{eq:main-bubble-growth}) gives surface radii around $R_{\rm b,HS}=14.7$~cm and frequencies around $\nu=0.89$~GHz at the source. The width, a factor of 1.6 either way in size, was set together with the median in the parameter survey (Table~\ref{tab:free}); a spread is needed because the peak frequencies of Catalog~2 show no trend with distance (Appendix~\ref{sec:pop-results}). A star is therefore visible to a given telescope only if its band overlaps that of the telescope. Each burst is given a bandwidth $0.27\nu$, the median fractional bandwidth of Catalog~2. The model does not predict the bandwidth. A bubble that rings for about four cycles has a band of this width. In this part of the synthesis the energy of a bubble and the energy ceiling are held at their median values, which misstates the number of bubbles in a group by up to a factor of about two in stars with other bubble sizes.

\subsection{From emitting groups to detected bursts}
\label{sec:rdet}

The rate at which CHIME records bursts from a star is the rate of groups
multiplied by the probabilities that a group is visible, energetic
enough, and formed while the source is in the beam:
\begin{equation}
r_{\rm det}=
r_{\rm G}\,
\frac{
f_{\rm pc}\,
f_{\rm rot}\,
f_{F_{\rm min}}\,
f_{\rm transit}
}{1+z}.
\label{eq:rdet}
\end{equation}
Here $f_{\rm rot}$ is the fraction of the rotation during which the cap
faces the observer, Eq.~(\ref{eq:frot_exact}), equal to one for a star seen
on every turn (Eq.~\ref{eq:main-aligned}), and $f_{F_{\rm min}}$ the
fraction of groups above the detection threshold of Eq.~(\ref{eq:Emin}). CHIME observes a given position for a time $t_{\rm exp}$ per
day, so $f_{\rm transit}=t_{\rm exp}/1~{\rm d}$. The factor $1/(1+z)$
converts the source-frame rate to the observer frame.

The factors depend on different properties of a star: $f_{F_{\rm min}}$
on its distance and its cap limit, $f_{\rm pc}f_{\rm rot}$ on its spin and
geometry, and $f_{\rm transit}$ on its position on the sky. Their product spreads $r_{\rm det}$ over many
decades, and the recorded stars come from its upper tail. Whether a star
is recorded once or repeats is then decided by Poisson statistics on its
expected number of bursts.

Table~\ref{tab:bookkeeping1} follows one inclined star through these factors, at $z=0.1$ and at $z=1$, for $P=1.71$~s, the median daily exposure of 3.1~min, and $f_{\rm rot}=1/260$ (Section~\ref{sec:main-observer}). Such a star at $z=1$ is almost never recorded. At $z=0.1$ it is recorded with a probability of 0.14 over five years, and one in fourteen of those recorded repeats. A star seen on every turn skips step~3 and is recorded 260 times more often: about 38 bursts in five years at $z=0.1$ and 0.3 at $z=1$. In the population each factor is spread over the stars, $f_{\rm rot}$ and the daily exposure most widely, and the repeaters are mostly nearby inclined stars with long daily exposures.

\begin{table}
\centering\footnotesize
\setlength{\tabcolsep}{3pt}
\caption{From groups to recorded bursts: the factors of Eq.~(\ref{eq:rdet}) applied one after another to an inclined star with $P=1.71$~s, $f_{\rm pc}=3.7\times10^{-5}$, $f_{\rm rot}=1/260$ and a daily exposure of 3.1~min, placed at two redshifts. The fraction of groups above the CHIME threshold is 0.0055 at $z=0.1$ and $7.9\times10^{-5}$ at $z=1$. See Appendix~\ref{sec:rdet}.}
\label{tab:bookkeeping1}
\begin{tabular}{clcc}
\hline\hline
Step & What happens & $z=0.1$ & $z=1$\\
\hline
1 & Groups over the star, $r_{\rm G}$ & \multicolumn{2}{c}{600~s$^{-1}$}\\
2 & In the polar cap, $\times f_{\rm pc}$ (Eq.~\ref{eq:main-pc}) & \multicolumn{2}{c}{one per 45~s}\\
3 & Cap facing the observer, $\times f_{\rm rot}$ (Eq.~\ref{eq:frot_exact}) & \multicolumn{2}{c}{one per 3.3~h}\\
4 & Above threshold, $\times f_{F_{\rm min}}$ (Eq.~\ref{eq:Emin}) & one per 25~d & one per 4.7~yr\\
5 & In the beam, $\times f_{\rm transit}$ (d$^{-1}$) & $8.7\times10^{-5}$ & $1.3\times10^{-6}$\\
6 & Observer frame, $\div(1+z)$ (d$^{-1}$) & $7.9\times10^{-5}$ & $6.3\times10^{-7}$\\
7 & Expected in five years, $\lambda$ & 0.15 & $1.1\times10^{-3}$\\
8 & Recorded at least once, $1-e^{-\lambda}$ & 14\% & 0.11\%\\
9 & Repeats, if recorded$^{a}$ & 7.1\% & 0.06\%\\
\hline
\end{tabular}
\tablecomments{$^{a}$ The Poisson probability of two or more bursts divided by that of one or more.}
\end{table}

\begin{figure*}
\centering
\safeincludegraphics[width=\textwidth]{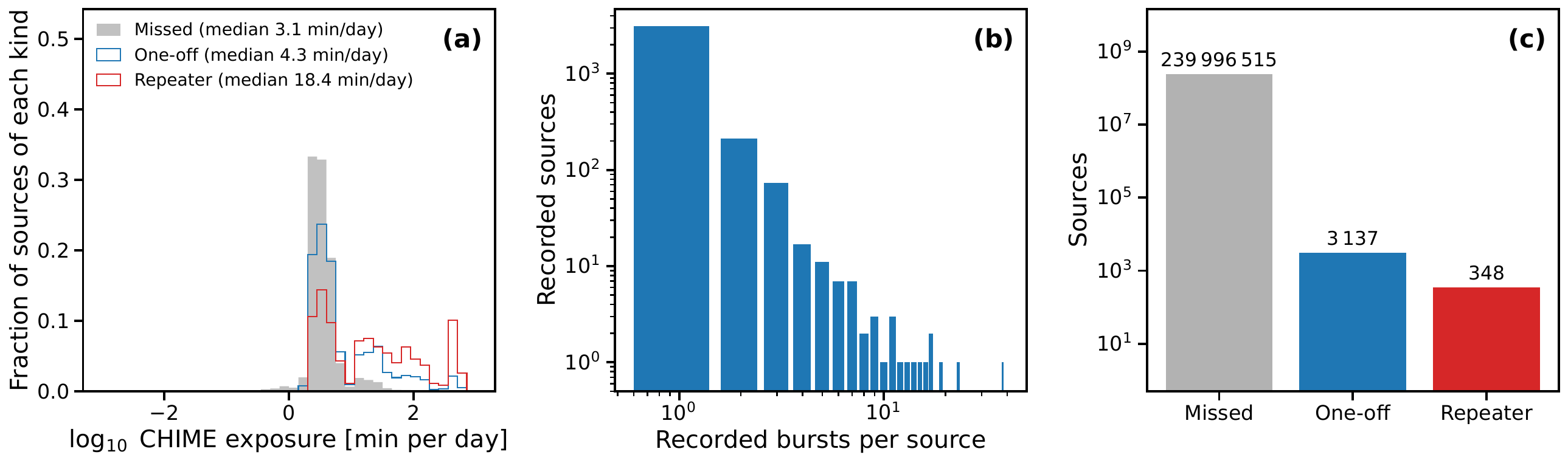}
\caption{The population synthesis. (a) Daily CHIME exposure of the stars
that CHIME misses (median 3.1~min), records once (4.3~min) and records
more than once (18.4~min). (b) Recorded bursts per recorded source.
(c) Outcome: 239,996,515 of the $2.4\times10^{8}$ stars missed, 3137 recorded
once and 348 recorded more than once. See Appendix~\ref{sec:rdet}.}
\label{fig:population}
\end{figure*}

Of the $2.4\times10^{8}$ stars, 3137 are recorded once and 348 more than
once (Fig.~\ref{fig:population}). The repeaters are sources with long
daily exposures, a median of 18~min against 4.3~min for the one-offs and
3.1~min for all stars: a repeater of the model is mostly a nearby star
that CHIME watches for long each day. The recorded bursts have a median
redshift of 0.45, and those of the repeaters 0.28. Since the
interval between recorded bursts is of order $1/r_{\rm det}$, it is set
by the selection factors of Eq.~(\ref{eq:rdet}), not by a clock of the
engine.

\subsection{The CHIME/FRB population}
\label{sec:pop-results}

We compare with CHIME/FRB Catalog~2 \citep{chime2026cat2}, merging the
components of each event and leaving out the hyperactive repeater
FRB~20220912A. That one source supplies 326 of the 812 waiting times
between successive events of a source in the catalog, and 187 of the 236
waits shorter than $10^{-2}$~d; we treat it separately
(Appendix~\ref{sec:poleon}). The comparison sample has 3843 events from 3357
sources, 76 of them repeaters, and 486 waiting times. Energies and
distances are estimated from the excess dispersion measure ${\rm DM_{ex}}$, the dispersion measure of a source less the contribution of the Milky Way, with $z=({\rm DM_{ex}}-80)/1000$ for ${\rm DM_{ex}}$ in pc~cm$^{-3}$. The model values are from the
$2.4\times10^{8}$ stars of Appendix~\ref{sec:mc-method}, which record 3485
sources, close to the 3357 of the sample, and 4361 bursts.

We measure the difference between a simulated and an observed
distribution by the two-sample Kolmogorov--Smirnov distance $D_{\rm KS}$, the
largest difference between the two cumulative distributions. We quote $D_{\rm KS}$
rather than a probability, because with thousands of events any imperfect
model is formally rejected, and the parameters were adjusted to these
same data. Table~\ref{tab:model-vs-chime} summarizes
the comparison.

\begin{table}
\centering\small
\setlength{\tabcolsep}{3pt}
\caption{Model against CHIME/FRB Catalog~2 without FRB~20220912A. $D_{\rm KS}$ is
the Kolmogorov--Smirnov distance between the model and observed distributions. See Appendix~\ref{sec:pop-results} and Section~\ref{sec:main-population}.}
\label{tab:model-vs-chime}
\begin{tabular}{lccc}
\hline\hline
Quantity & Model & CHIME & $D_{\rm KS}$\\
\hline
Share of repeaters & 10.0\% & 2.3\% & ---\\
Bursts per repeater, mean & 3.52 & 7.39 & 0.29\\
Busiest repeater (bursts) & 53 & 104 & ---\\
DM$_{\rm ex}$ median$^{a}$, one-offs & 635 & 525 & 0.13\\
\quad repeaters & 338 & 353 & 0.11\\
$\log E$ (erg), one-offs: 10\% & 38.79 & 38.78 & ---\\
\quad 50\% & 39.94 & 39.93 & 0.03\\
\quad 90\% & 40.85 & 40.82 & ---\\
$\log E$ (erg), repeaters: median & 39.15 & 39.22 & 0.07\\
Fluences$^{b}$, all & --- & --- & 0.29\\
\quad above 5~Jy~ms &--- &  ---& 0.07\\
Share above 5~Jy~ms$^{b}$ & 0.21 & 0.38 & ---\\
$F$ 90, 99\%$^{b}$, one-offs & 10, 50 & 13, 59 & ---\\
\quad repeaters & 13, 115 & 13, 51 & ---\\
Median waiting time (d) & 160 & 27 & 0.36\\
Share of waits $<10^{-2}$~d & 0.003 & 0.100 & ---\\
Share of waits $10^{-2}$--0.5~d & 0.002 & 0.008 & ---\\
Share of waits $\ge0.5$~d & 0.994 & 0.891 & ---\\
Peak frequencies & --- & --- & 0.35\\
Widths, median (ms)$^{c}$ & 0.53 & 0.72 & 0.18\\
\hline
\end{tabular}
\tablecomments{The $2.4\times10^{8}$ stars of Appendix~\ref{sec:mc-method};
energies with model distances blurred by 30\%. $D_{\rm KS}$ is given where the full distributions are compared; a dash marks an entry that does not apply, either because only the distributions are compared (fluences, peak frequencies) or because the row is a single number.
$^{a}$ pc~cm$^{-3}$. $^{b}$ Bursts above $F_{\min}=1$~Jy\,ms; $F$ in
Jy\,ms. $^{c}$ Durations of Eq.~(\ref{eq:wburst}) multiplied by 0.3, to compare
with the catalog width, the standard deviation of a fitted Gaussian
(Appendix~\ref{sec:pop-results}).}
\end{table}

\begin{figure*}
\centering
\safeincludegraphics[width=\textwidth]{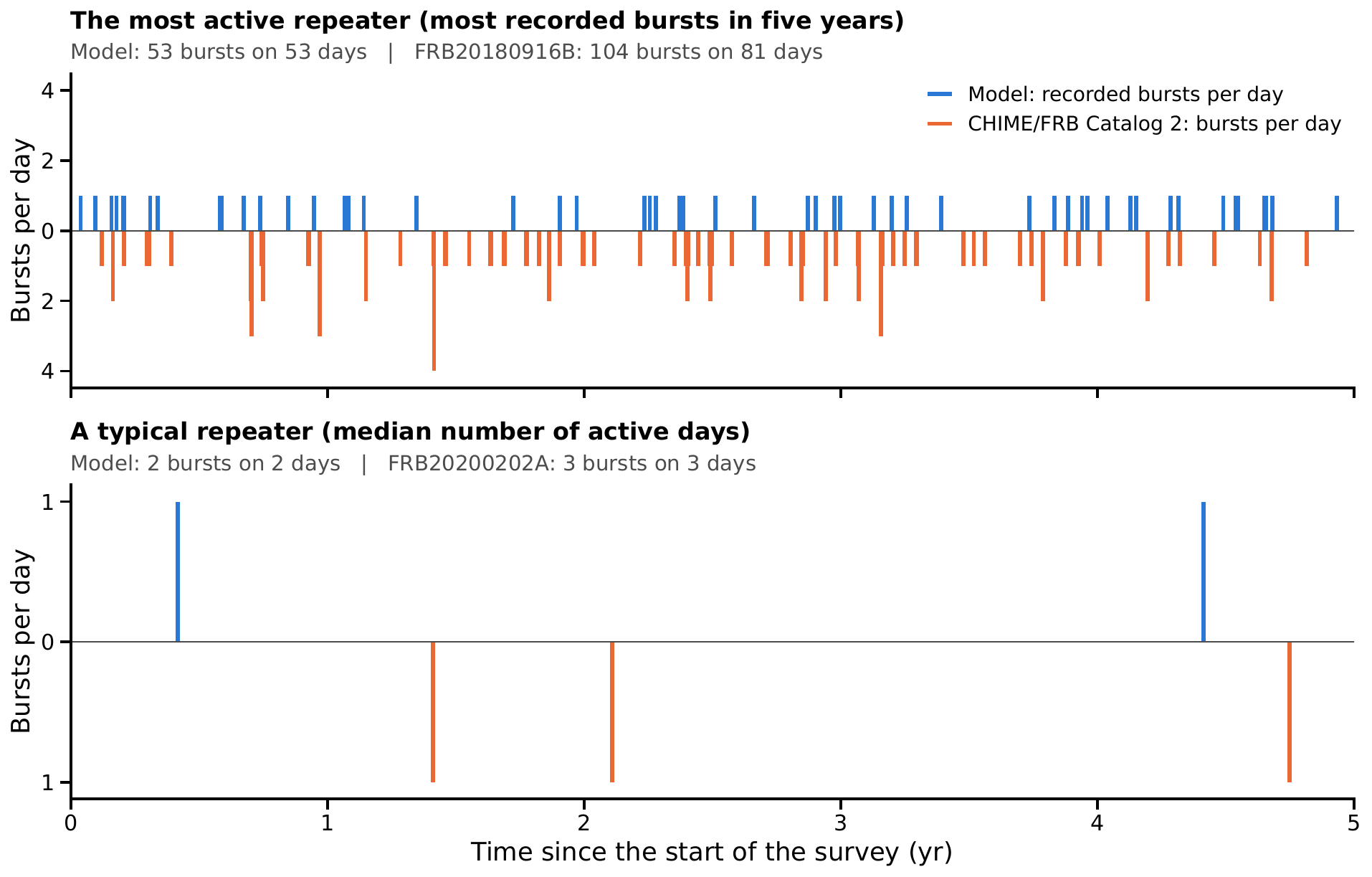}
\caption{Recorded bursts per day over five years for two repeaters of
the population synthesis (blue, above the axis) and two CHIME/FRB
Catalog~2 repeaters (orange, below) picked by the same rule. Top: the
most active repeater (model: 53 bursts on 53 days; CHIME: FRB~20180916B,
104 events on 81 days). Bottom: a typical repeater, with the median
number of days with a recorded burst (model: 2 bursts on 2 days; CHIME:
FRB~20200202A, 3 events on 3 days). See Appendix~\ref{sec:pop-results}.}
\label{fig:repeaters_chime}
\end{figure*}

\emph{Repetition.} Of the recorded sources 10.0\% repeat (348 of 3485,
$\pm0.5$\%), against 2.3\% in Catalog~2. The share depends on the size
law and on the rate of groups (Appendix~\ref{sec:switch}), and on the beam: with
the array beam of Appendix~\ref{sec:array} and the same parameters it is 5.6\%.
The repeaters of the model give fewer bursts each: a mean of 3.52 bursts
against 7.39 ($D_{\rm KS}=0.29$; Table~\ref{tab:multiplicity}), with 61\%
of them recorded only twice against 32\% and 14\% recorded five times or
more against 41\%, and the
busiest gives 53 bursts against 104 from FRB~20180916B. Three model sources
record 30 bursts or more, as three do in the catalog, and none 100 or
more, against one.
Figure~\ref{fig:repeaters_chime} compares them source by source. A
typical repeater of the model gives two bursts on two days in five years,
one of the catalog three on three days (FRB~20200202A). One pattern of the catalog needs a release that varies in time:
FRB~20210601A gave nine events on one day and none on any other. The
model records at most two in a day, because each star repeats at a
constant mean rate.

\emph{Number of stars.} The $2.4\times10^{8}$ stars give 3485 recorded
sources, so the 3357 of the sample require $3.9\times10^{8}$ stars over
the whole sky, CHIME seeing the 60\% of it north of declination
$-11^\circ$. The active stars of Section~\ref{sec:main-engine}, $3\times10^{6}$~Gpc$^{-3}$, within the
628~Gpc$^{3}$ out to $z=2$ number $1.9\times10^{9}$, five times as many.
The birth rate of Section~\ref{sec:main-engine} is therefore sufficient, with room for
a shorter active life or a smaller share of NSs that convert.

\begin{table}
\centering\small
\caption{Bursts recorded per repeater: the 348 repeaters of the model
and the 76 of Catalog~2 ($D_{\rm KS}=0.29$). See Appendix~\ref{sec:pop-results}.}
\label{tab:multiplicity}
\begin{tabular}{lcc}
\hline\hline
Bursts per repeater & Model & Catalog~2\\
\hline
2 & 61\% & 32\%\\
3--4 & 26\% & 28\%\\
5--9 & 9\% & 24\%\\
10--29 & 4\% & 13\%\\
$\geq30$ & 1\% & 4\%\\
\hline
\end{tabular}
\end{table}

\emph{Distances and energies.} The one-offs lie farther than the
repeaters, as observed: median excess dispersion measures of 635 and
338~pc~cm$^{-3}$ against 525 and 353 ($D_{\rm KS}=0.13$ and 0.11). The
model one-offs are about 20\% too far. We do not regard this as
significant: on both sides the excess dispersion measure is turned into a
distance by a rough relation, with a fixed host contribution and a scatter
of about 30\%.
The one-off energies match those of Catalog~2 ($D_{\rm KS}=0.03$): the
10th, 50th and 90th percentiles agree within 0.03~dex. The median energy
of the repeater bursts is 0.07~dex below that
of the catalog ($D_{\rm KS}=0.07$).

\begin{figure*}
\centering
\safeincludegraphics[width=0.92\textwidth]{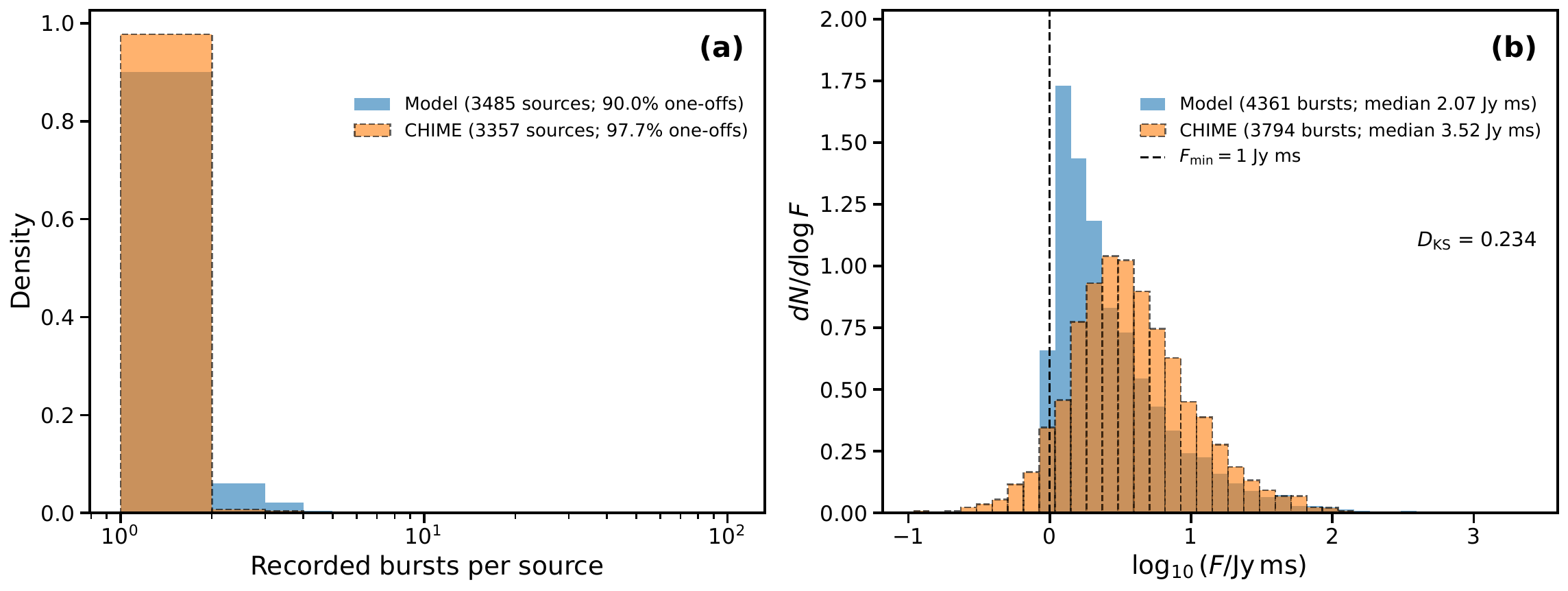}
\caption{Bursts per source and fluences in the population synthesis with the fixed beam, against CHIME/FRB Catalog~2 without FRB~20220912A. Left: bursts recorded per source. Right: fluences of the 4361 recorded bursts and of all Catalog~2 bursts, including those below the threshold of the synthesis, $F_{\min}=1$~Jy~ms (dashed line). The value of $D_{\rm KS}$ shown in the panel, 0.234, is against all Catalog~2 bursts; against the bursts above $F_{\min}$ it is 0.29, and above 5~Jy~ms it is 0.07. See Appendix~\ref{sec:pop-results}.}
\label{fig:fluence}
\end{figure*}

\emph{Fluences.} Above 5~Jy\,ms the model fluences match those of
Catalog~2 ($D_{\rm KS}=0.07$), and the bright end of the one-offs is that
observed: 90th and 99th percentiles of 10 and 50~Jy\,ms against 13 and 59.
Between 1 and 5~Jy\,ms the model has too many bursts
(Fig.~\ref{fig:fluence}): 21\% of its bursts exceed 5~Jy\,ms against 38\%,
the median is 2.0~Jy\,ms against 3.5, and $D_{\rm KS}=0.29$ for all bursts
above $F_{\min}$. Part of the difference lies in the selection, which we
have not modelled: the model is cut sharply at 1~Jy\,ms, whereas the
catalog thins out below a few Jy\,ms, and the sky rate of CHIME is quoted
above 5~Jy\,ms \citep{chime2021cat1}. The repeater bursts keep a tail
that the catalog does not show, a 99th percentile of 115~Jy\,ms against
51.

\begin{figure}[t!]
\centering
\safeincludegraphics[scale=0.5]{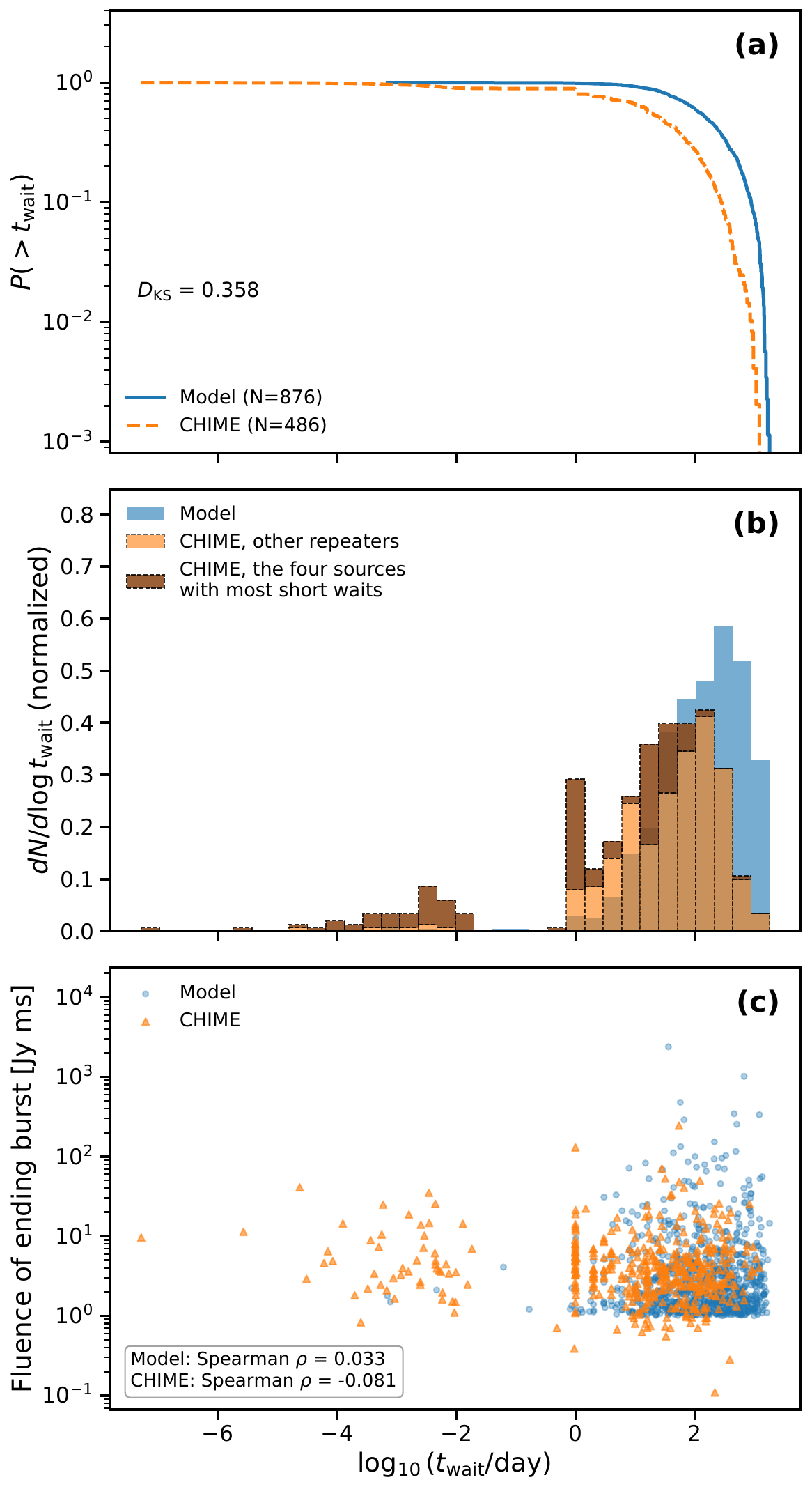}
\caption{Waiting times between bursts recorded from the same source:
the population synthesis (876 waits) and CHIME/FRB Catalog~2
without FRB~20220912A (486). Top: cumulative distributions. Middle:
distributions per logarithmic interval; the left peak of the catalog is
from bursts within one transit, the right one from bursts in different
transits. The darker shade marks the four repeaters with the most waits
shorter than $10^{-2}$~d (FRB~20180916B, FRB~20201124A, FRB~20210601A and
FRB~20181030A), which hold 42 of the 49 such waits. Bottom: fluence of the later burst against the waiting time. See Appendix~\ref{sec:pop-results}.}
\label{fig:waits}
\end{figure}

\emph{Waiting times.} The Catalog~2 waits fall into two groups
(Fig.~\ref{fig:waits}): waits shorter than $10^{-2}$~d, between bursts
recorded in one transit, and waits of half a day or more, between
transits. The model has almost only the second: 0.3\% of its waits are
shorter than $10^{-2}$~d, against 10\%. Groups form independently, so
two detectable groups within one transit of a few minutes are rare. The
long waits are set by the instrument and the geometry
(Eq.~\ref{eq:rdet}), and they are longer than observed: the median wait is 160~d
against 27~d ($D_{\rm KS}=0.36$). The catalog repeaters also burst in
spells, with a median wait 0.2--0.7 times that of random arrivals at
their mean rate, against 0.9--1.0 in the model, whose repeaters are
steady. Both differences have one origin: the catalog repeaters burst
more often while they are active than a steady source at the rate of
the model allows.

The short waits of the catalog come from few sources. Of its 49 waits
shorter than $10^{-2}$~d, 42 belong to four repeaters, FRB~20180916B (19),
FRB~20201124A (9), FRB~20210601A (8) and FRB~20181030A (6), and only 10 of
the 76 repeaters have any (Fig.~\ref{fig:waits}, middle panel). The left
peak is therefore the mark of the few very active sources, which a
steady release does not give (Appendix~\ref{sec:switch}), and not a property of the typical
repeater. For the first of them the model does produce it: a star seen on
every turn, releasing its groups in the cycle of Appendix~\ref{sec:case-studies},
gives CHIME two bursts in one transit often enough that 11\% of its waits
are shorter than $10^{-2}$~d, against 18\% for FRB~20180916B
(Fig.~\ref{fig:windowtimeline}).

\begin{figure*}
\centering
\safeincludegraphics[width=\textwidth]{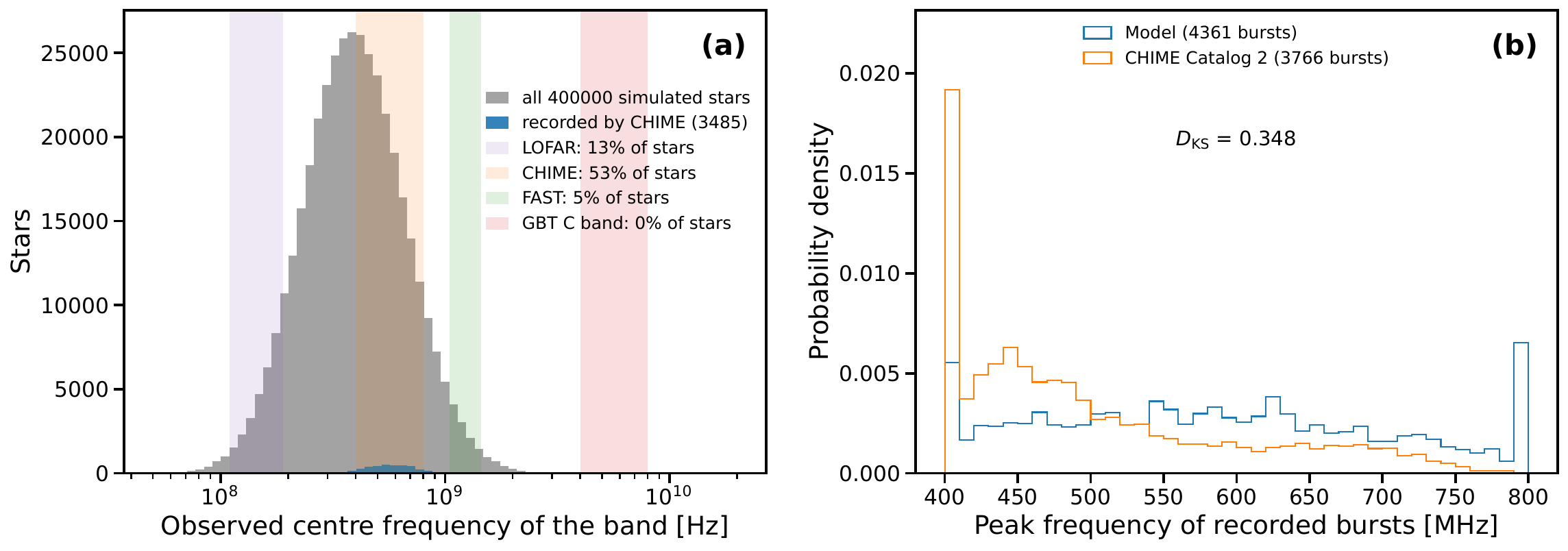}
\caption{Bands of the simulated stars, each with its own bubble size ($\ell_{\rm int}=1$~cm at the core, logarithmic scatter 0.48; lowest mode of a round
bubble). Left: observed centre frequency of the band of a sample of
$4\times10^{5}$ of the simulated stars, and of the 3485 recorded by CHIME; shaded, the
bands of LOFAR, CHIME, FAST and the Green Bank C band, with the share of
stars whose band overlaps each (13\%, 53\%, 5\% and 0\%). Right: peak
frequencies of the 4361 bursts recorded in the synthesis, centre frequency set
to the band edge when outside it, against CHIME/FRB Catalog~2 without
FRB~20220912A ($D_{\rm KS}=0.35$). See Appendix~\ref{sec:pop-results}.}
\label{fig:freqbands}
\end{figure*}

\emph{Frequencies.} The peak frequencies of Catalog~2 do not depend on
the dispersion measure. With one bubble size for all stars, the observed
peak $\nu/(1+z)$ would fall with distance, and the absence of this trend
excludes a single size; this is why the bubble size differs from star to
star (Table~\ref{tab:free}). The distribution of peak frequencies itself
differs from that observed ($D_{\rm KS}=0.35$): the model spreads its bursts over
the CHIME band, the catalog piles them at the bottom (Fig.~\ref{fig:freqbands}).
The comparison uses the centre of the band of each burst; the frequency
dependence of the CHIME beam and the catalog's definition of peak frequency
are not modelled.
The model rate at L band is low: above 5~Jy\,ms its rate there is 0.13 of
its rate at CHIME, against 0.7--2.4 observed (rates at 1.3--1.4~GHz from \citealt{bhandari2018}, \citealt{shannon2018} and \citealt{jankowski2023}, scaled as $F^{-3/2}$, against 525~sky$^{-1}$~d$^{-1}$ for CHIME; \citealt{chime2021cat1}). At low frequency it stays
within the observed limit: its rate at LOFAR is 0.005 of that at CHIME,
against an upper limit of 0.29. Of the simulated stars, 53\% radiate in a
band that overlaps that of CHIME, 13\% in that of LOFAR and 5\% in that of
FAST. Both differences
concern the distribution of bubble sizes, which a single log-normal
spread does not capture. A single repeater is also seen over a wide range
of frequencies, FRB~20180916B from 110~MHz
\citep{pleunis2021lofar,PastorMarazuela2021} to GHz frequencies and
FRB~20121102A up to 4.5~GHz \citep{michilli2018}, whereas each star of
the synthesis radiates in one band 27\% wide.

\emph{Widths.} The catalog width, $w_{\rm cat}$, is not a full duration. It is the
standard deviation of the Gaussian fitted to each component of a burst by
\texttt{fitburst} \citep{chime2021cat1,fonseca2024}. A Gaussian fitted to
a pulse of full duration $w_{\rm pulse}$ has a standard deviation between $0.22\,w_{\rm pulse}$,
for a triangular pulse, and $0.36\,w_{\rm pulse}$, for a flat-topped one; we multiply
the durations of Eq.~(\ref{eq:wburst}) by 0.3 before comparing. The model
widths then have 10th, 50th and 90th percentiles of 0.06, 0.53 and
2.7~ms, against 0.22, 0.72 and 3.25~ms ($D_{\rm KS}=0.18$;
Fig.~\ref{fig:width}). The median and the long widths agree. The model
has more short widths than the catalog, but CHIME samples at about 1~ms
and quotes widths below 0.1~ms as upper limits \citep{chime2021cat1}, so
the short end is not a test. Bursts from stars seen on every turn are
longer than those of inclined stars, a median of 1.2~ms against 0.50~ms,
because no crossing of the patch cuts them short; in the catalogs the
bursts of repeaters are longer than those of one-offs \citep{Pleunis2021}.
No parameter was adjusted to the widths, but the step of
Eq.~(\ref{eq:main-tav}), which matters for the stars seen on every turn and for
those crossed slowly, and the factor 0.3, which depends on the shape of a
burst, are assumptions. The catalog width is that of one component,
from a fit that includes scattering, and the model has neither components
nor scattering.

The model also ties the duration of a burst to its energy: for a given
star the duration grows as $E^{1/2}$ with the fixed beam (Appendix~\ref{sec:duration}). Catalog~2 does
not show a relation of that strength. For its 2903 one-off events with a measured fluence and width and an
excess dispersion measure above 100~pc~cm$^{-3}$, at all fluences, the width grows as
$E^{0.11\pm0.01}$ (Spearman coefficient 0.23), and as the fluence to the
power 0.16--0.28 within bins of redshift. The comparison is not decisive.
The energies rest on rough distances and on fluences that are lower limits,
and an error in the energies flattens the fitted relation: 0.3~dex would
turn an exponent of 0.5 into 0.44, and 0.7~dex would be needed to bring it
to that observed. Seventy per cent of the widths lie below the 1-ms
sampling of CHIME. A firm comparison requires passing the synthesis through the same fit.

The hyperactive repeaters allow a sharper comparison, because FAST has
recorded thousands of bursts from single sources. For a star seen on every
turn the duration of a burst is that of its avalanche
(Eq.~\ref{eq:wburst}), which with the fixed beam is 0.2~ms for a burst of
$10^{38}$~erg and 2~ms for one of $10^{40}$~erg. The bursts of
FRB~20121102A and FRB~20201124A recorded by FAST
\citep{li2021fast,zhangyk2022b} have mean widths of 4.9 and 7.8~ms
\citep{hu2022}, and in three repeaters the width grows with the energy as
$E^{0.25}$ \citep{xiao2022}. The observed widths are those of whole bursts,
which often hold several components, so they are upper limits to the
duration of one group. With the fixed beam the bursts of the model are
shorter and lengthen faster with energy; the array beam brings both
closer to the data (Appendix~\ref{sec:array}), and Fig.~\ref{fig:widthenergy}
compares the two beam models burst by burst.

\subsection{The largest burst energies}
\label{sec:ceiling}

Equation~(\ref{eq:main-Emax}) rests on fewer assumptions than the population
results: the radio efficiency $\eta_{\rm rad}$, the slab geometry and the beaming
into the whole cap. We test it in three ways.

\emph{Energy or power?} We take all the events of Catalog~2 that have a measured fluence and width and an excess
dispersion measure above 100~pc~cm$^{-3}$, repeaters and one-offs together and at all fluences: 3419 events, of which 2903 are one-offs. For each we estimate a redshift from
the excess and an energy from the fluence in the 400-MHz band. The
largest energy is $10^{41.7}$ to $10^{41.9}$~erg in each of six bins of
width between 0.1 and 40~ms (Fig.~\ref{fig:ceiling}). Across this range
it varies as $w_{\rm cat}^{0.08\pm0.12}$, and the 99th percentile as
$w_{\rm cat}^{0.21\pm0.10}$, whereas a ceiling on luminosity would give an exponent
of 1. The envelope is therefore one of energy. Its value,
$E_{\max}=4.5\times10^{41}$~erg for the median bubble, which radiates at
0.89~GHz, is that of Eq.~(\ref{eq:main-Emax}), derived in Appendix~\ref{sec:Emax}, with $\eta_{\rm rad}=0.1$; we set
$\eta_{\rm rad}$ so that the ceiling lies just below this envelope, so the value
is set by the data, while the independence of the width is a test. Eight of
the 3419 events lie above it, the largest by a factor of 1.7. Since
$E_{\max}\propto R_b$ and $\nu\propto1/R_b$, a star whose bubbles
radiate in the CHIME band has $E_{\max}=5\times10^{41}$--$10^{42}$~erg
between 800 and 400~MHz, and none of the events exceeds the upper value.
The fall of the ceiling across the band is not seen, however: the largest
energy is $10^{41.7}$ to $10^{41.9}$~erg in each of five bins of observed
peak frequency between 400 and 800~MHz, where the model expects a factor of
two. This is a weak test, since the highest bin holds seven times fewer
events than the lowest and the catalog peak frequencies pile up at the
bottom of the band; the comparison of two instruments
(Appendix~\ref{sec:predictions}) is the proper one.
The redshifts are rough, the catalog fluences are lower limits, and
widths below 1~ms are poorly resolved; with the resolved widths alone,
the 99th percentile varies as $w_{\rm cat}^{0.31\pm0.19}$.

\emph{How sharp?} We pass the model through the same estimate, blurring
the model distances by 30\% to mimic the scatter between dispersion
measure and distance. Above $E_{\max}=4.5\times10^{41}$~erg the model
then places 0.13\% of its one-offs and 0.16\% of its repeater bursts, and
0.03\% and none above $2E_{\max}$; Catalog~2 has 0.26\% and
0.21\%, and none above $2E_{\max}$. The catalog shares are for the bursts of the comparison sample above 1~Jy\,ms, the threshold of the synthesis: 2678 from one-offs and 467 from repeaters. With true distances no model
burst lies above the ceiling. The ceiling of
the model is therefore as sharp as that of the data, and the blurring of
the distances moves a few model bursts above it, about half as many
one-offs as the catalog shows. It is sharp because groups larger than the
cap do not form (Appendix~\ref{sec:Emax}): 2.9\% of the bursts that would
otherwise have been recorded are removed rather than held at the ceiling. In Catalog~2, 2.4\% of the events lie above
$E_{\max}/3$.

\emph{Shared?} The energy function of the CHIME/FRB population declines
exponentially above $2.4^{+5.4}_{-1.6}\times10^{41}$~erg for an assumed
bandwidth of 1~GHz \citep{shin2023}, that is $1.0\times10^{41}$~erg for
the 400-MHz band used here, below the ceiling and consistent with it. In 1500~hr on the repeater
FRB~20220912A, \citet{ouldboukattine2024} find a characteristic maximum
of $2.1^{+3.8}_{-1.0}\times10^{32}$~erg~Hz$^{-1}$, which they note
agrees with that of one-off FRBs. In 4200~hr on FRB~20240114A the
brightest burst has $1.4\times10^{42}$~erg for an assumed bandwidth of
1~GHz, that is $1.4\times10^{33}$~erg~Hz$^{-1}$
\citep{ouldboukattine2026}. We compare energies per unit bandwidth
because they do not depend on the bandwidth assumed. For a burst
bandwidth of $0.27\nu$, the ceiling at 1.4~GHz is
$7.6\times10^{32}$~erg~Hz$^{-1}$ with the spread of bubble sizes
($E_{\max}\nu$ fixed), and $1.2\times10^{33}$~erg~Hz$^{-1}$ for the
median bubble. The brightest burst of FRB~20240114A therefore reaches
the ceiling, or exceeds it by a factor of up to 1.8, which a surface
field 1.36 times the fiducial value would accommodate. A repeater and the
one-off population are thus consistent with one ceiling, the value to which $\eta_{\rm rad}$ was set. Since the ceiling varies as
$B_{\rm HS}^2$, a shared value requires surface fields within a factor of a few of one another. The most energetic burst known,
FRB~20220610A with $2\times10^{42}$~erg \citep{ryder2023}, requires a
field 2.1 times the fiducial value, or 3.6 times with $E_{\max}\nu$ fixed
at its emitted frequency, 2.6~GHz. In the
population synthesis every star has the same surface field, and the
synthesis holds $E_{\max}$ at its median value, so it does not follow the
$1/\nu$ scaling; with that scaling the ceiling is $2.9\times10^{41}$~erg
for bubbles that emit at 1.4~GHz and $8\times10^{41}$~erg at 0.5~GHz, in
the frame of the source. Groups deeper than one bubble would remove the
scaling.

The energy ceiling fixes the product $\eta_{\rm rad}B_{\rm HS}^{2}$, not $\eta_{\rm rad}$ alone. The model fixes the surface field (Eq.~\ref{eq:main-Bsurf}), and the efficiency then follows: $\eta_{\rm rad}=0.1$. This is high beside the efficiencies usually assumed for FRBs, and the reason is that a bubble holds its energy as an oscillation that is already at the radio frequency (Section~\ref{sec:main-energy}). The two cannot be traded freely. A field 3.2 times stronger with $\eta_{\rm rad}=0.01$ would give the same ceiling and the same radio energies, but the star would then spin down ten times faster, and the parameters of the population would have to be determined again.

A ceiling on energy is expected of any engine that draws each burst from
a fixed store, and its value involves $\eta_{\rm rad}$, so the ceiling alone
does not single out the model. What is specific to it is the combination:
one value, set by the surface field and the emitting length, shared by
repeaters and one-offs, independent of duration, and tied to frequency.
The product
$E_{\max}\nu=\eta_{\rm rad} B_{\rm HS}^2R_{\rm HS}^2\chi c/2\pi\simeq4\times10^{50}$~erg~Hz
does not depend on the bubble size, and since the sizes differ from star
to star (Appendix~\ref{sec:pop-results}), the cutoff of the energy function
falls as $1/\nu$: the cutoff at 1.3~GHz should be about half that at
0.6~GHz. This holds for the fixed beam; with the array beam of
Appendix~\ref{sec:array} the largest energy falls with the spin period instead.

\subsection{What sets the share of repeaters}
\label{sec:switch}

In the comparison sample 2.3\% of the sources repeat; for the full catalog \citet{cook2026} give $2.4\pm0.4$\%, with no significant change over the survey, and list 14 further candidates. In the model the share is set by three things: the rate of groups, the size law and the beam. 

Every star releases groups at the same rate, so a nearby star that CHIME watches for long each day is recorded many times, and such stars fill the sample with repeaters. An analysis of Catalog~2 that uses no physical model of the source shows what the data ask for: \citet{sirota2026} find that the catalog favours population models that contain a separate group of sources seen once, and that models without it produce almost no hyperactive repeaters. The classical picture needs the same extra ingredient. \citet{beniamini2025} identify the prolific repeaters with aligned magnetars and find that viewing geometry alone does not give the observed contrast in rates, so that a further large factor must come from a distinct property of the active sources, such as a stronger field.

With the fixed beam the share is controlled by the slope of the size law, which fixes the fraction of the groups bright enough to be recorded. With the mean-field slope of $3/2$, 5\% of the groups in the cap of a star at $z=0.1$ can be recorded; nearly half of the recorded sources then repeat, and the fluences have a bright tail that CHIME does not see. Lowering the rate of groups does not change this much. The share falls only slowly, and by the time it reaches 7\%, at 10~s$^{-1}$, the repeaters give very few bursts and more stars are needed than are available. With a slope of 1.9 only 0.5\% of the groups are bright enough, each star is recorded less often, and fewer are recorded twice. The share falls to $10.0\pm0.5$\% at the full rate of 600~s$^{-1}$, with a constant density of stars and a fifth of the stars available, and the bright tail of the fluences disappears. This is why we adopt 1.9, at which the one-offs also keep roughly their observed distances. The array beam of Appendix~\ref{sec:array} lowers the share further, to 5.6\% for the same slope.

The steeper law does not by itself give sources that repeat often and hide their spin. The population has three sources with 30 bursts or more, as the catalog has, with 53, 44 and 38 bursts at $z=0.57$, 0.05 and 0.12. All three are inclined stars, whose bursts arrive at one phase of the rotation, whereas the active repeaters that have been searched show no period (Appendix~\ref{sec:poleon}). Stars seen on every turn, which hide their spin, are rare with the fixed beam: 793 exist among the $2.4\times10^{8}$, 102 are recorded, 38 of them more than once, and the busiest gives 23 bursts, from $z=0.18$. With the array beam the busiest source of the population is a star of this kind, with 43 bursts at $z=0.057$ (Appendix~\ref{sec:array}).

A higher rate of groups in some of the well-aligned stars is not the answer. A rate high enough to make the few nearby ones busy makes the many distant ones busy as well: a sample of the size of CHIME's then holds about three sources with 30 bursts or more, as the catalog does, but at median redshifts of 0.42--0.65, whereas the hyperactive repeaters with known hosts, FRB~20220912A and FRB~20201124A, lie at $z=0.077$ and 0.098 \citep{ravi2023,ravi2022host}. What is needed is more such stars nearby, which is the direction the array beam takes.

\subsection{Stars seen on every turn and the hyperactive repeaters}
\label{sec:poleon}

The hyperactive repeaters test any model in which the
bursts come from the polar cap of a rotating star. An inclined source
should show its spin period, yet none was found between 1~ms and 1000~s
in the 1652 FAST bursts of FRB~20121102A \citep{li2021fast}, nor in
searches of four active repeaters over the same range
\citep{du2024search}, and \citet{katz2022} argues that this casts doubt on
emission tied to the rotation of a NS. A period of 1.7~s has since
been reported in FRB~20201124A, on two of 49 days of FAST observations and
on none of the others \citep{du2025period}. Only the hyperactive
repeaters can be tested: a blind search for a spin period needs at least
25--30 bursts even if all arrive at one phase of the rotation ($3\sigma$
over $10^{8}$--$10^{10}$ trial frequencies), so the inclined sources of
the population, with a few bursts each, cannot be searched.

A source seen during a fraction $f_{\rm rot}$ of each turn confines its
bursts to that fraction of the rotational phase, and the length of the mean
resultant of the phases, the Rayleigh statistic, is
$R=\sin(\pi f_{\rm rot})/(\pi f_{\rm rot})$. With the criterion above, a
search of $N$ bursts finds the period when $NR^{2}\gtrsim25$--30, so a source
with $10^{3}$ bursts hides its spin only if $f_{\rm rot}\gtrsim0.86$: its line
of sight must stay in the cap through nearly the whole rotation. In the model
this is a star seen on every turn (Eq.~\ref{eq:main-aligned}), the
geometry that \citet{beniamini2025} proposed for these sources. Internal
friction makes such stars (Appendix~\ref{sec:spin}), and each is about
$260\,(P/1.7~{\rm s})^{1/2}$ times more active than an inclined star (Appendix~\ref{sec:sweep}).

They are too rare, about three in a million, to be studied in the
population runs. We therefore simulate $10^{5}$ of them with the physics of
the population. Each star is drawn as in Appendix~\ref{sec:mc-method} and kept if
friction has brought its inclination below the cap half-angle; its line of
sight is then placed, uniformly in solid angle, in the region from which it
is seen on every turn. The solid angle of that region gives their share of
all stars, $3.2\times10^{-6}$, consistent with the 793 found among the
$2.4\times10^{8}$ stars of the population ($3.3\times10^{-6}$). We observe them as FAST does,
at 1.0--1.5~GHz and above 0.0148~Jy\,ms \citep{zhangyk2023},
with all stars at $z=0.0771$, the redshift of FRB~20220912A
\citep{ravi2023}, for 8.67~h, the total of the 17 FAST sessions on that
source over two months, treated here as one stretch, or at $z=0.098$, that of FRB~20201124A
\citep{ravi2022host}, for 1~h.

The arrival phases are uniform, by construction. Of these stars, 38\%
radiate in a band that overlaps that of FAST; the other 62\% give FAST no
bursts. Those in the band give a median of 16 bursts per hour at $z=0.077$
and 9 at $z=0.098$, nine in ten give fewer than 25 and 17, and the most
active gives 33 and 36, below the mean of
124 per hour of FRB~20220912A. The rate is fixed by the groups that
surface in the cap, $r_{\rm G}f_{\rm pc}\simeq80$~h$^{-1}$ at 1.7~s, of which
10--20\% are bright enough for FAST. It does not depend on the friction,
which sets only how many such stars there are, and it scales with the rate
of groups that the CHIME population requires (Table~\ref{tab:free}).

This lies within the range of FRB~20201124A outside its storms: over 54 days
FAST recorded it at 6--46 bursts per hour \citep{Xu2022}, and two thirds of
the model stars in the band exceed 6 per hour at its distance. The storms
are one to two orders of magnitude above this rate: FRB~20220912A gave up to 390 bursts per hour
and 124 on average over 8.67~h \citep{zhangyk2023}, FRB~20201124A 542 in
one hour \citep{zhangyk2022b}, FRB~20240114A up to 729 \citep{zhang2025crisis},
and FRB~20121102A up to 218 at Arecibo \citep{jahns2023}. The storms call for
a rate of groups several times higher for days to weeks. A steady release
cannot give this; a polar valve that opens in episodes could
(Appendices~\ref{sec:array-costs}, \ref{sec:open}). The bursts of the hyperactive repeaters also cluster in time:
21\% of the FAST bursts of FRB~20121102A \citep{li2021fast} follow the
previous one within a second, which independent groups do not do.

\subsection{The periodic repeaters: a cycle of the interface}
\label{sec:case-studies}

FRB~20180916B and FRB~20121102A are active in windows that recur every
16.35 and about 159~d \citep{CHIME2020Periodic,braga2024}. The geometry of
the model cannot make such windows. The magnetic axis of a star seen on
every turn is the symmetry axis of its deformation, so free precession does
not move the cap (Appendix~\ref{sec:precession}), and friction changes the
inclination only over centuries. The stars that friction aligns precess in
less than a day ($P/\epsilon_{\rm mag}\lesssim16$~h for
$\epsilon_{\rm mag}\gtrsim3\times10^{-5}$), and a slow motion of the
envelope over the core is prevented by the field that threads both, as for
the crust and core of a NS \citep{levin2004}. The windows are also chromatic. In both
sources the window opens earlier at higher frequencies; that of
FRB~20180916B is narrower there and that of FRB~20121102A possibly wider,
at about $1\sigma$ \citep{PastorMarazuela2021,espinozadupouy2026}. This
behaviour disfavours occultation by the wind of a companion and forced
precession of the star by a companion or a fallback disk, and is consistent
with free precession of a star whose emission height depends on frequency
\citep{PastorMarazuela2021,lizanazzi2021}. Free precession that moves the
cap, however, also moves the position angle by more than the data allow
(Appendix~\ref{sec:pol-obs}). We look instead for the origin of the windows in the
engine.

\emph{A timescale of the interface.} The interface, of thickness $\ell_{\rm int}$ at radius $R_{\rm c}$, holds the volume of
$3(R_{\rm c}/\ell_{\rm int})^{2}\simeq1.2\times10^{11}$ bubbles, and the star
releases $\langle N_{\rm G}\rangle r_{\rm G}\simeq1.7\times10^{4}$ of them
each second (Appendix~\ref{sec:mc-method}). Here $\langle N_{\rm G}\rangle$ is the mean number of bubbles in a group. The bubbles therefore carry away the content of the interface once every
\begin{equation}
t_{\rm turn}=\frac{3\,(R_{\rm c}/\ell_{\rm int})^{2}}{\langle N_{\rm G}\rangle r_{\rm G}}
\simeq80~{\rm d},
\label{eq:tturn}
\end{equation}
which is also the magnetic energy of the interface, $E_{\rm int}$ (Appendix~\ref{sec:front}), divided by
the power that the bubbles draw from it. None of
these numbers was chosen with the windows in mind: $R_{\rm c}$ was fixed beforehand, and $\ell_{\rm int}$, $r_{\rm G}$ and the size law were set to reproduce
Catalog~2. The two observed periods lie within a factor of five of $t_{\rm turn}$.

\emph{The proposal.} We propose that the interface does not release its bubbles steadily. It discharges until the release stops, the core recharges it, and
the release starts again. A window is the part of the cycle during which
bubbles are released, and since what leaves the interface in a cycle must be replaced, the period of a star that releases its bubbles at the mean rate
of the population is
\begin{equation}
T_{\rm cyc}=f_{\rm cyc}\,t_{\rm turn},
\label{eq:Tcyc}
\end{equation}
where $f_{\rm cyc}$ is the fraction of the content of the interface given up in each cycle; a star that releases its bubbles faster than the mean has a period shorter in proportion. A threshold for
release that lies above the level at which release stops would give such a cycle,
and the detachment condition of Eq.~(\ref{eq:main-detach}) has the form of such a
threshold. The two levels, and the rate at which the core refills the interface, remain to be computed.

A cycle is not a clock, and the window of FRB~20180916B has recurred for
more than a hundred cycles with no measurable change of period
\citep{sand2023}. For a window of half-width 2.6~d this requires that the
length of a cycle scatter by about 1\% or less. The $\sim10^{10}$ groups
released in one active part fluctuate in number by less than 1\%, even with
the wide spread of group sizes, so a cycle between fixed levels is regular
enough; whether the levels are fixed we cannot say. The difference from a
clock is testable: the phase of a cycle wanders, the error in the predicted
time of a window growing as the square root of the number of cycles
(Appendix~\ref{sec:predictions}).

\emph{Chromatic windows.} The frequency of a burst is set by the size of
its bubbles (Eq.~\ref{eq:main-frequency}), so a window that opens earlier at
higher frequencies means bubbles that are small when the release starts
and larger later. We assume that they grow during the active part as
\begin{equation}
\nu_{\rm obs}(t)=600~{\rm MHz}\left(\frac{t}{T_{0}}\right)^{-1/b},
\label{eq:growth}
\end{equation}
where $t$ is the time since the release started and $T_{0}$ the time at
which the bubbles radiate at 600~MHz, with a log-normal spread $\sigma$ of
sizes at a given time. Each band then records the source only while the
bubbles have the size that radiates in it. We assume further that larger
bubbles are released less often, the number of groups per second varying
as $R_{\rm b}^{-2}$, with $r_{\rm G}=600$~s$^{-1}$ for the bubble of
14.7~cm of Table~\ref{tab:free}. This is what a steady emptying gives: an interface as thick as its bubbles holds $3(R_{\rm c}/\ell_{\rm int})^{2}$ of them, so
giving up a fixed fraction of it per day releases a number that falls as
$\ell_{\rm int}^{-2}$. Other steady rules are as natural, a fixed number per second
or a fixed power, which gives the inverse cube; the inverse square is also
the rule that fits the burst rates below best, so it is one of the adjusted numbers.

\begin{table*}[t!]
\centering\small
\caption{The window of FRB~20180916B in four bands: the cycle of
Appendix~\ref{sec:case-studies} against the observations. Times in days. Widths
are 2.355 times half the range that holds the central 68\% of the bursts.
Burst rates are per hour; of the adjusted numbers only the exponent of the
release rule bears on them.}
\label{tab:window180916}
\begin{tabular}{lcccccc}
\hline\hline
 & \multicolumn{2}{c}{Delay from the 600-MHz peak} & \multicolumn{2}{c}{Width} & \multicolumn{2}{c}{Burst rate}\\
Band & model & observed & model & observed & model & published\\
\hline
4--8~GHz (Effelsberg) & $-3.1$ & $-3.6$ & 1.2 & 1.35$^{a}$ & 0.32 & $0.068^{+0.131}_{-0.054}$\,$^{c}$\\
1.4~GHz (Apertif) & $-1.5$ & $-0.73\pm0.09$ & 1.7 & $1.2\pm0.1$ & 0.13 & 0.08\,$^{d}$\\
600~MHz (CHIME) & 0 & 0 & 2.4 & $2.7\pm0.2$ & 0.54 & $0.8\pm0.3$\,$^{e}$\\
150~MHz (LOFAR) & $+2.7$ & $+2.8$ & 2.6 & 3.45$^{b}$ & 0.22 & $0.039\pm0.013$\,$^{f}$\\
\hline
\end{tabular}
\tablecomments{Observed times: \citet{bethapudi2023} at 4--8~GHz,
\citet{PastorMarazuela2021} at 1.4~GHz and 600~MHz, \citet{gopinath2024}
at 150~MHz, where published values of the delay range from about 2~d
\citep{PastorMarazuela2021} to about 3~d \citep{pleunis2021lofar}. $^{a}$ Span of the eight
bursts detected, in sessions placed where a window was expected.
$^{b}$ A flat window 4.3~d wide, on the measure used here. $^{c}$ Above
0.207~Jy\,ms, inside the window; errors at 95\% confidence \citep{bethapudi2023}. $^{d}$ Above
1~Jy\,ms, averaged over the cycle \citep{PastorMarazuela2021}. $^{e}$ Above
5.1~Jy\,ms, within 2.6~d of the peak \citep{pleunis2021lofar}. $^{f}$ Above
50~Jy\,ms, averaged over the cycle \citep{PastorMarazuela2021}.}
\end{table*}

\emph{FRB~20180916B.} We apply this to a star seen on every turn at
$z=0.0337$, with $P=1.5$~s and a cycle of 16.33~d, and otherwise the
model of Appendix~\ref{sec:model}: the size law of Eq.~(\ref{eq:main-avalanche}) up to what the cap
holds, the energy of a bubble growing as the cube of its radius
(Eq.~\ref{eq:main-Eb}), the efficiency, the beaming and the band of
Table~\ref{tab:free}, and fluences averaged over the band of each
telescope. The active part runs from bubbles that radiate at 12~GHz to
bubbles that radiate at 90~MHz, limits that we fixed and did not fit. A search over
the growth law gives $b=0.3$, that is $R_{\rm b}\propto t^{3.3}$,
$T_{0}=6$~d and $\sigma=0.5$; the active part then lasts 8.2~d, half the
cycle. With the release rule the star draws twice the mean power of a star
of the population and gives up 40\% of the energy of the interface in each cycle, so that by Eq.~(\ref{eq:Tcyc}) the period is $0.40\,t_{\rm turn}/2\simeq16$~d.
Table~\ref{tab:window180916} and Fig.~\ref{fig:windowbands} compare the
result with the windows observed from 150~MHz to 6~GHz. The order of the
bands is automatic, since any growth puts the high frequencies first. The
sizes of the delays and of the widths are not: over a factor of 40 in
frequency the three delays and four widths come out within a factor of
about two of those observed, the windows widening toward low frequency as
observed. They are not within the errors. The window at 1.4~GHz leads that
at 600~MHz by 1.5~d against $0.73\pm0.09$~d and is wider than observed,
1.7~d against $1.2\pm0.1$~d, and the window at 150~MHz is narrower than
observed. A steady growth, by a fixed factor per day, is excluded: its windows
are up to four times too narrow.

\begin{figure*}[t!]
\centering
\safeincludegraphics[width=\textwidth]{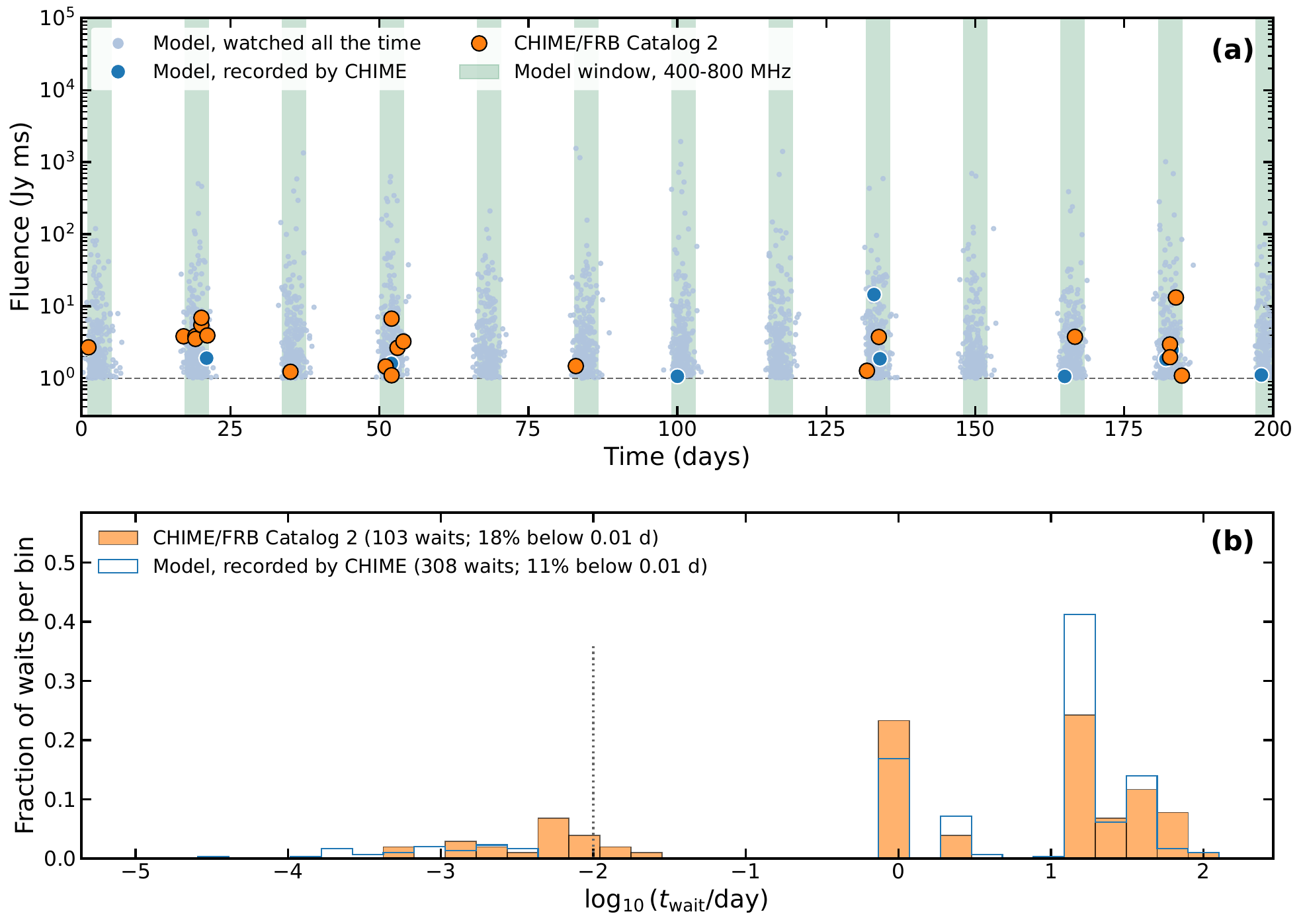}
\caption{FRB~20180916B at 400--800~MHz in the cycle of
Appendix~\ref{sec:case-studies}. (a) Two hundred days. Pale points: model bursts above 1~Jy\,ms if the
source were watched all the time. Blue circles: those that fall in the
6.1~min a day of the CHIME transit. Orange circles: events of CHIME/FRB
Catalog~2. Green bands: the model window in this band (central 95\% of its
bursts). The time origin of the model is free: the catalog events are
shifted as a whole so that their mean phase falls on the centre of the
model window, and the 200~d that hold the most catalog events are shown,
21 of them against 9 for the model in this stretch. The agreement in phase
is therefore by construction; the width of the window and the number of
bursts per cycle, 1.03 against 0.99 over the whole catalog, are not.
(b) Waiting times between the bursts that CHIME records from the source:
the model over 300 cycles (308 waits) and the catalog (103 waits). The
three peaks are waits within one transit, from one day to the next inside
a window, and from one window to the next. Left of the dotted line, waits
shorter than $10^{-2}$~d: 11\% in the model, 18\% in the catalog; the
median wait is 15.0~d in the model and 14.9~d in the catalog. Nothing was
adjusted to the waits, and with 103 catalog waits the comparison is
coarse.}
\label{fig:windowtimeline}
\end{figure*}

No number was adjusted to the burst rates except the exponent of the release rule. The rates are
within a factor of six of the published rates in the four bands, and only
that of CHIME lies within its error; the model gives five to six times too
many bursts at 4--8~GHz and at 150~MHz. With the same number of groups per
second at all sizes the rate at 150~MHz would be 250 times too high,
because the energy of a bubble grows as the cube of its size. At 400--800~MHz
the model can be set against Catalog~2 directly (Fig.~\ref{fig:windowtimeline}).
The window is 2.4~d wide against 2.5~d for the 104 catalog events on the
same measure, and CHIME, which sees the source for 6.1~min a day, would
record 1.03 bursts per cycle above 1~Jy\,ms; the catalog has 0.99 per cycle.
Above 5~Jy\,ms the numbers are 0.18 and 0.28, the catalog fluences being
lower limits. The waits between recorded bursts follow as well: a median
of 15.0~d against 14.9~d, and 11\% of the waits shorter than $10^{-2}$~d,
two bursts in one transit, against 18\% (19 of 103) in the catalog.

The cycling star differs from a star of the
population: with the release rule it sends 17 times as many groups through
its cap, most of them small bubbles at frequencies above the receivers, and
twice the power, and the cycle raises the rate of bursts inside a window
only about twofold. A cycle at the same mean rate leaves the recorded population unchanged ($11.2\pm1.0$\% of the sources repeat and the median wait is 174~d), since CHIME records too few bursts from a source to tell a cycling star from a steady one.

We have applied the cycle to one source. For FRB~20121102A the same law
stretched to 159.3~d gives one burst per hour at FAST inside the window,
against 1652 bursts in 59.5~h \citep{li2021fast}, a factor of 26
(Appendix~\ref{sec:open}); a window that widens toward high frequency is not
addressed. The two most active
repeaters, FRB~20201124A and FRB~20220912A, show spells of activity but no
period. At the end of one spell of FRB~20201124A the low frequencies
outlasted the high ones by several days \citep{bilous2025}, as growing
bubbles would give, and a cycle whose recharge is uneven would give spells
without a period, but nothing in the model says which stars are regular.

\subsection{Polarization}
\label{sec:pol-obs}

The model emits linearly polarized radio in the X mode, with a position
angle that follows the projected field at the emitting group
(Appendix~\ref{sec:polarization}). Most FRBs are strongly linearly polarized,
as the model gives. The circular polarization seen in a minority of
sources, and in many bursts of some repeaters, needs either propagation
effects or a second escaping mode, and the model does not decide
between them.

The geometry of the model fixes how the position angle changes, through
the rotating vector model \citep{radhakrishnan1969}, and gives two tests.

\emph{Inclined sources.} A burst can last until the line of sight leaves the
cap (Eq.~\ref{eq:width}), so the position angle can change during the
burst, and more often for bursts that last longer relative to the
crossing. Among 89 non-repeaters of CHIME/FRB the position angle is
constant in 79\% and varies in 21\% \citep{pandhi2024}. A burst seen
across the whole crossing would show the swing of the rotating vector
model; a constant position angle suggests that a group radiates for only
part of the time it remains visible, as the durations of the model give
(Appendix~\ref{sec:duration}).

\emph{Hyperactive repeaters.} Their position angles vary by less than
about $10^\circ$ within an observing session for FRB~20121102A and
FRB~20180916B \citep{michilli2018,nimmo2021}, by less than $7^\circ$ in 4~h
for FRB~20180916B \citep{bethapudi2025}, and are concentrated, with spreads
of $24^\circ$--$37^\circ$, for FRB~20201124A, FRB~20220912A and
FRB~20240114A \citep{liu2026}. For a star seen on every turn the rotating
vector model gives, over each rotation, a swing of half-amplitude
$\arcsin(\sin\theta_{\rm B}/\sin\theta_{\rm los})$ about a fixed value when
$\theta_{\rm B}<\theta_{\rm los}$, and a full turn of $360^\circ$ when
$\theta_{\rm B}>\theta_{\rm los}$. Among the stars of Appendix~\ref{sec:poleon},
weighted by how often each geometry is seen, the swing is below $10^\circ$
in 79\%, because friction has left their inclination far below the angle of
the line of sight; the rest show the spin in the position angle, as a
partial swing or, when $\theta_{\rm B}>\theta_{\rm los}$, a full turn. We searched for such a swing in the 6131 FAST bursts of FRB~20240114A with a measured position angle
\citep{wang2026pol}, merged into 5128 events within 1~s. A periodogram of
$\cos2\psi$ and $\sin2\psi$, where $\psi$ is the position angle \citep{rajwade2025}, computed in each of the
44 sessions with at least 20 events, finds no period between 0.1 and
200~s. Swings injected at the arrival times of the richest session (1190
events in 4.3~h) are recovered in every trial for a half-amplitude of
$11.5^\circ$ and in three to five trials out of ten for $7.7^\circ$,
whereas the observed spread, $33^\circ$, would need a half-amplitude of
about $45^\circ$. The spread of the position angles is therefore not set
by the rotation.

The rotation thus leaves the position angle nearly fixed in most stars seen
on every turn, whereas the observed angles scatter by $24^\circ$--$37^\circ$
from burst to burst. In the model each group surfaces at its own place in
the cap, and the field there, seen from a line of sight inside the cap,
differs from one group to the next. This may produce the scatter without
any further assumption.

A precessing cap cannot give the windows of the periodic repeaters without
moving the position angle. In free
precession the spin axis stays along the angular momentum and only the
magnetic axis moves, so a window can open and close only if the magnetic
axis moves toward and away from the line of sight by about the radius of
the cap. While the magnetic axis lies farther from the spin axis than
the line of sight does, the position angle turns with the rotation;
while the line of sight is near the edge of the cap, the bursts are
confined to part of the rotation. Scanning the angles that give the
observed windows of FRB~20180916B (the result does not depend on $P$,
since all the angles scale with $\theta_{\rm pc}$), we found none in
which fewer than 10\% of the bursts show a swing larger than $8^\circ$
and fewer than 10\% are confined to part of the rotation;
\citet{bethapudi2025} reach a similar conclusion for precession models of
FRB~20180916B in general. A magnetic axis inclined to the symmetry axis,
which such windows require (Appendix~\ref{sec:precession}), is therefore excluded
by the position angles.

%%%%%%%%%%%%%%%%%%%%%
% APPENDIX D
%%%%%%%%%%%%%%%%%%%%%
\section{The array beam}
\label{app:array}
\label{sec:array}

The results of Appendix~\ref{sec:mc-model} rest on the fixed beam of Eq.~(\ref{eq:main-Eiso}), in which the radio fills the open field lines above the cap (Section~\ref{sec:main-beam}; Appendix~\ref{sec:coherent}). Several results depend on it, most directly the share of repeaters and the energy of the faintest bursts. In this appendix we let the bubbles form the beam themselves, and show what changes. The five parameters stay as they are (Table~\ref{tab:free}).

\subsection{Why the bubbles would form an array}
\label{sec:array-why}

A single bubble is about one wavelength across and radiates in nearly all directions. A narrow beam needs many bubbles side by side, ringing in step, over a patch many wavelengths wide. Bubbles that rise freely from the core (Fig.~\ref{fig:main-engine}c) do not provide this: those of a group reach the surface one after another, each rings for only a few cycles, and so they do not ring together.

The polar valve can change this. The column beneath the cap (Fig.~\ref{fig:main-engine}a) is where the bubbles collect before they surface (Appendix~\ref{sec:valve}), and bubbles held there come out side by side and not one at a time. We suppose that a group surfaces in successive sheets, as the $N_{\rm G}^{1/2}$ steps of an avalanche suggest, and that the bubbles of one sheet ring in step. A sheet is the set of bubbles that surface together in one step of the avalanche, one bubble thick at the surface of the star. For the bubbles of a sheet to ring in step they must start within a quarter of a period, 0.3~ns. What releases a sheet so sharply is not yet known, and it is the assumption on which this appendix rests.

Each sheet is then a filled array of $n=N_{\rm G}^{1/2}$ bubbles. Packed side by side, each bubble takes a square of side $2R_{\rm b,HS}$, so the sheet covers an area $A=n\,(2R_{\rm b,HS})^{2}$. An antenna of area $A$ has a gain $4\pi A/\lambda^{2}$ over an isotropic source, where $\lambda=2\pi R_{\rm b,HS}/\chi$ is the wavelength at which the bubbles ring (Eq.~\ref{eq:main-frequency}). The bubble radius cancels, and the gain is $4\chi^{2}n/\pi\simeq9.6\,n$ for $\chi=2.74$ (Section~\ref{sec:main-beam}). The beam fills a solid angle $4\pi$ divided by the gain, so its half-angle is $(4/9.6\,n)^{1/2}$: about $9^\circ$ for a group of 300 bubbles, $4^\circ$ for $10^{4}$, and $1^\circ$ for the largest group, $N_{\rm cap}$ (Eq.~\ref{eq:Ncap}). We keep $N_{\rm cap}$ as the largest group. A sheet of such a group holds $N_{\rm cap}^{1/2}\simeq1.2\times10^{3}$ bubbles and covers about 100~m$^{2}$, so it is only about 10~m across and does not fill the cap, whose radius is 146~m; what limits a group in this picture is not established. We let the beam point along the normal to the surface at a random place in the cap. The isotropic-equivalent energy of the burst is
\begin{equation}
E_{\rm G,iso}=9.6\,\eta_{\rm rad}E_{\rm b,HS}N_{\rm G}^{3/2},
\label{eq:Earray}
\end{equation}
in place of Eq.~(\ref{eq:main-Eiso}), and a burst is recorded only if the line of sight lies inside its beam.

\subsection{The population with an array beam}
\label{sec:array-pop}

\begin{figure}
\centering
\safeincludegraphics[scale=0.5]{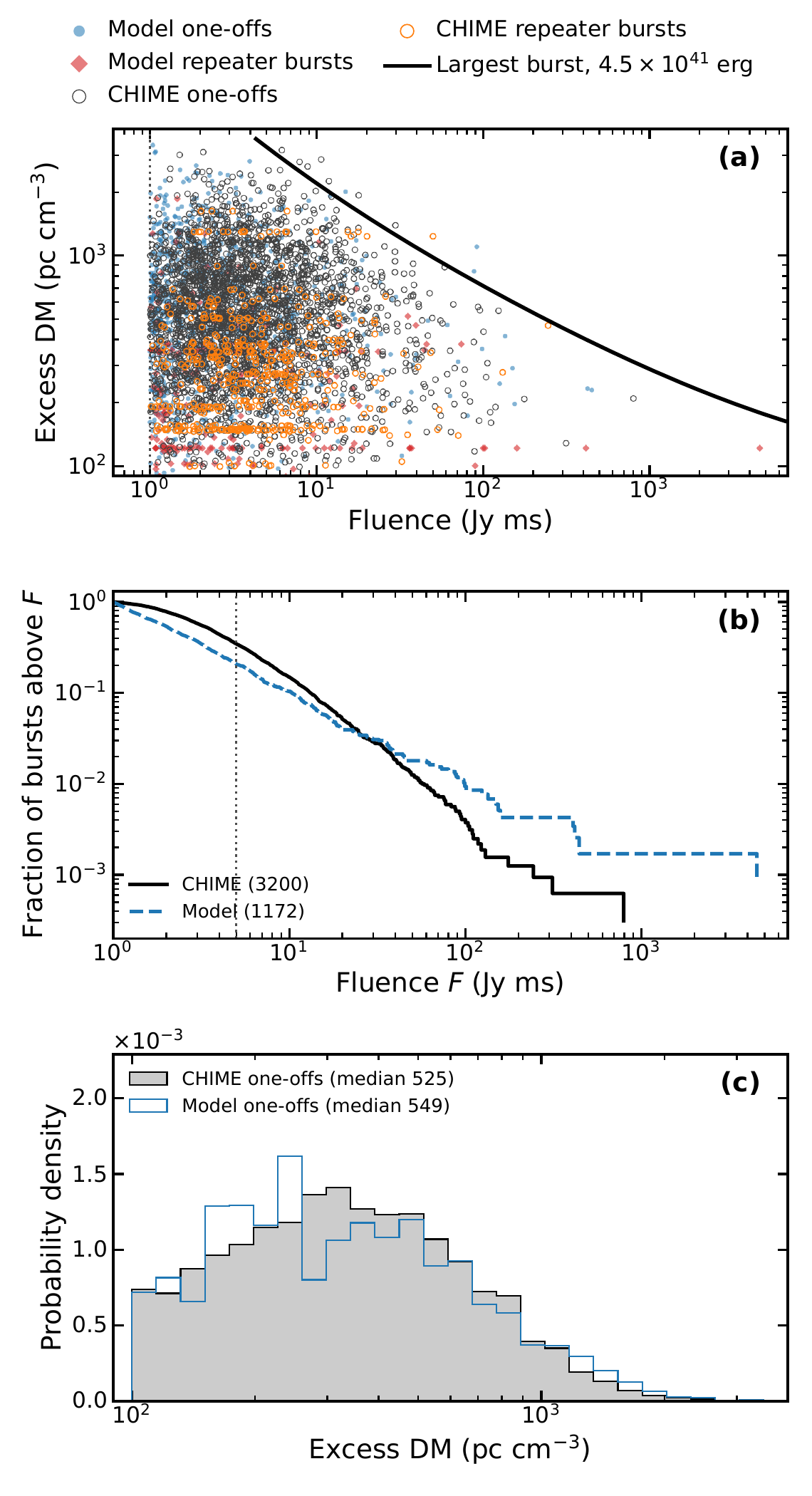}
\caption{As Fig.~\ref{fig:dmfluence}, for the run with the array beam ($8\times10^{7}$ stars, 1172 recorded bursts, all shown). The line is the largest burst energy of the fixed beam, kept for comparison: 0.26\% of the model bursts and 0.25\% of the catalog bursts lie beyond it. The one-off sources have a median excess dispersion measure of 549~pc~cm$^{-3}$ against 525 ($D_{\rm KS}=0.07$). See Appendix~\ref{sec:array-pop}.}
\label{fig:dmfluence-array}
\end{figure}

We repeated the population synthesis of Appendix~\ref{sec:mc-model} with this beam and the same five parameters (Table~\ref{tab:free}). We followed $8\times10^{7}$ stars, a third as many as with the fixed beam. They give 1015 recorded sources, of which 57 repeat. The share of repeaters is $5.6\pm0.7$\%, against 10.0\% with the fixed beam and 2.3\% in the catalog. The reason is that small groups now have wide and weak beams. Nearby stars are recorded mostly through small groups, so they lose more detections than distant stars do, and it is the nearby stars that are recorded twice. The one-offs also move to the distances of the catalog, with a median DM of 549~pc~cm$^{-3}$ against 635 with the fixed beam and 525 observed (Fig.~\ref{fig:dmfluence-array}), and their energies stay close to the observed ones (median $\log E$ of 39.81 against 39.93; KS distance 0.084, against 0.025 with the fixed beam). The faintest bursts are no longer bounded at $3\times10^{35}$~erg: groups of one to four bubbles have $10^{32}$--$10^{33}$~erg, the range of FRB~20200120E. The busiest source is a star aligned by friction and seen close to its spin axis, at $z=0.057$, with 43 bursts.

The durations change as well. The duration of a burst is set by the number of its bubbles, and a burst of given isotropic-equivalent energy now holds more of them. For a star seen on every turn the duration is that of the avalanche, which grows as $N_{\rm G}^{1/2}$ (Eq.~\ref{eq:main-tav}). With the fixed beam the energy grows as $N_{\rm G}$ (Eq.~\ref{eq:main-Eiso}), so the duration grows as $E^{1/2}$; with the array beam the energy grows as $N_{\rm G}^{3/2}$ (Eq.~\ref{eq:Earray}), so the duration grows as $E^{1/3}$. It is 1.1~ms at $10^{38}$~erg and 5~ms at $10^{40}$~erg, against 0.2 and 2~ms with the fixed beam.

Figure~\ref{fig:widthenergy} sets the two beam models of this paper, the fixed beam and the array beam, side by side against the same bursts, and is the most direct way to see how they compare. The bursts are those of one source, FRB~20240114A, for which FAST has published the equivalent width and the energy of 11,553 bursts \citep{zhang2025crisis}. FAST records this source near 1.2~GHz, which is 1.4~GHz in its frame, so its bubbles are 9~cm in radius, smaller than the median of the population, and each holds about a quarter of the energy, which varies as the cube of the radius (Eqs.~\ref{eq:main-frequency} and \ref{eq:main-Eb}). That rescaling is fixed by the frequency; no parameter is adjusted. The array beam gives the right durations. Over nearly four decades in energy the shortest bursts stay within a factor of 2.5 of its line, only 0.3\% of the bursts are shorter than half the line, which is the least an equivalent width can be, and the typical burst is longer than the line by a factor that falls from 2.6 at $10^{36}$~erg to one near $10^{40}$~erg. With the fixed beam the bursts would be twelve times shorter than observed. No burst outlasts the largest group that the cap can hold, 22 to 49~ms for spin periods of 2.1 to 0.43~s: the longest lasts 23~ms, which all but the slowest stars allow.

The agreement is not complete. The widths grow as $E^{0.19}$, more slowly than the $E^{1/3}$ of the array beam, so that above $10^{39}$~erg four bursts in ten are shorter than the line. Part of any such slope is built in, because the energy of a burst contains its width. A burst that holds several groups, or one seen away from the axis of its beam, lies above the line; what makes the brightest bursts shorter than the line is not yet explained. The comparison is for one source. The widths of the CHIME population have been computed with the fixed beam only (Table~\ref{tab:main-comparison}). With the array beam they belong to the full study (Appendix~\ref{sec:array-costs}). A comparison with single components of bursts, each the work of one group, would be sharper than one with whole bursts (Section~\ref{sec:main-twobeams}).
\subsection{What the array costs, and what comes next}
\label{sec:array-costs}

The array beam has costs. The largest burst energy becomes $E_{\max}^{\rm arr}=9.6\,\eta_{\rm rad}E_{\rm b,HS}N_{\rm cap}^{3/2}$, which depends on the spin period, from $1.5\times10^{42}$~erg at 0.43~s to $1.4\times10^{41}$~erg at 2.1~s, and no longer on the frequency, so the $1/\nu$ law of Appendix~\ref{sec:Emax} no longer holds. At the median period it is $2.2\times10^{41}$~erg, below the 5--$8\times10^{41}$~erg of the largest bursts of Catalog~2 (Appendix~\ref{sec:ceiling}). A burst of given isotropic-equivalent energy needs more bubbles, 6 times more at $10^{40}$~erg and 29 times more at $10^{38}$~erg, which shortens the least time for which the core can sustain FRB~20240114A from about 350~yr (Appendix~\ref{sec:budget}) to a few decades. Beams several degrees wide leave the open field lines (Appendix~\ref{sec:escape}). The repeaters lie nearer and their bursts are fainter than in the catalog (KS distances of 0.28 and 0.24), and 70\% of them have two bursts. How such a star hides its spin and how its position angle behaves are left to the full study.

Table~\ref{tab:beams} sets the two beam models side by side. With the same five parameters the array beam moves four quantities toward the data: the share of repeaters, the distances of the one-offs, the faintest bursts, and the durations of the bursts of the hyperactive repeaters. It fits the energies of the one-offs less well, it replaces the fall of the largest energy with frequency by a fall with spin period, and how it hides the spin of a star is not yet known. A beam formed by the bubbles themselves thus brings the share of repeaters and the faintest bursts closer to the data, with the same five parameters.

We keep the fixed beam for the results of this paper, because the parameters were determined with it and only for it have all the comparisons been carried out. We regard the array beam as the most promising direction for the model. A full study, with its own choice of parameters, its widths, its polarization and the physics that makes a sheet ring in step, is the next step.

That study must also put the valve itself in the population. A valve cannot stay open, since an open valve would use up the field energy of the core in a few decades (Appendix~\ref{sec:valve}), so a star releases its bubbles in episodes. If most stars keep their valve nearly shut and a few keep it open, most sources would be recorded once and a few many times, which is what the catalogs show. Whether this brings the share of repeaters down to that observed depends on how long an episode lasts and on how the open fraction differs from star to star, and is part of that study.

\begin{table}[t!]
\centering\footnotesize
\setlength{\tabcolsep}{3pt}
\caption{The fixed beam of this paper and the array beam, with the same five parameters. See Appendix~\ref{sec:array-costs} and Section~\ref{sec:main-twobeams}.}
\label{tab:beams}
\begin{tabular}{lccc}
\hline\hline
 & Fixed & Array & Observed\\
\hline
Share of repeaters & 10.0\% & $5.6\pm0.7$\% & 2.3\%\\
Median DM of one-offs$^{a}$ & 635 & 549 & 525\\
$D_{\rm KS}$ of one-off energies & 0.025 & 0.084 & \nodata\\
Faintest burst (erg) & $3\times10^{35}$ & $10^{32}$ & $10^{32}$--$10^{33}$\,$^{b}$\\
Duration (ms)$^{c}$ & 0.2, 2 & 1.1, 5 & 5--8\,$^{d}$\\
Duration grows as & $E^{1/2}$ & $E^{1/3}$ & $E^{0.19}$--$E^{0.25}$\,$^{e}$\\
Largest energy ($10^{41}$~erg) & 4.5 & 1.4--15\,$^{f}$ & 5--8\,$^{g}$\\
\quad falls with frequency & yes & no & \nodata\\
\quad falls with spin period & no & yes & \nodata\\
Hides its spin & yes & not examined & \nodata\\
\hline
\end{tabular}
\tablecomments{$D_{\rm KS}$ is the Kolmogorov--Smirnov distance between the model and the catalog distributions; smaller is closer. Dots mark an entry for which there is no observed value: either none applies ($D_{\rm KS}$ is itself a comparison with the catalog) or it has not been measured. $^{a}$ pc~cm$^{-3}$. $^{b}$ FRB~20200120E (Appendix~\ref{sec:coherent}); the array value uses the gain derived for many bubbles and is uncertain by an order of magnitude for one bubble. $^{c}$ At $10^{38}$ and $10^{40}$~erg, for a star seen on every turn. $^{d}$ Mean widths of whole bursts of FRB~20121102A and FRB~20201124A at FAST \citep{hu2022}; no energy is attached to them. $^{e}$ FRB~20240114A (Fig.~\ref{fig:widthenergy}) and \citet{xiao2022}. $^{f}$ From a spin period of 2.1~s to one of 0.43~s; 2.2 at the median period. $^{g}$ Largest energies of Catalog~2 (Appendix~\ref{sec:ceiling}).}
\end{table}

%%%%%%%%%%%%%%%%%%%%%
% APPENDIX E
%%%%%%%%%%%%%%%%%%%%%
\section{Energy budget, X-rays, predictions and open questions}
\label{app:discussion}
\label{sec:discussion}

Appendices~\ref{sec:mc-model} and \ref{sec:array} compare the model with the data for the two beam models. Table~\ref{tab:accounts} collects the observed properties of FRBs that the model accounts for and the ingredient from which each follows. The population entries come from the fixed-beam synthesis, in which every star obeys the same laws, with five parameters set to reproduce Catalog~2 and the band of a burst taken from it (Table~\ref{tab:free}); the last row comes from the array beam. The others follow from the structure of the star.

\begin{table*}[t!]
\centering\footnotesize
\setlength{\tabcolsep}{4pt}
\caption{Observed properties of FRBs and their origin in the model.}
\label{tab:accounts}
\begin{tabular}{lll}
\hline\hline
Observation & Origin in the model & Where\\
\hline
Radio frequencies near 1~GHz & bubbles of radius about 15~cm at the surface & Section~\ref{sec:main-burst}\\
Millisecond durations & release of a group; crossing of the patch it covers & Appendix~\ref{sec:duration}\\
Energies of the CHIME bursts & number of bubbles in a group, a power law & Appendix~\ref{sec:pop-results}\\
A largest energy, the same at all durations & the group that fills the polar cap & Appendix~\ref{sec:ceiling}\\
Number of CHIME sources & a fifth of the stars available & Appendix~\ref{sec:pop-results}\\
No spin period in the most active repeaters & stars aligned by friction, seen on every turn$^{a}$ & Appendix~\ref{sec:poleon}\\
Position angle flat within a burst & a group covers a small patch of the cap & Appendix~\ref{sec:polarization}\\
Everyday burst rate of FRB~20201124A at FAST & the rate of groups that CHIME requires & Appendix~\ref{sec:poleon}\\
Energy budget of FRB~20240114A & efficiency 0.1 and beaming; the core then lasts centuries & Appendix~\ref{sec:budget}\\
Sources away from star formation; clean surroundings & conversion long after the SN$^{b}$ & Appendix~\ref{sec:qcd}\\
No X-rays with the radio bursts & radio beamed into the polar cap, X-rays not$^{c}$ & Appendix~\ref{sec:disc-xrays}\\
FRB~200428: weak in radio, bright in X-rays & the same star once its polar valve has closed & Appendix~\ref{sec:disc-xrays}\\
Periodic, chromatic window of FRB~20180916B & a cycle of the interface (proposed)$^{d}$ & Appendix~\ref{sec:case-studies}\\
Faint bursts of FRB~20200120E in M81 & groups of a few bubbles, with the array beam & Appendix~\ref{sec:array}\\
\hline
\end{tabular}
\tablecomments{$^{a}$ See Appendices~\ref{sec:switch} and \ref{sec:array}.
$^{b}$ The delays are not computed; those of gigayears need parents with
long periods and weak fields, or accretion from a companion, and the origin of the sources among old stars remains open (Section~\ref{sec:main-engine}). $^{c}$ A
prediction; present limits are consistent with it and do not yet test it.
$^{d}$ Times within a factor of about two and burst rates within a factor
of six in four bands, with four adjusted numbers and two fixed.}
\end{table*}

These results rest on four properties of the source, taken together (Section~\ref{sec:main-discussion}).\label{sec:require} The first is a magnetic field created long after the SN, which gives the clean surroundings and the sources away from star formation (Appendix~\ref{sec:qcd}). The second is a store of magnetic energy inside the star about two hundred times that of the star's own external field (Section~\ref{sec:main-engine}), on which the most active repeaters can draw (Appendix~\ref{sec:budget}). The third is a path from the core to the polar cap, so that what is made inside the star surfaces where the field lines are open (Appendix~\ref{sec:valve}); it gives a radio-loud phase followed, once the path closes, by an X-ray-loud one (Appendix~\ref{sec:disc-xrays}). The fourth is an interface at the surface of the core that sheds bubbles a centimetre across, which sets the frequencies, the energy ceiling and, if the proposal of Appendix~\ref{sec:case-studies} holds, the windows. Any object that supplied all four could behave as described here. Section~\ref{sec:main-discussion} explains why a delay alone, or a ferromagnetic core of hadronic matter, does not supply them, and why the ferromagnet required is a quark core.

\subsection{The energy budget of the hyperactive repeaters}
\label{sec:budget}

FAST recorded 11,553 bursts from FRB~20240114A in 33.86~h spread over
214~days, at rates of up to 729~h$^{-1}$ \citep{zhang2025crisis}. Their
isotropic energies add up to $9.6\times10^{41}$~erg, or
$1.5\times10^{44}$~erg when scaled to the full 214~days. For a radio
efficiency of $10^{-4}$ and a beaming factor of 0.1,
\citet{zhang2025crisis} find that this exceeds 86\% of the energy in the external dipole field of a typical magnetar, which they call an energy crisis for magnetar models.

In the model the budget is met. A burst radiates a fraction
$\eta_{\rm rad}=0.1$ of the energy of its group, beamed into the polar
cap. For a star seen on every turn at the median period of such stars,
1.7~s, $f_{\rm pc}=3.7\times10^{-5}$, so the groups in the cap carry
$1.5\times10^{44}f_{\rm pc}/\eta_{\rm rad}\simeq6\times10^{40}$~erg in
214~days, and those that form over the whole star $1.5\times10^{45}$~erg
at the surface, a mean power of $8\times10^{37}$~erg~s$^{-1}$. The core
gives up $1.7\times10^{33}$~erg for each bubble that reaches the surface
with $1.1\times10^{32}$~erg (Section~\ref{sec:main-transport}), so over these days
it supplies $1.2\times10^{39}$~erg~s$^{-1}$, or $2\times10^{-3}$ of the
magnetic energy of the core, $1.3\times10^{49}$~erg; at this rate the field energy alone would last about 350~yr; the energy that orders the spins of the core, which must exceed that of its field (Section~\ref{sec:main-engine}), would add to this. The difference from the estimate of \citet{zhang2025crisis} has three sources: the radio efficiency, $\eta_{\rm rad}=0.1$, is a thousand times the one they assumed; the radio is beamed into the cap; and the energy comes from the core, which holds two hundred times more than the external field. The
same estimate for an ordinary star of the population, with
$1.7\times10^{4}$ bubbles per second (Appendix~\ref{sec:mc-method}), gives
$3\times10^{37}$~erg~s$^{-1}$ and a field energy that would last about $10^{4}$~yr, far longer than the active life of
Table~\ref{tab:free}. These figures count the bubbles that are seen in radio. A polar valve held open (Appendix~\ref{sec:valve}) draws more, and limits the time for which it can stay open.

\subsection{X-rays, SGR~1935+2154 and the Galactic magnetars}
\label{sec:disc-xrays}

Section~\ref{sec:main-xrays} gives the X-ray prediction and the reading of FRB~200428 and of the Galactic magnetars. The numbers behind them are given here.

\emph{The X-rays of a burst from the cap.} In the uniform release adopted in the synthesis (Appendix~\ref{sec:cap}), nearly all groups, a fraction $1-f_{\rm pc}$, arrive outside the polar caps. They do not reach open field lines and give no radio. Their energy is deposited beneath the solid surface, and the fraction of it emitted promptly as X-rays, $f_X$, is not computed here. Taking $f_X=1$ gives an upper bound. At $r_{\rm G}=600$~s$^{-1}$, about 60 groups arrive within 100~ms of a burst. Drawing their sizes from Eq.~(\ref{eq:main-avalanche}) with the cap limit of the median star, $1.6\times10^{6}$ bubbles, they release a median of $5\times10^{34}$~erg and, in 99\% of cases, less than $2\times10^{36}$~erg, against a median isotropic radio energy of $10^{39.9}$~erg for the recorded one-offs (Table~\ref{tab:model-vs-chime}). The X-ray energy is then below $10^{-5}$ of the radio energy for a typical burst and below $10^{-3}$ in nearly all cases. The nine tenths of the energy of the emitting group itself that are not radiated in radio may return to the field of the star, leave along the open field lines or heat the surface; even if all of it emerged as X-rays it would stay below the same bound (Section~\ref{sec:main-xrays}). The prediction rests on the beaming of the radio into the cap and on $f_X\leq1$. The heat that keeps the polar valve open (Appendix~\ref{sec:valve}) leaves the star steadily and not in bursts. Current limits on extragalactic bursts, an X-ray to radio fluence ratio below $2\times10^{6}$ for the stacked bursts of FRB~20220912A, or $8\times10^{5}$ for a spectrum like that of SGR~1935+2154 \citep{cook2024xray}, are consistent with the prediction but do not yet test it.

\emph{FRB~200428.} Its X-ray burst carried more than any burst from the polar cap can give (Section~\ref{sec:main-xrays}), and it need not come from a different engine. If the surface field has multipoles, open field lines need not end only at the dipole poles \citep{gralla2017}, and an observer who never sees the main cap may see a small open patch elsewhere. A burst then requires the solid surface to fail beneath that patch and let a group through, which is rare, and since a small patch holds only small groups the radio is weak. Meanwhile the groups arriving under the solid surface elsewhere heat and stress it, and release X-rays when it fails, up to $\sim10^{39}$~erg within a second if several of them are as large as the cap allows. This accounts for the rarity of X-ray bursts with radio counterparts and for a large X-ray-to-radio ratio, although the value of that ratio depends on the size of the patch. The much fainter pulses that FAST later recorded from SGR~1935+2154 in a narrow window of rotational phase \citep{zhu2023} are a different emission. They carry far less energy than one bubble, so bubbles do not make them; they resemble the ordinary pulses of radio pulsars, and the model does not address them.

\emph{The Galactic magnetars.} In this reading they are older QCD magnetars whose valve has closed for good \citep{ouyed2026}, and two effects keep them quiet in radio. First, at their spin periods of 2--10~s, only about one orientation in a hundred brings a polar cap into view, so of the $\sim30$ known magnetars fewer than one is expected to be seen from its cap. Second, the solid surface holds the bubbles back, so FRB-like bursts should be rare and tied to failures of that surface, as the spin-down glitch that preceded the FRB-like bursts of SGR~1935+2154 by a few days suggests \citep{younes2023}.

\subsection{Testable predictions}
\label{sec:predictions}\label{sec:pred-open}

Section~\ref{sec:main-predictions} and Table~\ref{tab:tests} give the predictions in brief. The details are given here, grouped by the kind of observation that tests each: the samples of the surveys, single active repeaters, several bands observed together, and other wavebands. Most of the predictions follow from the engine and from the bubbles, and do not depend on how the beam is formed. Three do depend on it: how the largest energy changes with frequency, how it is tied to the spin, and how the duration of a burst grows with its energy. For these we give what each beam model predicts, so that the measurement decides between the two beam models and not for or against the engine.

\subsubsection{Survey samples: CHIME/FRB, ASKAP, FAST and LOFAR}

\emph{An energy ceiling tied to frequency.} For a common surface field,
no burst exceeds $E_{\max}$ (Eq.~\ref{eq:main-Emax}), whether it comes from a
repeater or a one-off source and whatever its duration
(Appendix~\ref{sec:ceiling}). Because the bubble size sets both the ceiling and
the frequency, $E_{\max}\nu\simeq4\times10^{50}$~erg~Hz in the frame of
the source, that is $4.5\times10^{41}$~erg at 0.9~GHz and
$3.2\times10^{41}$~erg at 1.25~GHz. The brightest burst of FRB~20240114A in 4200~h lies near it
(Appendix~\ref{sec:ceiling}). Since the bubble size differs from star to star
(Appendix~\ref{sec:pop-results}), the cutoff of the energy function at
1.3~GHz should be about half that at 0.6~GHz, and the most energetic
bursts should lie at the lowest frequencies. CHIME alone cannot settle this. Within its band the catalog does not show the trend, but the band spans only a factor of two in frequency and holds few events at its upper end (Appendix~\ref{sec:ceiling}). The test is the cutoff measured by CHIME near 0.6~GHz set against the cutoff measured by FAST or ASKAP near 1.3~GHz. This is the prediction of the fixed beam, and of
any beam in which a whole group rings in step (Appendix~\ref{sec:Emax}). With
the array beam the largest energy does not depend on frequency and falls
with the spin period instead, from $1.5\times10^{42}$~erg at 0.43~s to
$1.4\times10^{41}$~erg at 2.1~s (Appendix~\ref{sec:array}). A cutoff that is the
same at 0.6 and 1.3~GHz would therefore point to the array beam. Bursts
well above $10^{43}$~erg would be hard to accommodate with either beam model.

\emph{Few bursts below 400~MHz.} Only 13\% of the simulated stars radiate
in the LOFAR band, and above 107~Jy\,ms at 110--190~MHz the model gives
0.005 of the CHIME rate above 5~Jy\,ms, about 60 times below the
present limit (Appendix~\ref{sec:pop-results}). Because the model also gives a low rate
at 1.4~GHz, the distribution of bubble sizes is uncertain, and
this prediction is the least secure: larger bubbles would raise the rate
at low frequency toward the limit. A spread of bubble sizes within each star, which the wide frequency range of single repeaters requires, would raise it.

\emph{Position-angle swings in one-off sources.} In an inclined star the cap sweeps past the line of sight while a burst lasts, so the position angle can change within the burst. The longer a burst lasts relative to the crossing of the cap, the more often its position angle should change (Appendices~\ref{sec:geometry}, \ref{sec:pol-obs}). Among 89 non-repeaters of CHIME/FRB the position angle is constant in 79\% and varies in 21\% \citep{pandhi2024}.

\subsubsection{Single active repeaters: FAST and other sensitive telescopes}

\emph{Sources without a spin period are seen down their spin axis.} A
source that shows no spin period in hundreds of bursts must, in the model,
be seen on every turn (Appendix~\ref{sec:poleon}). While it is active, and outside episodes
of higher activity, it then bursts steadily, at ten to twenty-five per hour at FAST sensitivity
for a source at $z\approx0.1$ whose band overlaps that of FAST, and in most such sources the position angle
does not follow the rotation (Appendix~\ref{sec:pol-obs}).

\emph{The spin in the position angle.} A source seen on every turn hides its spin in the arrival times of its bursts, but not always in their position angles. In 79\% of such stars the rotation swings the position angle by less than $10^\circ$; in the other 21\% the position angle carries the spin, as a partial swing or as a full turn in each rotation (Appendix~\ref{sec:pol-obs}). About one hyperactive repeater in five should therefore show its spin period in the position angles of its bursts though not in their arrival times. Finding a swing of half-amplitude $A$ in position angles that scatter by $\sigma_\psi$ takes about $110\,(\sigma_\psi/A)^{2}$ bursts, about 1000 for $A=10^\circ$ and $\sigma_\psi=30^\circ$, which FAST collects from these sources. The 6131 bursts of FRB~20240114A show no swing down to $11.5^\circ$ (Appendix~\ref{sec:pol-obs}).

\emph{A period, its derivative and the brightest burst.} The period and
derivative meant here are those of the QCD magnetar itself, after the
conversion, not those of its parent NS. One quantity, its
surface field, sets both its spin-down and the ceiling on its burst
energy. Equation~(\ref{eq:spindown}) gives, at any age after conversion, 
\begin{equation}
P\dot P\simeq2.3\times10^{-10}~{\rm s}
\left(\frac{B_{\rm HS}}{4.6\times10^{14}~{\rm G}}\right)^{2},
\label{eq:PPdot}
\end{equation}
and the ceiling of Eq.~(\ref{eq:main-Emax}) grows as the same square of the
field. A measured period and derivative therefore fix the largest burst of
that source, $7.6\times10^{32}$~erg~Hz$^{-1}$ at 1.4~GHz multiplied by
$P\dot P/(2.3\times10^{-10}~{\rm s})$ (Appendix~\ref{sec:ceiling}), and the
brightest burst of a source bounds its $P\dot P$ from below. The finite active
life adds a second condition, a weaker one: the spin-down time
$t_{\rm HS,SpD}=P/2\dot P$ (Eq.~\ref{eq:taus}), which exceeds the time since conversion by only the spin-down time at conversion, about 12~yr in the median (Appendix~\ref{sec:spin}), must be below the active life. That life, 300~yr here,
was set to reproduce Catalog~2 with one value for all stars (Table~\ref{tab:free}),
so the condition is good to a factor of a few: an age
of a few hundred years is allowed, one of thousands is not. A classical
magnetar has neither the relation nor the limit.
Table~\ref{tab:spin} applies this to three hyperactive repeaters. For
FRB~20201124A the reported period, 1.706~s, and its derivative,
$6.1\times10^{-10}$ \citep{du2025period}, give $P\dot P=1.0\times10^{-9}$~s:
a field 2.1 times that adopted here, the factor that FRB~20220610A requires
(Appendix~\ref{sec:ceiling}), a spin-down time of 44~yr, and a ceiling of
$3.4\times10^{33}$~erg~Hz$^{-1}$ at 1.4~GHz, above the bursts published so
far \citep{kirsten2024}. The period was reported on two days of 49, and a
classical magnetar could have the same period; the test is in the two
conditions, the first of which does not involve the active life. With the fixed beam, a source with
bursts above the ceiling that its spin-down gives would rule that beam out; a spin-down time
of thousands of years would rule the model out with either beam model.

\emph{The search for a period.} The search itself is eased by the model. The stars seen on every turn
have periods between that at conversion and that reached in 300~yr, about
0.4 to 2~s for the adopted field (Table~\ref{tab:spin}), far fewer trial
periods than a blind search, and Eq.~(\ref{eq:PPdot}) ties $\dot P$ to
$P$, so that sessions days apart can be added in phase by scanning one
number, the field. A blind search needs about
$27\,[\pi f_{\rm rot}/\sin(\pi f_{\rm rot})]^{2}$ bursts to find the period
in the arrival times (Appendix~\ref{sec:poleon}), 70 for $f_{\rm rot}=0.5$ and
2300 for 0.9.

\begin{table}
\centering\small
\setlength{\tabcolsep}{3pt}
\caption{The spin-down and the brightest burst of three hyperactive
repeaters (Eq.~\ref{eq:PPdot}). $B_0=4.6\times10^{14}$~G is the adopted
surface field; $E_\nu$ is per unit frequency. See Appendix~\ref{sec:predictions}.}
\label{tab:spin}
\begin{tabular}{lcccc}
\hline\hline
Source & Brightest $E_\nu$ & $B_{\rm HS}/B_0$ & $P\dot P$ & $P$ at 300~yr\\
 & (erg~Hz$^{-1}$) & & ($10^{-10}$~s) & (s)\\
\hline
Adopted field & $7.6\times10^{32}$\,$^{a}$ & 1 & 2.3 & 2.1\\
FRB~20201124A & $>10^{31}$\,$^{b}$ & 2.1$^{c}$ & 10.4$^{c}$ & 4.4\\
FRB~20240114A & $1.4\times10^{33}$\,$^{d}$ & $\geq1.36$ & $\geq4.3$ & $\geq2.9$\\
FRB~20220912A & $2.1\times10^{32}$\,$^{e}$ & $\geq0.53$ & $\geq0.6$ & --\\
\hline
\end{tabular}
\tablecomments{$^{a}$ The ceiling at 1.4~GHz (Appendix~\ref{sec:ceiling}).
$^{b}$ \citet{kirsten2024}. $^{c}$ Measured: $P=1.706$~s,
$\dot P=6.1\times10^{-10}$ \citep{du2025period}; spin-down time 44~yr,
predicted ceiling $3.4\times10^{33}$~erg~Hz$^{-1}$. $^{d}$ \citet{ouldboukattine2026}.
$^{e}$ Characteristic maximum \citep{ouldboukattine2024}; no bound beyond
the adopted field. Lower limits on the field are from the brightest burst;
the last column is the period that the QCD magnetar reaches 300~yr after
conversion, the active life adopted here, from 0.43~s at conversion.}
\end{table}

\emph{Durations that grow with energy.} In a source seen on every turn the
duration of a burst is that of its group, and it grows with the energy of
the burst as $E^{1/2}$ with the fixed beam and as $E^{1/3}$ with the array
beam. The bursts of FRB~20240114A at FAST have the durations of the
second to within a factor of about two, but lengthen more slowly, as
$E^{0.19}$ (Fig.~\ref{fig:widthenergy}). The durations of single
components, with their energies, in such a source would settle it.

\subsubsection{Several bands and wideband receivers}

\emph{Windows that wander, and that open at high frequency.} If the windows
of the periodic repeaters are a cycle of the interface
(Appendix~\ref{sec:case-studies}), three things follow that neither an orbit nor a precession gives together. The cycle is not a clock: the error in the
predicted time of a window should grow as the square root of the number of
cycles elapsed. For FRB~20180916B, if its cycles scatter by 1\%, or 0.16~d,
a prediction made with a fixed period would be off by about 2~d after 130
cycles. The 104 events of Catalog~2 cannot yet tell. With the period
refitted, the mean squared difference in phase between bursts 60 or more
cycles apart is 0.95 times that between bursts one to ten cycles apart; a
clock gives 0.94 (0.74--1.28 in 90\% of trials), and cycles that scatter by
1\% and 2\% give 1.04 (0.78--1.45) and 1.17 (0.79--2.14). The bursts of all
telescopes together, or a few hundred more, are needed. Every window should open at high frequency and close
at low frequency, in every source and in every active spell, periodic or
not. And because, with the fixed beam, the ceiling on the energy grows with the bubble size
(Eq.~\ref{eq:main-Emax}), the most energetic bursts of a window should come
late, at low frequency. A source whose windows keep the phase of a clock
over hundreds of cycles, or one that opens first at low frequency, would
rule the proposal out.

\emph{A spectral fingerprint.} A bubble that rings as a spherical cavity
has its modes at $\nu=\chi c/2\pi R_b$, where $\chi$ is a zero of a
spherical Bessel function or of its derivative: 2.74 for the lowest
transverse-magnetic mode, then 3.87, 4.49 (the lowest transverse-electric
mode), 4.97, 5.76, and so on. If a group excites more than one mode, its
components appear simultaneously at frequencies fixed by these
zeros, at 1.41, 1.64, 1.81, 2.10, \ldots\ times the lowest, with none between 1 and 1.41.
Because the bubble radius cancels, the ratios are the same for every
burst, source and redshift. The components are distinct only if a bubble rings for many cycles. One that rings for about four, as a bandwidth of $0.27\nu$ suggests, has lines about 25\% wide, more than the spacing of the higher components, and the fingerprint would then be blurred. The bunches of charges of magnetospheric models (Section~\ref{sec:main-energy}) would give something else: a single radiating bunch a smooth continuum, and a periodic train of bunches a comb at integer multiples of its repetition frequency. The prediction concerns components
present at the same time, not the sub-bursts that drift to lower
frequencies in time. No published burst yet shows two simultaneous components within one receiver band. This does not count against the model, since a group need not excite a second mode and a short ringing blurs the components. Receivers that cover a factor of two in frequency, such as FAST UWB, Parkes UWL or uGMRT bands 3 and 4 together, can make the test. The prediction rests on the cavity eigenvalues
adopted here.

\subsubsection{X-rays and the surroundings of the sources}

\emph{X-ray-quiet bursts.} Bursts from the polar cap carry X-rays of order $10^{-3}$ of their radio energy or less, even if all the energy that is not radiated in radio is emitted as X-rays. Bursts with bright X-ray counterparts, like FRB~200428, should be weak in radio and come from older magnetars (Appendix~\ref{sec:disc-xrays}).

\emph{Clean surroundings, and sources at the sites of old explosions.}
Because the conversion follows the SN by the spin-down time of the
parent (Appendix~\ref{sec:qcd}), two sources in three or more should show no SN remnant
or wind nebula, a small local dispersion measure and little rotation
measure, and some should lie away from star-forming regions. In the
framework of \citet{ouyed2026} the rare parents born with millisecond
spins convert early and power hydrogen-poor superluminous SNe;
their sites should become FRB sources once the SN ejecta is
transparent at GHz frequencies, after a few decades, so that events
discovered in the mid-2000s will reach that age in the coming years
\citep[][where targets are named]{ouyed2026}. Our population
has no such parents ($P_{\rm NS}>20$~ms), and neither statement is
computed here.

\subsection{Open questions}
\label{sec:limitations}\label{sec:open}

The model has one kind of star, one surface field and a steady release of bubbles, and five parameters set to reproduce Catalog~2. Section~\ref{sec:main-open} lists the calculations that its scaling relations call for. The comparison with the data leaves the following questions.

\emph{The beam.} The array beam brings the share of repeaters, the distances, the faintest bursts and the durations closer to the data (Appendix~\ref{sec:array-costs}). What releases a sheet in step is not established, and as built here the array loses the fall of the largest energy with frequency, which the curvature of the star gives only when a whole group rings in step (Eq.~\ref{eq:Ecurv}). A description in which the beam, the ceiling and the durations all follow from the array is the next step.

\emph{Repetition and activity.} The share of repeaters is 10\% with the fixed beam and 5.6\% with the array beam, against 2.3\% observed, and with both the repeaters are steadier and less active than those of Catalog~2 (Appendices~\ref{sec:pop-results}, \ref{sec:switch}, \ref{sec:array}). The most active repeaters show this most clearly: stars seen on every turn burst at their everyday rates but have no storms, they are few nearby, and FRB~20121102A is far more active than the model allows (Appendices~\ref{sec:switch}, \ref{sec:poleon}, \ref{sec:case-studies}). All of these call for a release that varies in time. The cycle of Appendix~\ref{sec:case-studies} is a first step in that direction, and a polar valve that opens and closes (Appendix~\ref{sec:valve}) would be another; neither is yet in the population synthesis.

\emph{The polar valve.} What confines the launch of the bubbles to the axis of the core, what flux reaches the pole, and for what fraction of the time the valve is open are not yet known (Appendices~\ref{sec:valve}, \ref{sec:pole}). If only stars with an open valve are active, the activity of a star depends on its spin, and the population must be computed again with that rule.

\emph{The cycle of the interface and the growth of the bubbles.} What stops and restarts the release, how the core refills the interface, why the bubbles grow during the active part and why larger ones are released less often remain to be derived, and the release rule is not yet applied in the population synthesis (Appendix~\ref{sec:case-studies}).

\emph{The downward drift of sub-bursts.} In many bursts of repeaters the successive sub-bursts arrive at lower and lower frequencies \citep[the ``sad trombone'' effect;][]{hessels2019}. In the model the frequency is set by the size of the bubbles (Eq.~\ref{eq:main-frequency}), so a drift to lower frequencies means bubbles that are larger later in the burst: bubbles that grow give a drift in the observed direction, the one that most of the successive components of the Catalog~2 repeaters show. The rates are of the right order for the Catalog~2 repeaters and too low for FRB~20121102A. Written as the fractional growth of the bubble radius, the model gives $(1/R_{\rm b})\,{\rm d}R_{\rm b}/{\rm d}t=1.1$--7.6~s$^{-1}$, against 9~s$^{-1}$ for the median downward pair of components in Catalog~2, and against 29~s$^{-1}$ between sub-bursts and 85~s$^{-1}$ within sub-bursts of FRB~20121102A \citep{chamma2023}. For bubbles that expand as they rise, $R_{\rm b}\propto r^{3/2}$, these rates correspond to rise speeds at the surface of 9--61~km~s$^{-1}$ in the model, the buoyant speeds inside the star, against 72~km~s$^{-1}$ for the catalog and 230--680~km~s$^{-1}$ for FRB~20121102A. Drifting sub-bursts are also seen in apparent one-offs, as one kind of star would give, but with a variety of patterns that depart from the steady downward drift of repeaters \citep{faber2024,sand2025}, whereas growing bubbles give only a steady downward drift. Three things remain to be explained: the split of a burst into sub-bursts, the 5\% of components that rise in frequency, and the drop in frequency of about 6\% from one component to the next, whatever the time between them \citep{chamma2023,brown2023}.

\emph{Frequencies and faint bursts.} Each star of the synthesis radiates in one band, whereas single repeaters are seen over more than a decade in frequency. The synthesis does not reproduce the distribution of peak frequencies, gives a lower rate at 1.4~GHz relative to CHIME than observed, and has more bursts just above the threshold than the catalog (Appendix~\ref{sec:pop-results}). These concern the distribution of bubble sizes within and among stars, which the growth of the bubbles during a cycle would also change.

\emph{The shortest bursts.} The microsecond bursts of FRB~20121102A carry far more energy than one step of an avalanche releases, and structure faster than a step is seen within bursts; neither is accounted for (Appendix~\ref{sec:duration}).

\emph{The polarization.} The circular polarization of some bursts is not addressed, and the scatter of the position angle from burst to burst remains to be computed (Appendix~\ref{sec:pol-obs}).

The next steps are to derive the beam from the bubbles, to find what sets the size law and the share of repeaters, to work out the polar valve and put it in the population, to compute the scatter of the position angle from the places at which the groups surface, and to find what drives a source into a storm and what drives the cycle. A further test is to draw the birth periods of the parents from the distribution of \citet{igoshev2020}, who find that a normal distribution describes the initial periods of pulsars poorly, in place of the Gaussian used here, and to see how the population changes, the share of repeaters in particular.

\bibliographystyle{aasjournal}
\bibliography{Rachid_FRB_25Nov2026}
\end{document}